\ifx\XeTeXversion\undefined\pdfoutput=1\fi 
\documentclass[10pt,a4paper]{article}
\usepackage[T1]{fontenc}
\usepackage[utf8]{inputenc}
\usepackage{lmodern}
\usepackage[margin=2.2cm]{geometry}
\usepackage{amsmath,amssymb}
\usepackage{booktabs,multirow,longtable,array,tabularx}
\usepackage{graphicx}
\usepackage[table]{xcolor}
\usepackage{microtype}
\usepackage{caption}
\usepackage[hidelinks,hypertexnames=false]{hyperref}
\usepackage{xspace}
\usepackage[section]{placeins}
\newcommand{\defnum}[2]{\expandafter\def\csname num@#1\endcsname{#2}}
\newcommand{\nm}[1]{\ifcsname num@#1\endcsname\csname num@#1\endcsname\else\textbf{\textcolor{red}{??#1??}}\fi}
\defnum{agent.repos.eff}{6.8}
\defnum{agent.repos.max}{376}
\defnum{agent.repos.min}{21}
\defnum{agent.repos.n}{11}
\defnum{agent.repos.top5}{80}
\defnum{beir.clusters}{623}
\defnum{beir.cut.nfcorpus}{92}
\defnum{beir.cut.scifact}{91}
\defnum{beir.model.answersmall.doclen}{300}
\defnum{beir.model.colbertv2.doclen}{180}
\defnum{beir.nfcorpus.docs}{3,633}
\defnum{beir.nfcorpus.docs.encoded}{3,626}
\defnum{beir.nfcorpus.queries}{323}
\defnum{beir.scifact.docs}{5,183}
\defnum{beir.scifact.docs.encoded}{5,178}
\defnum{beir.scifact.queries}{300}
\defnum{beirset.amd.NumKong.f32}{11}
\defnum{beirset.arm.PyTorch.bf16}{11}
\defnum{beirset.epyc.NumPy.f32}{1}
\defnum{beirset.intel.PyTorch.bf16}{12}
\defnum{beirset.intel.PyTorch.f32}{20}
\defnum{beirset.m3max.PyTorch.f32}{2}
\defnum{bestk.scifact.colbertv2}{25}
\defnum{budget.arm.libbigger.n}{1}
\defnum{budget.intel.libbigger.n}{4}
\defnum{budget.intel.readings.n}{4}
\defnum{budget.nk.cloud.k025}{200}
\defnum{c300.nfcorpus.180}{0.324}
\defnum{c300.nfcorpus.300}{0.336}
\defnum{c300.scifact.180}{0.644}
\defnum{c300.scifact.300}{0.685}
\defnum{cc.arms.percpu}{8}
\defnum{cc.rows}{128}
\defnum{ce.agent-ho.S-vs-C.top1}{97.58}
\defnum{ce.beir.S-vs-C.differ}{21}
\defnum{ce.bf16.maxabs.sci}{$1.6{\times}10^{-3}$}
\defnum{ce.clamp.change.max}{0.1}
\defnum{ce.epsilon.maxabs.sci}{$4.4{\times}10^{-16}$}
\defnum{ce.gcsn-ho.S-vs-C.top1}{98.82}
\defnum{conc.epyc.gcsn.open.diffpct}{0.8}
\defnum{conc.epyc.gcsn.open.exact}{6.43}
\defnum{conc.epyc.gcsn.open.ours}{6.48}
\defnum{conc.m3max.gcsn.open.exact}{3.16}
\defnum{conc.m3max.gcsn.open.ours}{3.51}
\defnum{conc.n1.agree.max}{8}
\defnum{conc.n1.threads.nklost}{5}
\defnum{conc.n16.procs.lost}{0}
\defnum{conc.n16.procs.nklost}{10}
\defnum{conc.n16.threads.lost}{7}
\defnum{conc.n16.threads.nklost}{10}
\defnum{conc.open.lost}{2}
\defnum{conc.ours.spread.median}{2.0}
\defnum{conc.pairs}{10}
\defnum{conc.thrdrop.max}{63}
\defnum{conc.thrdrop.min}{27}
\defnum{concf.corr.negative}{4}
\defnum{concf.corr.runs}{30}
\defnum{concf.corr.share.min}{17}
\defnum{concf.dur.max}{48}
\defnum{concf.dur.med}{257}
\defnum{concf.dur.min}{22}
\defnum{concf.m3max.agent.open.achieved.ours}{7405}
\defnum{concf.n1.agree.m3.maxratio}{1.9}
\defnum{concf.n1.agree.nom3.maxpct}{2.4}
\defnum{concf.n1.agree.nom3.pairs}{6}
\defnum{concf.n16.procs.lost}{2}
\defnum{concf.n16.threads.lost}{8}
\defnum{concf.oversub.n}{28}
\defnum{concf.pairs}{10}
\defnum{count.amd}{34866}
\defnum{count.amd-replica}{634}
\defnum{count.arm}{29792}
\defnum{count.arm-replica}{546}
\defnum{count.epyc}{15050}
\defnum{count.intel}{37188}
\defnum{count.intel-replica}{676}
\defnum{count.m3max}{15931}
\defnum{cv2.maxloss}{1.7}
\defnum{delta.share.nfcorpus}{3.1}
\defnum{delta.share.scifact}{1.6}
\defnum{dev.agent.calls}{655}
\defnum{dev.gcsn.calls}{3,582}
\defnum{dev.sweep.calls}{207}
\defnum{err.exact.f32.max.sci}{$3.3{\times}10^{-7}$}
\defnum{err.maxsimcpu.m3max.max.sci}{$7.6{\times}10^{-2}$}
\defnum{f32d.k}{100}
\defnum{f32d.ratio.max}{1.01}
\defnum{f32d.ratio.min}{0.98}
\defnum{fix.known.n}{4}
\defnum{floor.arm.inst.floordiff}{11}
\defnum{floor.arm.inst.sharediff}{0.7}
\defnum{floor.beyond.min}{1.15}
\defnum{floor.beyond.n}{21}
\defnum{floor.epyc.numkong.med}{78}
\defnum{floor.epyc.ours.med}{92}
\defnum{floor.shape.nq}{17}
\defnum{floor.shape.pool}{25}
\defnum{floor.shape.tokens}{4,980}
\defnum{hw.amd.cores}{16}
\defnum{hw.amd.instance}{c8a.4xlarge}
\defnum{hw.amd.tpc}{1}
\defnum{hw.arm.cores}{16}
\defnum{hw.arm.instance}{c8g.4xlarge}
\defnum{hw.arm.tpc}{1}
\defnum{hw.epyc.cores}{4}
\defnum{hw.epyc.second}{2}
\defnum{hw.intel.cores}{8}
\defnum{hw.intel.instance}{c8i.4xlarge}
\defnum{hw.intel.tpc}{2}
\defnum{hw.m3max.cores}{12}
\defnum{hw.m3max.second}{4}
\defnum{i300.nfcorpus.180.KF}{-0.0007}
\defnum{i300.nfcorpus.300.KF}{0.0000}
\defnum{i300.nfcorpus.300.KF.hi}{+0.0022}
\defnum{i300.nfcorpus.300.KF.lo}{-0.0020}
\defnum{i300.scifact.180.KF}{+0.0006}
\defnum{i300.scifact.300.KF}{+0.0033}
\defnum{i300.scifact.300.KF.hi}{+0.0084}
\defnum{i300.scifact.300.KF.lo}{-0.0014}
\defnum{int4diag.scifact.answersmall.lenp10}{0.993}
\defnum{int4diag.scifact.answersmall.lenp90}{1.017}
\defnum{int4diag.scifact.colbertv2.cos}{0.9953}
\defnum{int4diag.scifact.colbertv2.lenp10}{0.995}
\defnum{int4diag.scifact.colbertv2.lenp90}{1.016}
\defnum{lit.colbertv2.nfcorpus}{0.338}
\defnum{lit.colbertv2.scifact}{0.693}
\defnum{losses.total}{1131}
\defnum{m3c.busy.hi}{16}
\defnum{m3c.busy.lo}{11}
\defnum{m3c.first.ours}{2.9}
\defnum{m3c.numpy.spread.max}{53}
\defnum{m3c.other.ours.hi}{19.7}
\defnum{m3c.other.ours.lo}{19.4}
\defnum{m3c.ours.agent.later.spread.max}{8}
\defnum{m3c.ours.gcsn.spread.max}{6}
\defnum{m3c.rest.spread.median}{1.8}
\defnum{mem.amd.numkong_native_bf16.bpt}{467}
\defnum{mem.amd.numkong_native_f32.bpt}{724}
\defnum{mem.intel.numpy_packed.bpt}{520}
\defnum{mem.intel.numpy_packed_int4.tmp}{281.1}
\defnum{mem.intel.ours.bpt}{76}
\defnum{mem.intel.ours.bpt96}{60}
\defnum{mem.intel.torch_pad_bmm.bpt}{799}
\defnum{mrr.gcsn.dev}{86.74}
\defnum{mrr.gcsn.dev.queries}{3,600}
\defnum{nan.intel.numkong_native_f16.ho-warm.agent-ho}{8.0}
\defnum{nan.intel.numkong_native_f16.ho-warm.beir}{1.0}
\defnum{nan.intel.numkong_native_f16.ho-warm.gcsn-ho}{9.7}
\defnum{nan.intel.numkong_native_f32.ho-warm.sweep}{1.0}
\defnum{nd.scifact.colbertv2.F}{0.6444}
\defnum{nd.scifact.colbertv2.bm25}{0.6617}
\defnum{nd3.nfcorpus.answersmall.Ca}{0.338}
\defnum{nd3.nfcorpus.answersmall.Cb}{0.338}
\defnum{nd3.nfcorpus.answersmall.F}{0.345}
\defnum{nd3.nfcorpus.answersmall.K}{0.271}
\defnum{nd3.nfcorpus.answersmall.NK}{0.176}
\defnum{nd3.nfcorpus.answersmall.bm25}{0.306}
\defnum{nd3.scifact.answersmall.Ca}{0.719}
\defnum{nd3.scifact.answersmall.Cb}{0.719}
\defnum{nd3.scifact.answersmall.F}{0.728}
\defnum{nd3.scifact.answersmall.NK}{0.336}
\defnum{nd3.scifact.colbertv2.Ca}{0.645}
\defnum{nd3.scifact.colbertv2.NK}{0.633}
\defnum{nk.top1S.agent-ho.max}{86}
\defnum{nk.top1S.beir.max}{58}
\defnum{nk.top1S.beir.min}{57}
\defnum{nk.top1S.intel.bf16.beir}{78}
\defnum{nk.top1own.agent-ho.max}{87}
\defnum{nk.top1own.agent-ho.min}{86}
\defnum{nk.top1own.beir.max}{59}
\defnum{nk.top1own.beir.min}{58}
\defnum{nkcheck.clustered.gap}{0.1}
\defnum{nkcheck.clustered.rho.max}{0.05}
\defnum{nkcheck.clustered.rho.min}{0.02}
\defnum{nkcheck.clustered.top1.max}{8}
\defnum{nkcheck.clustered.top1.min}{0}
\defnum{nkcheck.random.gap}{2.9}
\defnum{nkcheck.random.rho.max}{0.91}
\defnum{nkcheck.random.rho.min}{0.90}
\defnum{nkgap.levels}{9}
\defnum{nkgap.low.rho.max}{0.12}
\defnum{nkgap.low.threshold}{0.5}
\defnum{nkgap.random.gap}{2.8}
\defnum{nkgap.random.rho.max}{0.91}
\defnum{nkgap.random.rho.min}{0.90}
\defnum{nkshare.answersmall.max}{52}
\defnum{nkshare.answersmall.min}{47}
\defnum{nkshare.nfcorpus.answersmall}{52}
\defnum{nkshare.scifact.answersmall}{47}
\defnum{nksweep.intel}{74}
\defnum{nksweep.m3max}{13}
\defnum{nkw.calls}{655}
\defnum{nkw.nk.1}{146}
\defnum{nkw.nk.200}{69}
\defnum{nkw.nk.50}{81}
\defnum{nkw.ours.max}{93}
\defnum{nkw.ours.min}{90}
\defnum{noise.R.max}{4}
\defnum{noise.R.min}{3}
\defnum{noise.amd}{3.2}
\defnum{noise.arm}{1.6}
\defnum{noise.epyc}{2.9}
\defnum{noise.intel}{2.2}
\defnum{noise.m3max}{3.5}
\defnum{overlap.gcsn.calls}{7}
\defnum{overlap.gcsn.texts}{6}
\defnum{p50.epyc.agent.numkong}{157}
\defnum{p50.epyc.agent.ours}{101}
\defnum{parked.arm.agent-ho.node-prewarm}{1.02}
\defnum{parked.arm.agent-ho.numpy.f32}{0.94}
\defnum{parked.arm.gcsn-ho.node-prewarm}{1.00}
\defnum{parked.arm.gcsn-ho.numpy.f32}{0.82}
\defnum{parked.epyc.agent-ho.node-prewarm}{1.05}
\defnum{parked.epyc.agent-ho.numpy.f32}{0.71}
\defnum{parked.epyc.gcsn-ho.node-prewarm}{1.06}
\defnum{parked.epyc.gcsn-ho.numpy.f32}{0.69}
\defnum{parked.intel.agent-ho.node-prewarm}{0.62}
\defnum{parked.intel.agent-ho.numpy.f32}{0.61}
\defnum{parked.intel.gcsn-ho.node-prewarm}{0.63}
\defnum{parked.intel.gcsn-ho.numpy.f32}{0.50}
\defnum{ph.nfcorpus.answersmall.Cb.diff}{-0.0069}
\defnum{ph.nfcorpus.answersmall.Cb.hi}{-0.0014}
\defnum{ph.nfcorpus.answersmall.Cb.lo}{-0.0130}
\defnum{ph.scifact.answersmall.Cb.diff}{-0.0092}
\defnum{ph.scifact.answersmall.Cb.hi}{-0.0006}
\defnum{ph.scifact.answersmall.Cb.lo}{-0.0185}
\defnum{pipe.calls}{2004}
\defnum{pipe.calls.all}{2205}
\defnum{pipe.encoding.med}{30.3}
\defnum{pipe.encoding.ms}{8.32}
\defnum{pipe.encoding.p90}{74.3}
\defnum{pipe.encoding.sum}{30.6}
\defnum{pipe.fetch.med}{41.9}
\defnum{pipe.fetch.ms}{12.97}
\defnum{pipe.fetch.p90}{54.4}
\defnum{pipe.fetch.sum}{43.2}
\defnum{pipe.int4.med}{0.4}
\defnum{pipe.int4.ms}{0.11}
\defnum{pipe.int4.p90}{0.8}
\defnum{pipe.int4.sum}{0.4}
\defnum{pipe.maxsim.med}{0.4}
\defnum{pipe.maxsim.ms}{0.13}
\defnum{pipe.maxsim.p90}{1.1}
\defnum{pipe.maxsim.sum}{0.5}
\defnum{pipe.passes}{3}
\defnum{pipe.rest.med}{24.0}
\defnum{pipe.rest.ms}{7.40}
\defnum{pipe.rest.p90}{35.0}
\defnum{pipe.rest.sum}{25.3}
\defnum{pipe.total.med}{30.5}
\defnum{pipe.total.p90}{46.2}
\defnum{prot.exact.A.max}{5.41}
\defnum{prot.exact.A.min}{2.26}
\defnum{prot.exact.main.max}{4.00}
\defnum{prot.exact.main.min}{1.42}
\defnum{prot.exact.slowA.max}{1.8}
\defnum{prot.exact.slowA.min}{1.2}
\defnum{prot.nk.A.ratio}{1.02}
\defnum{prot.nk.Aw.ratio}{0.90}
\defnum{prot.nk.handicap}{1.36}
\defnum{prot.nk.main.ratio}{1.54}
\defnum{prot.numkong_native_f32.A}{106}
\defnum{prot.numkong_native_f32.Aw}{86}
\defnum{prot.numkong_native_f32.main}{145}
\defnum{prot.ours.A}{104}
\defnum{prot.ours.main}{94}
\defnum{q.intel.nfcorpus.answersmall.diff}{-0.0734}
\defnum{q.intel.nfcorpus.colbertv2.diff}{-0.0007}
\defnum{q.intel.nfcorpus.colbertv2.lo.abs}{0.0021}
\defnum{q.intel.scifact.answersmall.diff}{-0.0285}
\defnum{q.intel.scifact.answersmall.lo.abs}{0.0497}
\defnum{q.intel.scifact.colbertv2.diff}{+0.0006}
\defnum{q.intel.scifact.colbertv2.p}{0.0004}
\defnum{r.best.warm.agent.max}{3.3}
\defnum{r.best.warm.agent.min}{1.4}
\defnum{r.best.warm.beir.nointel.max}{2.2}
\defnum{r.best.warm.beir.nointel.min}{1.1}
\defnum{r.best.warm.gcsn.max}{4.3}
\defnum{r.best.warm.gcsn.min}{1.6}
\defnum{r.ce.beir.S-vs-C.top1}{79}
\defnum{r.margin.nfcorpus.answersmall}{0.8}
\defnum{r.margin.nfcorpus.colbertv2}{31}
\defnum{r.margin.scifact.answersmall}{2.1}
\defnum{r.margin.scifact.colbertv2}{23}
\defnum{r.q.intel.nfcorpus.answersmall.relabs}{21}
\defnum{r.q.intel.scifact.answersmall.relabs}{3.9}
\defnum{range.conc.n1.max}{4.13}
\defnum{range.conc.n1.min}{1.69}
\defnum{range.conc.n1.procs.max}{4.22}
\defnum{range.conc.n1.procs.min}{1.66}
\defnum{range.concf.n1.max}{4.04}
\defnum{range.concf.n1.min}{1.01}
\defnum{range.floor.exact.max}{12}
\defnum{range.floor.exact.min}{1}
\defnum{range.floor.numkong.max}{50}
\defnum{range.floor.numkong.min}{20}
\defnum{range.floor.ours.max}{5}
\defnum{range.floor.ours.min}{1}
\defnum{range.int4self.max}{39.23}
\defnum{range.int4self.min}{6.71}
\defnum{range.parked.prewarm.agent.max}{1.05}
\defnum{range.parked.prewarm.agent.min}{0.62}
\defnum{range.tiers.agent-ho.node-js.max}{268}
\defnum{range.tiers.agent-ho.node-js.min}{84}
\defnum{range.tiers.agent-ho.node-wasm.max}{27}
\defnum{range.tiers.agent-ho.node-wasm.min}{10}
\defnum{range.warm.node-legacy.max}{7.10}
\defnum{range.warm.node-legacy.min}{3.44}
\defnum{range.warm.node-production.max}{1.23}
\defnum{range.warm.node-production.min}{1.06}
\defnum{rbeir.flips}{0}
\defnum{rbeir.max}{11.8}
\defnum{rbeir.median}{4.0}
\defnum{rbeir.n}{92}
\defnum{rbeir.oursmax}{8.7}
\defnum{rel.Cb.nfcorpus.answersmall}{2.0}
\defnum{rel.Cb.scifact.answersmall}{1.3}
\defnum{rel.NK.scifact.colbertv2}{1.7}
\defnum{replica.maxabs}{13.1}
\defnum{replica.median}{1.0}
\defnum{replica.n}{60}
\defnum{replica.oursmax}{2.7}
\defnum{split.agent.questions}{200}
\defnum{split.agent.seed}{42}
\defnum{spread.outside.n}{61}
\defnum{spread.rows.n}{145}
\defnum{store.bf16.bytes}{256}
\defnum{store.f32.bytes}{512}
\defnum{store.int4.bytes}{76}
\defnum{store.int8.bytes}{128}
\defnum{store.ratio}{6.7}
\defnum{sweep.amd.lose}{25}
\defnum{sweep.amd.loseany}{35}
\defnum{sweep.arm.lose}{23}
\defnum{sweep.arm.loseany}{31}
\defnum{sweep.epyc.cells}{28}
\defnum{sweep.epyc.extra}{4}
\defnum{sweep.epyc.lose}{4}
\defnum{sweep.epyc.loseany}{4}
\defnum{sweep.intel.cells}{84}
\defnum{sweep.intel.lose}{37}
\defnum{sweep.intel.loseany}{55}
\defnum{sweep.intel.worstany}{0.17}
\defnum{sweep.intel.worstany.where}{64 query tokens, 64 docs, 512 doc tokens, PyTorch padded flat bf16}
\defnum{sweep.local.planned}{24}
\defnum{sweep.m3max.cells}{26}
\defnum{sweep.m3max.extra}{2}
\defnum{sweep.m3max.leftout}{6}
\defnum{sweep.m3max.lose}{11}
\defnum{sweep.m3max.loseany}{11}
\defnum{totalflip.list}{AMD BEIR NumKong, bf16 (1.11 geometric, 0.89 total); AMD BEIR NumKong, f16 (1.08 geometric, 0.87 total); AMD BEIR NumKong, f32 (1.06 geometric, 0.86 total); Graviton4 BEIR PyTorch, bf16 (1.18 geometric, 0.86 total); M3 Max BEIR NumKong, f32 (1.00 geometric, 0.72 total)}
\defnum{totalflip.n}{5}
\defnum{ver.blis}{2.0}
\defnum{ver.macos}{26.3.1}
\defnum{ver.maxsimcpu}{0.1.0}
\defnum{ver.node}{24.18.0}
\defnum{ver.numkong}{7.8.5}
\defnum{ver.numpy}{2.5.4}
\defnum{ver.openblas.numpy}{0.3.34}
\defnum{ver.openblas.sys.epyc}{0.3.32}
\defnum{ver.openblas.sys.intelamd}{0.3.26}
\defnum{ver.pylate}{1.6.0}
\defnum{ver.python.cloud}{3.12.3}
\defnum{ver.python.local}{3.12.13}
\defnum{ver.rust.cloud}{1.97.1}
\defnum{ver.torch}{2.14.1}
\defnum{warm.epyc.agent-ho.numkong.best}{1.67}
\defnum{warm.intel.beir.torch.bf16}{0.85}
\defnum{warm.intel.beir.torch.f32}{0.62}
\defnum{warm.m3max.beir.numkong.best}{0.99}
\defnum{wl.agent-ho.calls}{2004}
\defnum{wl.agent-ho.pool50}{25}
\defnum{wl.agent-ho.q50}{15}
\defnum{wl.beir.pool50}{50}
\defnum{wl.gcsn-ho.calls}{2378}
\defnum{xplat.armequal.hi}{62}
\defnum{xplat.armequal.lo}{58}
\defnum{xplat.files}{2,600}
\defnum{xplat.maxabs.sci}{$3.0{\times}10^{-7}$}
\defnum{xplat.sameranking.min}{94.4}
\defnum{xplat.scores}{62}



\newcommand{\rr}[3]{\begin{tabular}[t]{@{}r@{}}#1\\[-3pt]{\tiny[#2,\,#3]}\end{tabular}}
\newcommand{\loss}[1]{\textbf{\textcolor{red!65!black}{#1}}}
\newcommand{\cmark}{\checkmark}
\newcommand{\xmark}{$\times$}
\newcommand{\sweet}{sweet-maxsim\xspace}
\newcommand{\pe}{\textsuperscript{$\circ$}}
\newcommand{\ph}{\textsuperscript{$\sharp$}}
\newcommand{\benchname}{\textsc{LIRK-Bench}\xspace}

\title{MaxSim Is Not One Function:\\\benchname, a Benchmark of CPU Late-Interaction Kernels\\for ColBERT-Style Reranking}
\author{Marko Sladojevi\'{c}\textsuperscript{1} and Marko Arsenovi\'{c}\textsuperscript{1,*}\\[4pt]
  \small\textsuperscript{1}Faculty of Technical Sciences, University of Novi Sad, 21000 Novi Sad, Serbia\\
  \small\textsuperscript{*}Correspondence: \texttt{arsenovic@uns.ac.rs}}
\date{}

\begin{document}
\maketitle

\begin{abstract}
\noindent
Late-interaction (MaxSim) libraries for ColBERT-style reranking differ in normalization, clamping and padding, so a latency comparison without a correctness check compares different functions.
We present \benchname (Late-Interaction Reranking Kernels), which checks each implementation against a float64 reference of its own scoring contract on rerank calls from the open-source code-search engine sweet-search and two BEIR datasets.
It compares the engine's int4 kernel, sweet-maxsim, with NumPy, PyTorch, maxsim-cpu, NextPlaid and NumKong on five CPUs under a recorded freeze.
The checks found two new defects, including invalid NumKong scores on Intel AMX CPUs, and confirmed a known one.
Choices almost harmless on ColBERTv2 are costly on answerai-colbert-small, whose candidate scores lie close together: the int4 rule loses up to \nm{r.q.intel.nfcorpus.answersmall.relabs}\% of its nDCG@10, and NumKong reaches about half of its exact score.
For ColBERTv2, a test fixed before the held-out runs ($k = 100$, margin 0.01 nDCG@10) found the int4 rule non-inferior to float32.
With warm calls, sweet-maxsim was faster than the fastest exact float32-input library on the same decoded int4 data on fresh BEIR calls on four CPUs (PyTorch was faster on Intel) and \nm{r.best.warm.agent.min}--\nm{r.best.warm.agent.max}$\times$ faster on previously examined coding-agent calls on all five.
Code and raw results are released (\href{https://doi.org/10.5281/zenodo.24983320}{doi:10.5281/zenodo.24983320}).
\end{abstract}

\section{Introduction}
\label{sec:intro}

Late-interaction retrieval models such as ColBERT~\cite{khattab2020colbert,santhanam2022colbertv2} keep one vector per token and score a query against a document with MaxSim, the sum over query tokens of each token's best similarity to a document token. \benchname reports the mean of these maxima; for a fixed query, division by its token count keeps the order of the documents.
Engines such as PLAID~\cite{santhanam2022plaid} and WARP~\cite{scheerer2025warp} cut the candidates that reach this step but still end with an exact MaxSim over the survivors.
On CPUs, that step runs in libraries such as maxsim-cpu~\cite{clavie2025maxsimcpu}, NumKong~\cite{vardanian2026numkong}, NextPlaid~\cite{lightonai2026nextplaid} and the PyTorch scoring path of PyLate~\cite{chaffin2025pylatecikm}.

\begin{figure}[t]
\centering
\includegraphics[width=\linewidth]{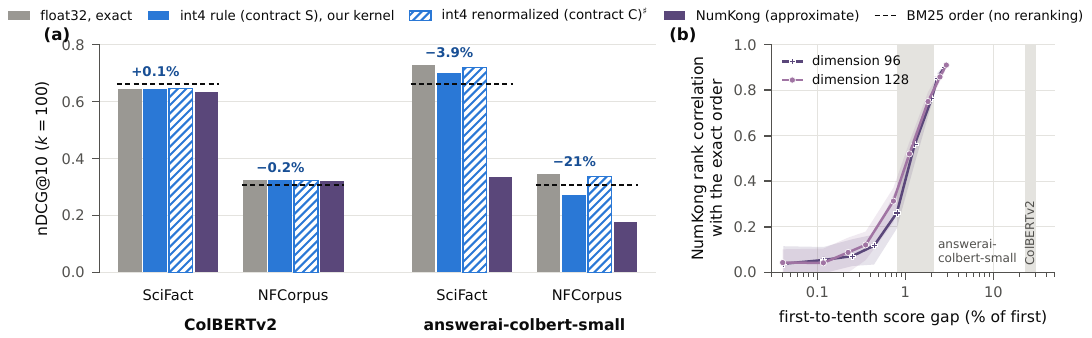}
\caption{\textbf{Harmless on ColBERTv2, costly on a model with close scores.}
(a) nDCG@10 at $k = 100$ on the fresh BEIR sets for exact float32 scores, our kernel's int4 rule (contract S), int4 renormalized under contract C\ph{} (hatched) and NumKong; numbers give the int4 rule's change against float32. NumKong values come from AMD, because its AMX path on Intel returned invalid scores (issue~\#406).
(b)\ph{} On synthetic vectors, NumKong's rank correlation with its exact order collapses as the first-to-tenth score gap shrinks (median and interquartile range over queries); grey bands mark the two models' median gaps.}
\label{fig:quality}
\end{figure}

MaxSim is not one function.
The libraries differ in where they normalize, whether they clamp a negative maximum to zero, how they pad candidates of different lengths, and whether they approximate the maximum (Section~\ref{sec:contracts}).
On int4-quantized tokens of two BEIR datasets, two common rules pick a different top document on about one call in five.
Checks against a float64 reference of each rule found two new defects in public libraries and confirmed a known one, so some timed outputs were not valid scores at all.
The rules also interact with the model.
Choices that are almost harmless on ColBERTv2 cost up to \nm{r.q.intel.nfcorpus.answersmall.relabs}\% of the nDCG@10 (relative loss) on answerai-colbert-small, a model whose candidate scores lie close together (Figure~\ref{fig:quality}).

Rerank calls are also small: in the coding-agent workload of this paper, the median call scores \nm{wl.agent-ho.q50} query tokens against \nm{wl.agent-ho.pool50} candidates.
Earlier timings of CPU MaxSim measured a single library~\cite{clavie2025maxsimcpu} or served as baselines for an approximate method.
The closest work, Col-Bandit~\cite{pony2026colbandit}, times exhaustive MaxSim on two CPUs, with its own C extension built on NumKong and with maxsim-cpu, as baselines for a bandit-based approximation. That extension is not the NumKong MaxSim function that we test.
\benchname differs from it in three checkable ways.
It checks each implementation against a reference of its own scoring rule, it separates the effect of a rule from approximation error, and it replays captured rerank calls on five CPUs under a frozen protocol.

\benchname is built as a chain in which each link gates the next.
A \emph{contract} defines the function: we write down four scoring rules that the tested libraries implement.
A float64 \emph{reference} of each contract defines the correct answer for every replayed call, computed from the stored bytes.
The \emph{check} against that reference gates the timing, because a configuration that returns wrong scores has no valid time.
The \emph{freeze} gates the claims: code, library configurations, repetition counts, the quality margin and the primary tests were fixed before any held-out run.

The checks found invalid scores from NumKong on Intel CPUs with AMX (issue~\#406), a padding clamp in maxsim-cpu's AArch64 build (issue~\#5) and a known x86 defect of maxsim-cpu (issue~\#1).
On answerai-colbert-small, the int4 rule lost \nm{r.q.intel.scifact.answersmall.relabs}\% of the nDCG@10 on SciFact and \nm{r.q.intel.nfcorpus.answersmall.relabs}\% on NFCorpus (relative losses).
NumKong reached only \nm{nkshare.answersmall.min}--\nm{nkshare.answersmall.max}\% of the exact score of its own rule there, while on ColBERTv2 both stayed within \nm{cv2.maxloss}\%.
A test fixed before the held-out runs, at $k = 100$, found the int4 rule non-inferior to float32 for ColBERTv2 on both datasets.
With warm calls, our int4 kernel was \nm{r.best.warm.agent.min}--\nm{r.best.warm.agent.max}$\times$ faster than the fastest exact float32 library on captured coding-agent calls on all five CPUs.
It was also faster on fresh BEIR calls on four of them, while PyTorch was faster on Intel.
Other libraries were faster with one thread, after a short busy gap, with many callers in one process, and in bands of call shapes (Section~\ref{sec:others}).

This paper makes three contributions:
\begin{enumerate}\setlength\itemsep{0pt}
\item \textbf{\benchname}: a replay format for rerank calls, four scoring contracts with float64 references and fixtures, and a frozen protocol with fresh held-out data (Sections~\ref{sec:contracts} and~\ref{sec:bench}).
\item \textbf{Correctness and quality findings}: three upstream defects, the size of the contract effects, and the interaction of contract, approximation and model (Section~\ref{sec:quality}).
\item \textbf{A speed comparison on five CPUs} under four operating regimes, with every regime in which another library was faster (Section~\ref{sec:speed}).
\end{enumerate}
We wrote the int4 kernel, so we froze the library configurations and the decision rules before the held-out runs, and Section~\ref{sec:others} lists every regime in which another library was faster.
Late-interaction kernels should be benchmarked against a reference of each scoring contract and on more than one model.
A latency number alone compares different functions, and ColBERTv2 alone hides the losses.

\section{Related work}
\label{sec:related}

\paragraph{Late-interaction retrieval and its cost.}
ColBERT~\cite{khattab2020colbert} introduced late interaction with the MaxSim operator; ColBERTv2~\cite{santhanam2022colbertv2} added residual compression of token vectors.
Most efficiency work reduces how many tokens or documents reach exact MaxSim.
PLAID~\cite{santhanam2022plaid}, EMVB~\cite{nardini2024emvb} and WARP~\cite{scheerer2025warp} are retrieval engines that prune candidates before scoring.
DESSERT~\cite{engels2023dessert}, MUVERA~\cite{dhulipala2024muvera} and LEMUR~\cite{jaasaari2026lemur} approximate multi-vector similarity with hashing or single-vector proxies, and XTR~\cite{lee2023xtr} and SPLATE~\cite{formal2024splate} change how candidates are found.
Token pruning~\cite{lassance2022learnedpruning,schlatt2026tokenpruning}, token pooling~\cite{clavie2026tokenpooling}, ColBERTer~\cite{hofstatter2022colberter} and CrossQ~\cite{salla2026crossq} shrink the number or the size of stored token vectors.
Many of these methods leave an exact MaxSim over the surviving candidates, and that step is what \benchname measures; XTR instead scores with the retrieved tokens and estimates the missing ones.

\paragraph{MaxSim kernels.}
Flash-MaxSim~\cite{pony2026flashmaxsim}, TileMaxSim~\cite{sharma2026tilemaxsim} and the maxsim library of Kaum~\cite{kaum2026maxsim} are fused GPU kernels that avoid building the full similarity matrix.
On CPU, maxsim-cpu~\cite{clavie2025maxsimcpu} computes float32 MaxSim with libxsmm on x86 and Apple Accelerate on ARM, and NextPlaid~\cite{lightonai2026nextplaid} is a CPU-oriented multi-vector engine with its own scorer.
NumKong~\cite{vardanian2026numkong} (formerly SimSIMD) offers packed MaxSim kernels with an approximate token choice.
PyLate~\cite{chaffin2025pylatecikm} scores with PyTorch, and since version 1.5.1 it can also use fused Triton kernels for GPUs~\cite{hcompai_lik}.
A reproduction study ran ConstBERT and ColBERTv2 across several retrieval backends and query distributions~\cite{ghosh2026reproduction}, but it studies retrieval quality and robustness, not the speed of scoring kernels.
maxsim-lut~\cite{joe32140maxsimlut} scores residual-coded tokens with lookup tables on CPU; it needs another input format and therefore another contract, so we do not run it.
Col-Bandit~\cite{pony2026colbandit}, the closest measurement, times exhaustive CPU MaxSim as a baseline for an approximate method; Section~\ref{sec:intro} states how \benchname differs.

\paragraph{Engines.}
Vespa~\cite{bergum2024vespacolbert}, Qdrant~\cite{qdrant2026multivector}, LanceDB~\cite{lancedb2026multivector} and Weaviate~\cite{weaviate2026multivector} support multi-vector fields with a MaxSim comparison, usually as a rerank over candidates.
We do not benchmark engines: their latency includes storage, networking and query planning.

\paragraph{Benchmark methodology.}
Measurements in shared clouds vary between instances and over time~\cite{leitner2016patterns,uta2020bigdata}, and small changes in the environment can bias results~\cite{mytkowicz2009wrongdata}.
We follow common rules for reporting performance~\cite{hoefler2015scientific}: repeated processes, interleaved configurations, all individual timings, and uncertainty from both the workload and the execution.
For quality we use paired bootstrap tests over queries~\cite{sakai2006bootstrap,efron1993bootstrap}, a non-inferiority margin in the sense of one-sided equivalence testing~\cite{schuirmann1987tost}, and Holm's correction~\cite{holm1979simple}.
In the spirit of BEIR's zero-shot evaluation~\cite{thakur2021beir}, no tuning touched the BEIR sets.

\section{Scoring contracts}
\label{sec:contracts}

\begin{figure}[t]
\centering
\includegraphics[width=\linewidth]{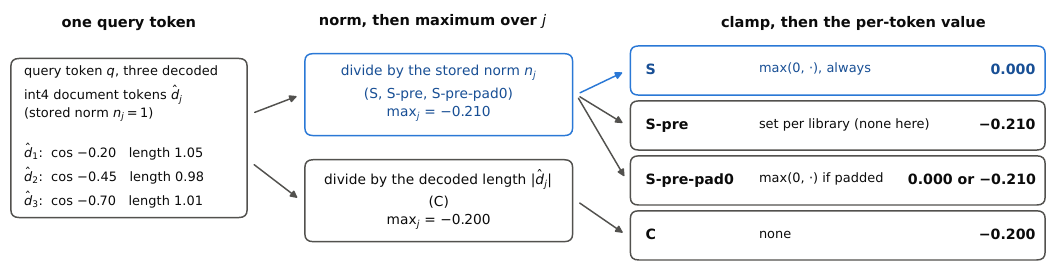}
\caption{\textbf{Four rules, different numbers for one token.} One query token against three decoded int4 document tokens with negative cosines (illustrative values, not data). S, S-pre and S-pre-pad0 divide by the stored norm $n_j = 1$ and keep the decoded length; C divides by the decoded length. The clamp then acts per rule: always in S, as set by each library in S-pre, only for a padded document (shorter than the call's longest) in S-pre-pad0, and never in C.}
\label{fig:contracts}
\end{figure}

All tested implementations compute ``MaxSim'', but they implement four different rules, and on int4 storage the rules give different numbers for the same call (Table~\ref{tab:contracts}, Figure~\ref{fig:contracts}).
We write $q_i$ for a raw query token (float32 as stored), $\hat d_j$ for a decoded int4 document token, $n_j$ for its stored norm before quantization, and $\epsilon = 10^{-8}$.
A score is always the mean over query tokens $i$ of a per-token maximum over document tokens $j$; ColBERT uses the sum, which ranks the same, and the adapters divide sums by the query length.
The per-token values of the three base rules are
\begin{align}
\text{S:}\quad & \max\Bigl(0,\ \max_j \frac{\langle q_i, \hat d_j\rangle}{\|q_i\|\,n_j + \epsilon}\Bigr), \label{eq:S}\\
\text{S-pre:}\quad & \max_j \Bigl\langle \frac{q_i}{\|q_i\|},\ \frac{\hat d_j}{n_j + \epsilon} \Bigr\rangle, \label{eq:Spre}\\
\text{C:}\quad & \max_j \cos(x_i, y_j), \label{eq:C}
\end{align}
where $x_i$ and $y_j$ are the vectors that the library receives. Table~\ref{tab:contracts} adds the clamp and padding of each rule.

\begin{table}[t]
\centering\small
\caption{\textbf{Four rules share one name.} Scoring contracts, per query token $i$. Every configuration is checked against a float64 reference of its own contract, computed from the raw int4 nibbles.}
\label{tab:contracts}
\begin{tabularx}{\linewidth}{lXl}
\toprule
contract & per-token value & used by \\
\midrule
S & Equation~(\ref{eq:S}); clamp always; float32 arithmetic on int4 storage & sweet-maxsim (all paths) \\
S-pre & Equation~(\ref{eq:Spre}); inputs scaled in float32 before the call; clamp set per configuration & NumPy, PyTorch, maxsim-cpu, NextPlaid, colbert-ai \\
S-pre-pad0 & as S-pre, but a document shorter than the call's longest document also gets $\max(0,\cdot)$ (zero padding times a mask) & PyLate (CPU path) \\
C & Equation~(\ref{eq:C}); no epsilon, no clamp; a zero vector has cosine 0 & NumKong \\
\bottomrule
\end{tabularx}
\end{table}

\paragraph{Why int4 storage separates S from C.}
S divides by the \emph{stored} norm $n_j$ of the float vector before quantization, while C divides by the length of the vector it receives, which for the libraries is the decoded and pre-scaled token.
Both models of this paper return token vectors of unit length, so $n_j = 1$, and on unquantized vectors the normalizing rules differ only by the epsilon and the clamp.
A decoded int4 token is not of unit length: on SciFact, the middle 80\% of decoded ColBERTv2 tokens have lengths between \nm{int4diag.scifact.colbertv2.lenp10} and \nm{int4diag.scifact.colbertv2.lenp90}.
So on int4 tokens, S keeps the decoded length in every similarity and C removes it, and the two rules rank candidates differently whenever their scores lie closer together than these length errors (Section~\ref{sec:contract-effects}).
NumKong is also approximate: per query token, an int8 screen picks one document token, and only that token is refined in higher precision~\cite{vardanian2026numkong}.
Its reported maximum can therefore come from a token that is not the true maximum.

\paragraph{Two references per library.}
For every library configuration we compute two references: (a) its contract on the configuration's actual input arrays, after its float32 scaling and its cast to bfloat16 or float16, and (b) the same contract on float64 data decoded from the nibbles.
The configuration's error against (a) is its \emph{implementation error}, and the difference (a)$-$(b) is the \emph{input-rounding effect}.
\emph{Contract effects} compare reference (b) with reference (b) of another contract, so no implementation error enters them.

\paragraph{Fixtures.}
A separate script builds hand-made cases byte by byte and computes their expected values with plain Python loops in float64; it shares no code with the benchmark.
The cases are:
\begin{itemize}\setlength\itemsep{0pt}
\item a negative best match (all cosines below 0), an opposite pair (cosine $-1$) and a stored norm 1.10 times the decoded norm;
\item a zero query token, a constant document token (scale 0), a zero document vector, and ragged candidates of 1, 3, 17 and 64 tokens in one call;
\item a padding case: one document of 256 tokens and 30 of 64 to 255 tokens in one call, with a query token whose best cosine is negative;
\item dimensions 96, 128 and 127.
\end{itemize}
Each configuration had to match its contract within its precision bound on every case before any timing on each machine; the bounds follow the input type, and NumKong, being approximate, has a bound of 0.15.
Cases that a configuration rejects (an odd dimension) count as unsupported, and cases whose inputs are undefined for a contract (a zero query token under S-pre) are informational.
\nm{fix.known.n} configurations recorded a known defect on the padding case instead of a pass: the two list-interface configurations of maxsim-cpu on AArch64 and NumKong's two float16 configurations on Intel (Section~\ref{sec:defects}).
They were timed, and every table marks their rows.

\section{LIRK-Bench: workloads, implementations and protocol}
\label{sec:bench}

\subsection{Workloads}
\label{sec:workload}

\benchname replays rerank calls: one query and its candidate documents, in the int4 storage format that the scorer reads (Appendix~\ref{app:replay} gives the byte layout).
Table~\ref{tab:workload} gives the call shapes of the four held-out workloads.

\begin{description}\setlength\itemsep{1pt}
\item[Agent.] Coding agents answered the \nm{split.agent.questions} held-out questions of the engine's retrieval benchmark (a frozen, stratified split, seed \nm{split.agent.seed}) about \nm{agent.repos.n} open-source repositories with the engine's search tools. We kept every unique search call and replayed it through the production search path with the production model (lateon-code, 128-dimensional tokens). A preload hook captured each MaxSim call. The set holds \nm{wl.agent-ho.calls} unique calls; duplicates are removed, so its shapes are not a request-frequency distribution.
\item[CodeSearchNet.] The held-out split of a six-language subset of the CodeSearchNet test splits~\cite{husain2019codesearchnet} (Python, JavaScript, Go, Ruby, Java and PHP, from the \texttt{semeru/code-text-*} mirrors; our code calls it GCSN, and it is not the GenCodeSearchNet benchmark of Diera et al.) gave \nm{wl.gcsn-ho.calls} calls, captured in the same way. Query texts that also occur in the development split were removed (item~\ref{dev:overlap}).
\item[Size sweep.] 84 cells: queries cut to 8, 32 or 64 tokens, pools of 1 to 4,096 documents, and documents at natural length or cut to 32, 128 or 512 tokens. All vectors are real held-out embeddings that a fixed seed (42) selects.
\item[BEIR.] SciFact~\cite{wadden2020scifact} and NFCorpus~\cite{boteva2016nfcorpus} from BEIR~\cite{thakur2021beir}, encoded on CPU with PyLate~\cite{chaffin2025pylatecikm} by two public models: answerai-colbert-small-v1~\cite{clavie2024answerai} (dimension 96) and ColBERTv2~\cite{santhanam2022colbertv2} (dimension 128). Queries keep the models' default length of 32 tokens. Candidates are the top $k \in \{10, 25, 50, 100, 200\}$ documents of BM25 (bm25s~\cite{lu2024bm25s}, default settings). Two datasets, two models and five values of $k$ give 20 sets; they are configurations of two datasets with 623 distinct test queries (300 SciFact and 323 NFCorpus), not 20 independent datasets.
\end{description}
The development sets come from the development splits of the same sources, and we used them for all tuning and configuration choices.
No query text or query embedding occurs in both a development and a held-out set.

\begin{table}[t]
\centering\scriptsize
\caption{\textbf{Rerank calls are small.} Call shapes of the held-out sets (unique calls). Median with the 10th--90th percentile in parentheses; for candidates per call, the 10th percentile and the maximum. Appendix~\ref{app:replay} gives the full percentiles. \pe: previously examined (Section~\ref{sec:protocol}).}
\label{tab:workload}
\begin{tabular}{lrrrrr}
\toprule
set & calls & query tokens & candidates per call & tokens per candidate & tokens per call \\
\midrule
Agent\pe & 2,004 & 15 (11--19) & 25 (9--1,511) & 318 (243--400) & 7,044 \\
CodeSearchNet\pe & 2,378 & 14 (9--20) & 20 (20--20) & 151 (110--209) & 3,020 \\
BEIR (20 sets) & 6,230 & 32 (32--32) & 50 (10--200) & 166 (154--245) & 9,227 \\
Size sweep\pe{} (84 cells) & 2,913 & 32 (8--64) & 16 (1--4,096) & 128 (32--512) & 2,048 \\
 
\bottomrule
\end{tabular}
\end{table}

\subsection{Implementations}
\label{sec:impl}

\paragraph{Libraries.}
We compare NumPy, PyTorch (padded batched and flat products, a segment reduction, and colbert-ai's packed product), maxsim-cpu~\cite{clavie2025maxsimcpu}, NextPlaid~\cite{lightonai2026nextplaid} and NumKong~\cite{vardanian2026numkong}.
PyLate's CPU scoring was re-implemented line by line, but no PyLate configuration was shortlisted on any CPU (Appendix~\ref{app:terms}).
A \emph{configuration} is one implementation in one setting: API variant, input type (float32, bfloat16 or float16) and thread budget.
The thread budgets are the library default, which was a candidate for every library, the physical or performance cores, and one.
On the development sets, a script chose per machine, library, input type and workload the two configurations with the smallest total time and the fastest one-thread configuration.
This \emph{shortlist} was frozen.
The BEIR family has no development data, so the script chose its configurations on the development sweep cells with 32 query tokens, the BEIR query length.
Every table shows, per library and input type, the faster of its two frozen configurations on the reported calls, a choice that can only favour the library.

The libraries get their best case: their inputs are the int4 storage decoded to float32, normalized, cast and packed outside the timer. A ``float32 library'' in this paper is therefore a scorer with float32 inputs decoded from the same int4 data, not a system that stores the original float32 vectors; Section~\ref{sec:quality} measures the loss against those originals separately.
So the float32 libraries score the same int4 data as our kernel.
NumPy and maxsim-cpu also ran ``int4-self'', decoding the int4 storage with NumPy inside the timed call.
NumKong has no batch interface, so besides its Python interface we looped its C kernel over the documents in Rust, and we looped NextPlaid's scorer the same way.
On x86 we call maxsim-cpu in 32-token query chunks, whose sums are exact, because its x86 build returns wrong scores for longer queries (Section~\ref{sec:defects}).
maxsim-cpu has no Linux AArch64 wheel and is missing on Graviton4.
NumPy linked OpenBLAS on every Linux machine, and we did not test MKL.

\paragraph{Our kernel.}
Our kernel, sweet-maxsim, is part of the open-source code-search engine sweet-search~\cite{sweetsearch_repo} and computes contract S directly on int4 storage.
It is written in Rust and called from Node.js through N-API in the product and through a C ABI from Python in this benchmark; both entry points compile the same source.
It is careful engineering, not a new algorithm.
Each design choice answers one need of small rerank calls:
\begin{itemize}\setlength\itemsep{0pt}
\item \emph{Few memory loads per multiply-add.} Register blocking keeps a 4 query $\times$ 4 document block of NEON accumulators on AArch64 (8 loads per 16 fused multiply-adds) and a 4 $\times$ 2 block with AVX2 on x86-64. An AVX-512 variant packs two of the four 8-lane accumulation chains per register.
\item \emph{No float32 copy of a document.} Each 64-token tile of a document is decoded once into a per-thread buffer and reused by all query blocks, so a document is never expanded to float32 as a whole.
\item \emph{No padding.} Candidates of different lengths share one call, and a descriptor of 10 integers per document points into shared buffers.
\item \emph{Short calls use all cores.} A worker pool has one thread per performance core (all logical CPUs on the Linux machines). The caller works from the first microsecond, and workers join without a lock and spin for 200\,$\mu$s before they park. Work is cut into whole-tile units, about four per thread, claimed largest first.
\item \emph{Reproducible scores.} The order of additions does not depend on the thread count or the work split. Each kernel change had to keep every score bit-identical on each platform over fixtures and every replayed development call.
\end{itemize}
Scores therefore differ between instruction sets by at most a few units in the last place, but not between thread budgets or runs (Appendix~\ref{app:tables}).
The storage cost is $\lceil \text{dim}/2\rceil + 12$ bytes per token: \nm{store.int4.bytes} bytes at dimension 128 against \nm{store.f32.bytes} for float32, \nm{store.ratio}$\times$ fewer storage bytes.

\subsection{Protocol}
\label{sec:protocol}

\paragraph{Timing modes.}
The five CPUs are Intel (Granite Rapids), AMD (Zen~5) and Graviton4 (Neoverse~V2) as cloud instances, an Apple M3 Max laptop and an AMD EPYC (Zen~3) virtual machine (Appendix~\ref{app:machines}).
Each configuration runs in its own process.
Library thread pools keep spinning after a call, so before each configuration the runner waits until machine CPU use is below 10\% (15\% on the Mac).
\emph{Warm} calls get input preparation, one untimed warm-up call and 5 timed repetitions per call; ``warm'' names this protocol only.
\emph{After a 5\,ms busy gap}, the main thread spins for 5\,ms before every call.
Worker pools that park after a short wait (ours: 200\,$\mu$s) have then parked, while pools that spin longer (OpenBLAS) may still be awake; this mode does not test cold caches or process start.
\emph{One thread} runs the frozen one-thread configurations, warm and not pinned to a core.
\emph{Parallel callers} run 1, 4 or 16 callers in one shared process or in one process each (Appendix~\ref{app:conc}).
Every configuration runs $R = 5$ process repetitions $\times$ 2 rounds, the second round in reversed order.
A call's latency is the median of its 10 run medians, and we keep every individual timing.

\paragraph{Ratios and the rule for ``faster''.}
A speed ratio is the geometric mean over calls of (library time / time of our kernel), so a ratio above 1 means that our kernel is faster.
The \emph{workload interval} is a 95\% cluster-bootstrap interval (10,000 resamples, seed 42) over repositories for Agent calls, queries for CodeSearchNet and BEIR calls, and calls for sweep cells.
With only \nm{agent.repos.n} repositories it can be too narrow, so Appendix~\ref{app:robust} adds per-repository ranges and the total-time ratio.
The \emph{leave-one-process-out} range shows how much one process repetition changes the ratio.
We call a library \emph{faster} only if its whole workload interval, all five leave-one-process-out estimates and all five single-process estimates lie below 1.
This descriptive rule was set during the analysis and is not corrected for the many comparisons; counts that use only the point estimate say ``ratio below 1''.
A replica instance of each cloud type moved the ratios by a median of \nm{replica.median}\% and at most \nm{replica.maxabs}\% (Appendix~\ref{app:robust}).

\paragraph{Correctness in every run.}
In every run, the harness checks the scores of the untimed warm-up call of every call against the reference of the configuration's contract.
Each call is therefore checked ten times per configuration.
For the BEIR sets every configuration stores all its scores, so each implementation gets its own quality curve.

\paragraph{Freeze and data labels.}
Before any held-out run we froze in one file the code, every adapter, the shortlists, the analysis scripts, the dataset definitions, the contracts, $R$, the quality margin, the four primary quality tests and the parallel-caller rates (Appendix~\ref{app:machines}).
The freeze file was committed on 16 October 2026 at 07:39 CEST (\texttt{a7d0ca48}), before the first held-out run started (EPYC, 07:41); the replica-naming fix and the re-written freeze file followed at 07:43 (item~\ref{dev:commits} of Appendix~\ref{app:deviations}).
These times come from our own commit and run logs and have no external timestamp, so we call the protocol hash-frozen, not pre-registered.
We read held-out results only as aggregates: no per-query or per-call held-out row was printed or inspected, and nothing was tuned after a held-out result was seen.
The tables come from analysis code written after the freeze, and Appendix~\ref{app:deviations} lists each difference from the frozen scripts.
Three labels mark the status of each result.
The Agent, CodeSearchNet and Size sweep sets are held out from development, but we had seen aggregate results on them before the freeze, and these aggregates are in the repository (\nolinkurl{eval/maxsim-bench/RESULTS.md}).
They are \emph{previously examined} (\pe) on every CPU, because a new CPU adds hardware coverage, not fresh queries.
Only the BEIR sets are \emph{fresh}: no one had examined them before the freeze, and no tuning touched them.
The mark \ph{} labels every analysis or check added after the freeze, such as contract C, the synthetic NumKong check, the 300-token check and the reruns.
None of them changes a frozen test result.

\section{Correctness and ranking quality}
\label{sec:quality}

\subsection{Defects}
\label{sec:defects}

Reference checks found two new defects in public libraries and confirmed a known one (Table~\ref{tab:defects}).
Apart from these, every exact configuration with float32 inputs stayed within \nm{err.exact.f32.max.sci} of its own reference on every call (Table~\ref{tab:correctness}).
We reported the two new defects upstream in October 2026: the NumKong maintainer acknowledged the AMX defect, and a fix by another contributor~\cite{numkong_pr409} was merged on 18 October 2026, after our freeze; the maxsim-cpu report is still open. Our measurements use the frozen NumKong \nm{ver.numkong} and do not show that the defect persists in later builds; we did not check which package release first contains the fix.

\begin{table}[t]
\centering\small
\setlength{\tabcolsep}{3pt}
\caption{\textbf{Two new defects and one known defect.} Defects that the reference checks found, with the trigger, the effect on scores and the upstream issue in its own words. The NaN shares are over the replayed Intel calls of NumKong's float16 configurations.}
\label{tab:defects}
\begin{tabularx}{\linewidth}{>{\raggedright\arraybackslash}p{0.15\linewidth}>{\raggedright\arraybackslash}X>{\raggedright\arraybackslash}X>{\raggedright\arraybackslash}p{0.28\linewidth}}
\toprule
library, build & trigger & effect & upstream issue \\
\midrule
NumKong \nm{ver.numkong}, AMX path (Intel) & 49 to 63 modulo 64 document token vectors in one kernel call, and every cosine of a query token negative & a padding column of the last tile wins: NaN, 0, 1 or very large values; NaN on \nm{nan.intel.numkong_native_f16.ho-warm.agent-ho}\% of Agent, \nm{nan.intel.numkong_native_f16.ho-warm.gcsn-ho}\% of CodeSearchNet and \nm{nan.intel.numkong_native_f16.ho-warm.beir}\% of BEIR calls & new; \#406, ``Bug: AMX MaxSim (sapphireamx) returns NaN / garbage when the document count mod 64 is 49--63 and every query--document cosine is negative''~\cite{numkong_issue406}; acknowledged; fix \#409 merged 2026-10-18, after the freeze \\
\addlinespace
maxsim-cpu \nm{ver.maxsimcpu}, AArch64 build & documents of different lengths in one call of the list interface, and a query token whose best cosine is negative & zero padding acts as a $\max(0,\cdot)$ clamp that depends on the other documents of the call; error up to \nm{err.maxsimcpu.m3max.max.sci} on the M3 Max & new; \#5, ``maxsim\_scores\_variable: zero padding clamps negative token maxima to 0 (non-libxsmm build, e.g. macOS arm64)''~\cite{maxsimcpu_issue5}; open \\
\addlinespace
maxsim-cpu \nm{ver.maxsimcpu}, x86 wheel & a query of more than 32 tokens and a document of 64 or more tokens (our reproducer) & wrong scores, up to the float32 maximum and infinity & known; \#1, ``random results with query tokens length $>$ 45''~\cite{maxsimcpu_issue1}, reported by another user in 2025 \\
\bottomrule
\end{tabularx}
\end{table}

\paragraph{NumKong on AMX (issue \#406).}
On CPUs with AMX, NumKong's packed MaxSim kernel scans all 16 columns of a partially filled last tile, so a padding column can win when every cosine of a query token is negative.
The padding fixture, which combines a negative best match with documents of 64 to 256 tokens, found the defect on the Intel machine.
A standalone script reproduced it on a second machine of the same type.
The defect also occurred on the replayed data, where NumKong's float32 configurations returned NaN on up to \nm{nan.intel.numkong_native_f32.ho-warm.sweep}\% of sweep calls as well; no configuration returned NaN on the CPUs without AMX.
Its other wrong values (0, 1, very large) are not NaN and can hide inside NumKong's approximation error, so the Intel NumKong rows include an unknown number of further defective calls, which we did not count.
Across runs, NumKong's Python configurations on Intel also returned different, sometimes very large scores for the same call, while every other configuration on every CPU returned bit-identical scores in all its runs.
Their timings stand as measured and carry the mark $\ast$ in the speed tables.
Their error and quality numbers do not describe NumKong's intended behaviour, so we take NumKong's quality from the AMD run.

\paragraph{maxsim-cpu on AArch64 (issue \#5).}
The list interface pads shorter documents with zero vectors inside a call, and a zero vector scores 0.
So for a query token whose best cosine is negative, the padded documents get 0 instead.
The padding fixture catches this on AArch64.
Its top document still agreed with the contract-S reference on every call, because S applies the same clamp on purpose.
We count it as a defect, not as a contract, because the same call gives different scores on the x86 and AArch64 builds and depends on the other documents in the call.

\paragraph{maxsim-cpu on x86 (issue \#1).}
For queries with more than 32 tokens, once a document has 64 or more tokens, the x86 wheel returned wrong scores.
Another user had reported this behaviour in 2025; our reference check found it independently, and we reproduced it on a second x86 CPU.
Its sums over 32-token query chunks are exact, so the benchmark calls it that way on x86.
A limit of 32 tokens lies above the 90th percentile of Agent and CodeSearchNet queries (Table~\ref{tab:workload}).

\subsection{Contract effects}
\label{sec:contract-effects}

On int4 tokens, contracts S and C pick a different top document on \nm{ce.beir.S-vs-C.differ}\% of BEIR calls, about one call in five (Table~\ref{tab:contract-effects}).
The clamp and the epsilon placement are negligible by comparison.
On Agent and CodeSearchNet calls, the two contracts keep the same top document on \nm{ce.agent-ho.S-vs-C.top1}\% and \nm{ce.gcsn-ho.S-vs-C.top1}\% of calls.
The clamp changes the top document on at most \nm{ce.clamp.change.max}\% of calls of any set, and the epsilon placement changes no score by more than \nm{ce.epsilon.maxabs.sci}.
So almost all of the S--C difference comes from normalization: C divides by the decoded length and S does not (Section~\ref{sec:contracts}).
The two rules diverge most on BEIR calls.
The input casts of the libraries are a smaller effect: rounding the inputs to bfloat16 changes scores by up to \nm{ce.bf16.maxabs.sci}.
NumKong's cosine of the received vectors and PyLate's zero padding are design choices, not defects, and these numbers measure them reference against reference.

\subsection{Model margins and quality}
\label{sec:margins}

The int4 rule passed the non-inferiority test fixed before the held-out runs for ColBERTv2 and failed it for answerai-colbert-small (Table~\ref{tab:quality}).
Before the freeze we fixed four primary comparisons (both models on both datasets, $k = 100$), a margin of $\delta = 0.01$ absolute nDCG@10, and the decision rule.
The test compares the nDCG@10 of our kernel's own recorded scores with that of float32 scores, which score the float32 vectors in float64 without clamp.
``No material loss'' holds for a set only if two conditions hold.
The lower bound of the paired-bootstrap 95\% interval of the difference (our kernel minus float32) must lie above $-\delta$, and the Holm-adjusted one-sided $p$ for a loss of at least $\delta$ must lie below 0.05. With $B = 10{,}000$ bootstrap means $m_b$ of the difference and its observed mean $\bar d$, the $p$-value shifts the bootstrap distribution to the null: $p = (1 + \#\{b : m_b - \bar d \ge \bar d + \delta\})/(B + 1)$.
The interval condition acts at a one-sided level of 0.025 per set and the Holm condition at a family level of 0.05, so neither a wide interval nor a single small $p$ decides alone.
With 10,000 resamples and the Holm factor 4, the smallest possible $p$ is \nm{q.intel.scifact.colbertv2.p}.
The margin is \nm{delta.share.scifact}\% of the SciFact and \nm{delta.share.nfcorpus}\% of the NFCorpus baseline for ColBERTv2, and it was set by the authors, not derived from an application.
The verdicts do not depend on its exact value: ColBERTv2 passes the interval condition for any $\delta$ above \nm{q.intel.nfcorpus.colbertv2.lo.abs}, and answerai-colbert-small fails it for any $\delta$ below \nm{q.intel.scifact.answersmall.lo.abs}.
The test gave the same values on all five CPUs, because the kernel's rankings are almost the same on all of them (Appendix~\ref{app:tables}), so the CPUs are not independent replications.

\begin{table}[t]
\centering\scriptsize
\setlength{\tabcolsep}{3pt}
\caption{\textbf{The int4 rule passes on ColBERTv2 and fails on answerai-colbert-small.} nDCG@10 at $k = 100$ on the fresh BEIR sets. BM25: candidate order. F: float32 vectors in float64, no clamp. K: our kernel (contract S on int4). Primary test: K $-$ F, its relative value, the lower 95\% bound (paired bootstrap over queries, 10,000 resamples, seed 42), the Holm-adjusted one-sided $p$ (\nm{q.intel.scifact.colbertv2.p} is the smallest value possible) and the verdict at $\delta = 0.01$ (\cmark: no material loss; red: a loss). C-b\ph: contract C on the same int4 data. NumKong: AMD run, float32 inputs.}
\label{tab:quality}
\begin{tabular}{llrrrrrrrcrr}
\toprule
& & & & & \multicolumn{5}{c}{primary test} & & \\
\cmidrule(lr){6-10}
dataset & model & BM25 & F & K & K $-$ F & relative & lower bound & Holm $p$ & verdict & C-b\ph & NumKong \\
\midrule
SciFact & ColBERTv2 & 0.6617 & 0.6444 & 0.6451 & {$+0.0006$} & $+0.10$\% & $-0.0006$ & 0.0004 & \cmark & 0.6446 & 0.6335 \\
NFCorpus & ColBERTv2 & 0.3064 & 0.3241 & 0.3234 & {$-0.0007$} & $-0.21$\% & $-0.0021$ & 0.0004 & \cmark & 0.3229 & 0.3208 \\
SciFact & answerai-colbert-small & 0.6617 & 0.7282 & 0.6998 & \loss{$-0.0285$} & $-3.91$\% & $-0.0497$ & 1.0000 & \xmark & 0.7190 & 0.3359 \\
NFCorpus & answerai-colbert-small & 0.3064 & 0.3448 & 0.2714 & \loss{$-0.0734$} & $-21.29$\% & $-0.0890$ & 1.0000 & \xmark & 0.3379 & 0.1762 \\
 
\bottomrule
\end{tabular}
\end{table}

For answerai-colbert-small, the difference to float32 is $\nm{q.intel.scifact.answersmall.diff}$ on SciFact and $\nm{q.intel.nfcorpus.answersmall.diff}$ on NFCorpus, losses of \nm{r.q.intel.scifact.answersmall.relabs}\% and \nm{r.q.intel.nfcorpus.answersmall.relabs}\%.
On NFCorpus this reranking is worse than the BM25 order itself (\nm{nd3.nfcorpus.answersmall.K} against \nm{nd3.nfcorpus.answersmall.bm25}).
For ColBERTv2, the difference to float32 is $\nm{q.intel.scifact.colbertv2.diff}$ and $\nm{q.intel.nfcorpus.colbertv2.diff}$.
This result also holds for documents encoded at 300 instead of 180 tokens, which raises ColBERTv2's absolute values to near the published ones~\cite{santhanam2022colbertv2} (Appendix~\ref{app:doclen}).

\paragraph{Where the loss comes from\ph.}
The clamp changes no nDCG@10 value, and the kernel's floating-point arithmetic changes none at four decimals.
Our kernel's nDCG@10 equals that of the float64 reference of contract S on the decoded int4 data in every cell, on every CPU and $k$.
The loss therefore enters with int4 storage under contract S, which keeps the length of each decoded token.
That length error is similar for both models.
On SciFact, the middle 80\% of decoded tokens lie between \nm{int4diag.scifact.colbertv2.lenp10} and \nm{int4diag.scifact.colbertv2.lenp90} for ColBERTv2 and between \nm{int4diag.scifact.answersmall.lenp10} and \nm{int4diag.scifact.answersmall.lenp90} for answerai-colbert-small.
The direction error of a decoded token (median cosine \nm{int4diag.scifact.colbertv2.cos} with the stored vector) affects contracts S and C alike, while the length error affects only S.
The models differ in their score margins.
For answerai-colbert-small, the median gap between the first and the tenth candidate score is \nm{r.margin.nfcorpus.answersmall}\% (NFCorpus) and \nm{r.margin.scifact.answersmall}\% (SciFact) of the first score.
For ColBERTv2 it is \nm{r.margin.scifact.colbertv2}\% and \nm{r.margin.nfcorpus.colbertv2}\%.
A length error of this size can thus reorder answerai-colbert-small's candidates much more often than ColBERTv2's.
This explanation is consistent with the data but not tested directly, and the first-to-tenth gap is a coarse measure.
Contract C on the same int4 data removes the length error and most of the loss.
It gives \nm{nd3.scifact.answersmall.Cb} on SciFact and \nm{nd3.nfcorpus.answersmall.Cb} on NFCorpus, against float32 values of \nm{nd3.scifact.answersmall.F} and \nm{nd3.nfcorpus.answersmall.F}.
It still fails the margin on both sets, with differences to float32 of $\nm{ph.scifact.answersmall.Cb.diff}$ [$\nm{ph.scifact.answersmall.Cb.lo}$, $\nm{ph.scifact.answersmall.Cb.hi}$] and $\nm{ph.nfcorpus.answersmall.Cb.diff}$ [$\nm{ph.nfcorpus.answersmall.Cb.lo}$, $\nm{ph.nfcorpus.answersmall.Cb.hi}$], losses of \nm{rel.Cb.scifact.answersmall}\% and \nm{rel.Cb.nfcorpus.answersmall}\%.
We found the loss on the fresh held-out data, so any changed scoring rule needs new data for its own test.

\paragraph{NumKong's quality.}
On answerai-colbert-small, NumKong reached about half of the exact score of its own contract, so its approximation, not its contract, causes the loss.
Its own scores reached \nm{nd3.scifact.answersmall.NK} on SciFact and \nm{nd3.nfcorpus.answersmall.NK} on NFCorpus, below the BM25 order on both sets.
The exact value of its own contract on the same inputs is \nm{nd3.scifact.answersmall.Ca} and \nm{nd3.nfcorpus.answersmall.Ca}, so NumKong reached \nm{nkshare.scifact.answersmall}\% and \nm{nkshare.nfcorpus.answersmall}\% of it.
With ColBERTv2 the loss was at most \nm{rel.NK.scifact.colbertv2}\% (\nm{nd3.scifact.colbertv2.NK} against \nm{nd3.scifact.colbertv2.Ca} on SciFact).
On BEIR calls its top document agreed with the reference of its own contract and inputs on only \nm{nk.top1own.beir.min}--\nm{nk.top1own.beir.max}\% of calls, against \nm{nk.top1own.agent-ho.min}--\nm{nk.top1own.agent-ho.max}\% on Agent calls.
Against contract S the shares were \nm{nk.top1S.beir.min}--\nm{nk.top1S.beir.max}\% and \nm{nk.top1S.agent-ho.max}\%, and its bfloat16 path on Intel, which uses AMX and returned no NaN, reached \nm{nk.top1S.intel.bf16.beir}\% on BEIR calls.
A synthetic check\ph{} shows that its order collapses as candidate scores move closer (Figure~\ref{fig:quality}b).
Our Rust loop and NumKong's own Python interface returned identical scores, so the adapter is not the cause.
A sweep over \nm{nkgap.levels} levels of spread (40 queries of 32 tokens against 100 candidates of 160 tokens per point, float32 inputs) shows the transition.
The median rank correlation stayed at or below \nm{nkgap.low.rho.max} for gaps below \nm{nkgap.low.threshold}\% and reached \nm{nkgap.random.rho.min}--\nm{nkgap.random.rho.max} for random vectors, at a gap of about \nm{nkgap.random.gap}\%, at both dimensions 96 and 128.
The two models' margins lie on either side of that curve: answerai-colbert-small's on its steep part, ColBERTv2's far to its right.

\begin{figure}[t]
\centering
\includegraphics[width=\linewidth]{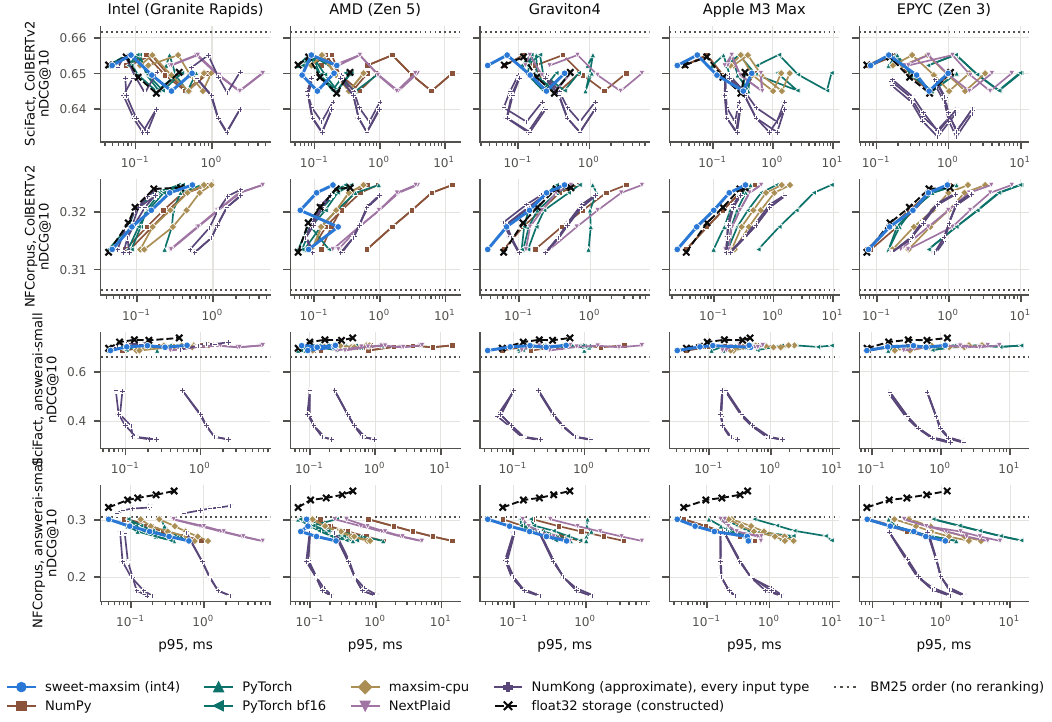}
\caption{\textbf{A faster scorer rarely buys a larger $k$.} nDCG@10 against the per-request p95 of the timed scoring call on the fresh BEIR sets, one point per $k \in \{10, 25, 50, 100, 200\}$, for all frozen configurations except int4-self. Dashed: float32 storage, constructed from F quality and the time of the fastest frozen exact float32 library. Dotted: the BM25 order. Read across a row: at equal p95, a higher point ranks better.}
\label{fig:budget}
\end{figure}

\paragraph{Quality per latency budget.}
A faster scorer can rerank more candidates in the same time, but our kernel reached a larger $k$ than every exact library only on AMD, and only at the lower of two budgets (Figure~\ref{fig:budget}, Table~\ref{tab:budget}).
The budget is the per-request p95 of the timed scoring call over all timed repetitions of the BEIR calls, not a service-request distribution.
It covers only the scoring call, because the libraries decode and cast outside their timer.
At a p95 of 0.25\,ms, our kernel reached a larger $k$ than every exact library on AMD; at 0.5\,ms the best exact library there reached the same $k$.
On Intel, PyTorch reached a larger $k$ at both budgets, and on Graviton4, the M3 Max and the EPYC the best exact library reached the same or a larger $k$.
For answerai-colbert-small, a constructed estimate for float32 storage lies above every int4 configuration at the same budget on every CPU, because of the loss above.
This estimate pairs the float32 quality with the time of the fastest exact float32 library, so no single run produced its points.
It assumes that a library's time does not depend on the vector values and that its nDCG@10 would equal the float32 value.
A check on the M3 Max\ph{} supports both assumptions: NumPy and PyTorch gave nDCG@10 equal to the float32 value on the original float32 vectors, and their p95 there was \nm{f32d.ratio.min}--\nm{f32d.ratio.max}$\times$ their p95 on the decoded vectors.
For ColBERTv2, more candidates do not always help: on SciFact, nDCG@10 is highest at $k = \nm{bestk.scifact.colbertv2}$.
NumKong reached $k = \nm{budget.nk.cloud.k025}$ within 0.25\,ms on the three cloud CPUs.
On Intel, its bfloat16 path, which uses AMX, gave better quality than our kernel with answerai-colbert-small at a lower p95.

\section{CPU speed across operating regimes}
\label{sec:speed}

\subsection{Warm calls}
\label{sec:warm}

\begin{figure}[t]
\centering
\includegraphics[width=\linewidth]{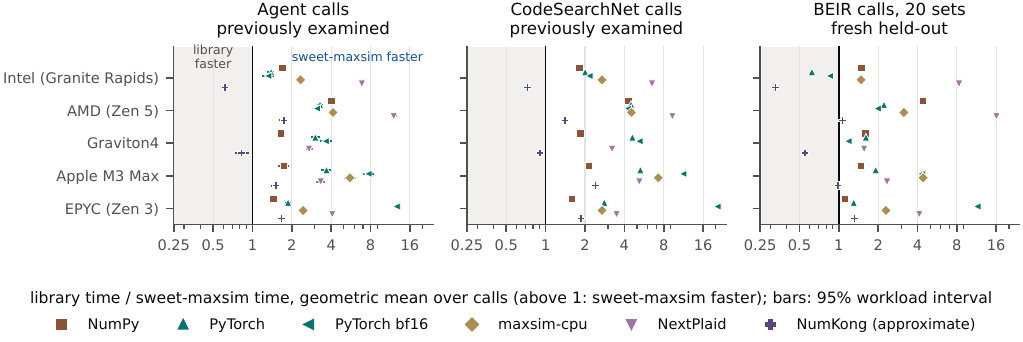}
\caption{\textbf{Most library markers lie right of 1.} Warm speed ratios (library time / time of our kernel; right of the line: our kernel faster) with the 95\% workload interval, per CPU and set. Each library at the faster of its two frozen configurations; NumKong at its fastest input type. Agent and CodeSearchNet calls: previously examined; BEIR: fresh held-out.}
\label{fig:ratios}
\end{figure}

With warm calls, our kernel was faster than every exact float32 library on the captured Agent and CodeSearchNet calls on all five CPUs, and on the fresh BEIR calls on four of them (Table~\ref{tab:warm}, Figure~\ref{fig:ratios}).
The fastest exact float32 library needed \nm{r.best.warm.agent.min}--\nm{r.best.warm.agent.max}$\times$ our kernel's time on Agent calls and \nm{r.best.warm.gcsn.min}--\nm{r.best.warm.gcsn.max}$\times$ on CodeSearchNet calls.
On BEIR calls, the closest float32 library needed \nm{r.best.warm.beir.nointel.min}--\nm{r.best.warm.beir.nointel.max}$\times$ the time on AMD, Graviton4, the M3 Max and the EPYC.
On Intel BEIR calls, PyTorch with float32 inputs in its padded flat layout was faster, at \nm{warm.intel.beir.torch.f32}$\times$ our kernel's time.
This is the second of its two frozen configurations for that workload; the first was slower than our kernel.
BEIR calls are the largest of the replayed calls, with 32 query tokens and a median of \nm{wl.beir.pool50} candidates (Table~\ref{tab:workload}).
PyTorch with bfloat16 inputs, which can use the AMX tile unit on Intel, was also faster on Intel BEIR calls (\nm{warm.intel.beir.torch.bf16}$\times$).
Its rounded inputs change scores by up to \nm{ce.bf16.maxabs.sci} (Section~\ref{sec:contract-effects}), and its own arithmetic adds an error of similar size (Table~\ref{tab:correctness}).
Each library is at the faster of its two frozen configurations, so ``all cores'' is not always the tested condition: on the M3 Max, several libraries are fastest with one thread.
NumKong, which approximates the maximum, was faster on Intel and Graviton4 (Section~\ref{sec:others}).

\begin{table}[t]
\centering\scriptsize
\setlength{\tabcolsep}{2.6pt}
\caption{\textbf{Warm calls: our kernel is faster on most CPU--set pairs.} Library time / time of our kernel, geometric mean over calls (above 1: our kernel faster), with the 95\% workload interval below. Each library at the faster of its two frozen configurations; NumKong ($\dagger$, approximate) at its fastest input type. Red bold: the library is faster by the rule of Section~\ref{sec:protocol}. $\ast$: invalid scores on part of the calls (Section~\ref{sec:defects}). On the EPYC this protocol handicapped NumKong (Section~\ref{sec:others}); the other CPUs were not checked. BEIR: 20 sets pooled, \nm{beir.clusters} query clusters, fresh. \pe: previously examined. prev./prod.\ path: the engine's previous and current Node.js product paths (Appendix~\ref{app:product}).}
\label{tab:warm}
\begin{tabular}{llrrrrrrrrr}
\toprule
CPU & set & calls & NumPy & PyTorch & PyTorch bf16 & maxsim-cpu & NextPlaid & NumKong$^\dagger$ & prev.\ path & prod.\ path \\
\midrule
Intel & Agent\pe & 2004 & \rr{1.69}{1.67}{1.70} & \rr{1.39}{1.30}{1.46} & \rr{1.32}{1.18}{1.45} & \rr{2.33}{2.25}{2.44} & \rr{6.87}{6.67}{7.04} & \rr{\loss{0.61}$^\ast$}{0.60}{0.63} & \rr{5.14}{4.98}{5.34} & \rr{1.08}{1.07}{1.09} \\
 & CodeSearchNet\pe & 2378 & \rr{1.82}{1.81}{1.82} & \rr{2.01}{1.99}{2.02} & \rr{2.16}{2.14}{2.17} & \rr{2.70}{2.67}{2.72} & \rr{6.51}{6.43}{6.58} & \rr{\loss{0.72}$^\ast$}{0.72}{0.73} & \rr{6.52}{6.48}{6.56} & \rr{1.15}{1.15}{1.15} \\
 & BEIR & 6230 & \rr{1.49}{1.49}{1.49} & \rr{\loss{0.62}}{0.62}{0.62} & \rr{\loss{0.85}}{0.85}{0.86} & \rr{1.48}{1.48}{1.48} & \rr{8.31}{8.28}{8.33} & \rr{\loss{0.33}$^\ast$}{0.33}{0.33} & -- & \rr{1.06}{1.06}{1.06} \\
\addlinespace
AMD & Agent\pe & 2004 & \rr{4.02}{3.93}{4.11} & \rr{3.28}{3.13}{3.45} & \rr{3.10}{2.86}{3.34} & \rr{4.13}{4.01}{4.25} & \rr{12.04}{11.49}{12.66} & \rr{1.73}{1.60}{1.85} & \rr{6.28}{6.07}{6.51} & \rr{1.17}{1.14}{1.22} \\
 & CodeSearchNet\pe & 2378 & \rr{4.30}{4.27}{4.33} & \rr{4.50}{4.47}{4.53} & \rr{4.25}{4.23}{4.28} & \rr{4.53}{4.50}{4.56} & \rr{9.32}{9.16}{9.48} & \rr{1.41}{1.40}{1.41} & \rr{7.10}{7.06}{7.14} & \rr{1.23}{1.23}{1.24} \\
 & BEIR & 6230 & \rr{4.39}{4.36}{4.42} & \rr{2.22}{2.20}{2.23} & \rr{1.98}{1.96}{1.99} & \rr{3.14}{3.13}{3.16} & \rr{16.04}{15.93}{16.14} & \rr{1.06}{1.05}{1.07} & -- & \rr{1.12}{1.12}{1.13} \\
\addlinespace
Graviton4 & Agent\pe & 2004 & \rr{1.65}{1.63}{1.68} & \rr{3.02}{2.81}{3.27} & \rr{3.62}{3.27}{4.04} & -- & \rr{2.71}{2.57}{2.88} & \rr{\loss{0.82}}{0.74}{0.94} & \rr{3.58}{3.39}{3.81} & \rr{1.15}{1.14}{1.17} \\
 & CodeSearchNet\pe & 2378 & \rr{1.84}{1.83}{1.85} & \rr{4.61}{4.58}{4.64} & \rr{5.19}{5.15}{5.24} & -- & \rr{3.23}{3.19}{3.26} & \rr{\loss{0.90}}{0.90}{0.91} & \rr{5.39}{5.35}{5.43} & \rr{1.22}{1.22}{1.22} \\
 & BEIR & 6230 & \rr{1.60}{1.59}{1.60} & \rr{1.61}{1.61}{1.62} & \rr{1.18}{1.18}{1.19} & -- & \rr{1.56}{1.56}{1.57} & \rr{\loss{0.55}}{0.55}{0.55} & -- & \rr{1.09}{1.09}{1.09} \\
\addlinespace
M3 Max & Agent\pe & 2004 & \rr{1.73}{1.56}{1.92} & \rr{3.68}{3.35}{4.00} & \rr{7.69}{7.02}{8.47} & \rr{5.57}{4.99}{6.14} & \rr{3.33}{3.04}{3.59} & \rr{1.52}{1.38}{1.64} & \rr{3.44}{3.17}{3.70} & \rr{1.08}{1.07}{1.10} \\
 & CodeSearchNet\pe & 2378 & \rr{2.14}{2.13}{2.16} & \rr{5.31}{5.29}{5.32} & \rr{11.27}{11.19}{11.34} & \rr{7.27}{7.22}{7.33} & \rr{5.20}{5.16}{5.24} & \rr{2.41}{2.39}{2.42} & \rr{4.80}{4.77}{4.84} & \rr{1.08}{1.08}{1.08} \\
 & BEIR & 6230 & \rr{1.48}{1.47}{1.48} & \rr{1.92}{1.91}{1.93} & \rr{4.29}{4.28}{4.30} & \rr{4.41}{4.40}{4.42} & \rr{2.34}{2.33}{2.34} & \rr{0.99}{0.98}{0.99} & -- & \rr{1.06}{1.05}{1.06} \\
\addlinespace
EPYC & Agent\pe & 2004 & \rr{1.44}{1.40}{1.47} & \rr{1.87}{1.76}{1.97} & \rr{12.64}{12.06}{13.21} & \rr{2.44}{2.40}{2.51} & \rr{4.08}{3.92}{4.22} & \rr{1.67}{1.62}{1.72} & \rr{4.16}{4.04}{4.29} & \rr{1.16}{1.15}{1.18} \\
 & CodeSearchNet\pe & 2378 & \rr{1.59}{1.58}{1.60} & \rr{2.81}{2.79}{2.84} & \rr{20.56}{20.36}{20.75} & \rr{2.70}{2.69}{2.72} & \rr{3.49}{3.44}{3.53} & \rr{1.87}{1.86}{1.88} & \rr{5.10}{5.06}{5.14} & \rr{1.22}{1.21}{1.22} \\
 & BEIR & 6230 & \rr{1.12}{1.11}{1.12} & \rr{1.30}{1.30}{1.31} & \rr{11.45}{11.38}{11.51} & \rr{2.29}{2.29}{2.30} & \rr{4.13}{4.11}{4.15} & \rr{1.32}{1.31}{1.33} & -- & \rr{1.15}{1.14}{1.15} \\
\addlinespace
 
\bottomrule
\end{tabular}
\end{table}

\subsection{Call shapes}
\label{sec:sweep}

\begin{figure}[t]
\centering
\includegraphics[width=\linewidth]{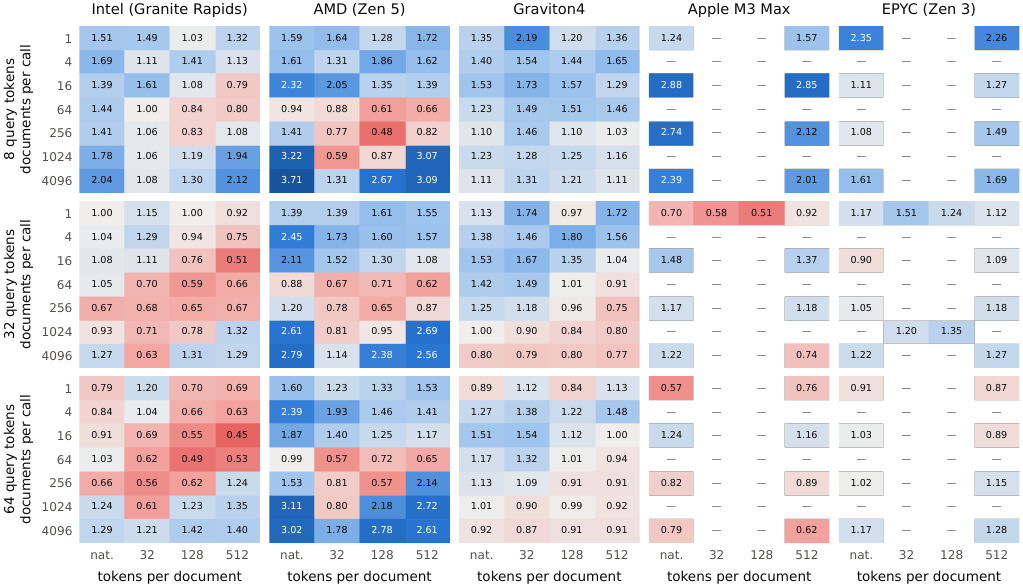}
\caption{\textbf{Losses form bands of call shape.} Size sweep (previously examined), warm: fastest frozen exact float32 library / our kernel per cell, geometric mean over the cell's calls. Blue: our kernel faster; red: the library faster; log colour scale centred on 1. Columns: CPUs; rows: query tokens; inside each panel, documents per call against tokens per document. ``---'': cell not run (reduced local grid).}
\label{fig:sweep}
\end{figure}

Our kernel did not win at every call size: its losses form bands of call shapes, and the bands differ by CPU (Figure~\ref{fig:sweep}).
The fastest frozen exact float32 library had a ratio below 1 in \nm{sweep.intel.lose} of \nm{sweep.intel.cells} sweep cells on Intel, \nm{sweep.amd.lose} on AMD and \nm{sweep.arm.lose} on Graviton4.
On the M3 Max and the EPYC, whose reduced grids were fixed before any result (item~\ref{dev:grid}), this was \nm{sweep.m3max.lose} of \nm{sweep.m3max.cells} and \nm{sweep.epyc.lose} of \nm{sweep.epyc.cells} cells.
On Intel, every loss is to PyTorch, mostly with 32 or 64 query tokens and at pool sizes from 1 to 4,096 documents.
On AMD, PyTorch was faster for pools of 64 to 1,024 short documents at every query length, while our kernel was faster for smaller and larger pools.
This band lies above the 90th percentile of Agent pools and above every CodeSearchNet pool, but such pools occur in BEIR-like reranking (Table~\ref{tab:workload}).
On Graviton4, the losses lie at 32 and 64 query tokens, mostly with 256 to 4,096 documents (PyTorch) and with single documents (NumPy).
On the M3 Max, maxsim-cpu and PyTorch, both on Apple Accelerate, were faster for single documents with 32 or 64 query tokens and for the largest pools.
At 8 query tokens, our kernel was faster in every cell on Graviton4 and the M3 Max.

\subsection{Where other libraries are faster}
\label{sec:others}

Another library was faster than our kernel in each of the following nine regimes.
Counted over CPUs, modes, sets or sweep cells, libraries and input types, \nm{losses.total} cases have a ratio below 1 (Table~\ref{tab:losses}).
\begin{enumerate}\setlength\itemsep{1pt}
\item \textbf{PyTorch on BEIR calls.} On Intel, PyTorch with float32 inputs needed \nm{warm.intel.beir.torch.f32}$\times$ our kernel's time and was faster on \nm{beirset.intel.PyTorch.f32} of 20 BEIR sets (Table~\ref{tab:warm}). Set by set, PyTorch with bfloat16 inputs was faster on \nm{beirset.intel.PyTorch.bf16} sets on Intel and \nm{beirset.arm.PyTorch.bf16} on Graviton4, PyTorch with float32 inputs on \nm{beirset.m3max.PyTorch.f32} on the M3 Max, and NumPy on \nm{beirset.epyc.NumPy.f32} on the EPYC.
\item \textbf{Call shapes.} Counting bfloat16 libraries too, an exact library had a ratio below 1 in \nm{sweep.intel.loseany} (Intel), \nm{sweep.amd.loseany} (AMD), \nm{sweep.arm.loseany} (Graviton4), \nm{sweep.m3max.loseany} (M3 Max) and \nm{sweep.epyc.loseany} (EPYC) sweep cells (Figure~\ref{fig:sweep}). The worst was \nm{sweep.intel.worstany}$\times$ (Intel, \nm{sweep.intel.worstany.where}).
\item \textbf{NumKong, approximate.} NumKong was faster on all three sets on Intel, where part of its outputs were invalid, and on Graviton4; it was also faster on \nm{beirset.amd.NumKong.f32} of 20 BEIR sets on AMD and in \nm{nksweep.m3max} (M3 Max) to \nm{nksweep.intel} (Intel) sweep cells. On Intel, its bfloat16 path gave better quality than our kernel with answerai-colbert-small at a lower p95 (Section~\ref{sec:margins}).
\item \textbf{Total time.} Weighted by total time instead of the geometric mean, \nm{totalflip.n} BEIR rows of approximate or bfloat16 configurations change sides of 1, but no exact float32 row does (Appendix~\ref{app:robust}).
\item \textbf{After a 5\,ms busy gap.} NumPy was faster than the bare kernel on Intel, Graviton4, the M3 Max and the EPYC, in a mode in which our worker pool has parked (Table~\ref{tab:regimes}). The prewarm call of the product path closes the gap on Intel and M3 Max Agent calls but not on the EPYC (Appendix~\ref{app:product}).
\item \textbf{One thread.} With one thread each, a library was faster on BEIR calls on every CPU (Table~\ref{tab:regimes}). On the M3 Max it was faster on every set, because Accelerate runs matrix products on the AMX coprocessor whatever the thread limit.
\item \textbf{Parallel callers\ph.} With 16 callers in one shared process, an exact library had the higher throughput in \nm{conc.n16.threads.lost} of \nm{conc.pairs} CPU--workload pairs, and our kernel's throughput fell by \nm{conc.thrdrop.min}--\nm{conc.thrdrop.max}\% from one caller (Table~\ref{tab:regimes}). With one process per caller this was \nm{conc.n16.procs.lost} of \nm{conc.pairs}, while NumKong had the higher throughput in \nm{conc.n16.procs.nklost} of \nm{conc.pairs} pairs; in the open loop the best exact library had the lower p99 in \nm{conc.open.lost} pairs (Appendix~\ref{app:conc}).
\item \textbf{Quality per budget.} On Intel, PyTorch reached a larger $k$ than our kernel in \nm{budget.intel.libbigger.n} of \nm{budget.intel.readings.n} budget readings, and on Graviton4 in \nm{budget.arm.libbigger.n}. With answerai-colbert-small, float32 storage gave better quality at every budget on every CPU (Section~\ref{sec:margins}).
\item \textbf{Quality of the int4 contract.} Contract S on int4 storage lost \nm{r.q.intel.scifact.answersmall.relabs}\% and \nm{r.q.intel.nfcorpus.answersmall.relabs}\% of the nDCG@10 (relative) for answerai-colbert-small and ranked worse than BM25 alone on NFCorpus (Table~\ref{tab:quality}). Every float32 library on the same int4 data inherits this loss, while a system that stores float32 does not.
\end{enumerate}

\begin{table}[t]
\centering\scriptsize
\setlength{\tabcolsep}{3pt}
\caption{\textbf{Outside warm all-core calls, libraries often win.} Best exact library (any input type) against our kernel, as A / C / B for Agent\pe, CodeSearchNet\pe{} and BEIR calls. Busy gap and one thread: library time / our kernel's time. 16 callers\ph: our kernel's throughput / the library's. Above 1: our kernel faster; red: below 1. int4-self: range for NumPy and maxsim-cpu decoding int4 in their timed call. Bytes per stored token: our kernel / NumPy float32. ``--'': not run.}
\label{tab:regimes}
\begin{tabular}{lllllll}
\toprule
CPU & 5\,ms busy gap & one thread & 16 callers, one process & 16 callers, own processes & int4-self & bytes per token \\
& A / C / B & A / C / B & A / C & A / C & & \\
\midrule
Intel & \loss{0.61} / \loss{0.50} / \loss{0.79} & 1.14 / 1.26 / \loss{0.83} & 1.05 / \loss{0.96} & 1.43 / 1.45 & 13--25 & 76 / 520 \\
AMD & 1.40 / 1.34 / 1.18 & 1.08 / 1.06 / \loss{0.77} & 1.03 / \loss{0.81} & 2.28 / 2.20 & 22--38 & 76 / 520 \\
Graviton4 & \loss{0.94} / \loss{0.82} / 1.28 & 1.12 / 1.17 / \loss{0.83} & \loss{0.72} / \loss{0.78} & 1.19 / 1.27 & 14--22 & 76 / 520 \\
M3 Max & \loss{0.92} / \loss{0.74} / -- & \loss{0.24} / \loss{0.28} / \loss{0.16} & 1.13 / \loss{0.88} & 1.63 / 2.01 & 12--39 & 77 / 593 \\
EPYC & \loss{0.71} / \loss{0.69} / -- & 1.11 / 1.23 / \loss{0.88} & \loss{0.80} / \loss{0.74} & 1.16 / 1.15 & 7--18 & 76 / 520 \\
 
\bottomrule
\end{tabular}
\end{table}

On the EPYC, the warm protocol also handicapped NumKong\ph: its native configuration ran about \nm{prot.nk.handicap}$\times$ slower than with distinct calls timed back to back.
NumKong then needed \nm{prot.nk.main.ratio}$\times$ our kernel's time under the warm protocol and \nm{prot.nk.A.ratio}$\times$ back to back, while the exact libraries became slower, not faster, without the warm-up call (Appendix~\ref{app:floor}).
For the exact libraries, the smallest possible call\ph{} took \nm{range.floor.exact.min}--\nm{range.floor.exact.max}\% of a median Agent call's time.
In all \nm{floor.beyond.n} CPU--library pairs where our kernel's median call was shorter, the library's median call minus its smallest call still took at least \nm{floor.beyond.min}$\times$ our kernel's whole median call, although this probe does not decompose the cost of a call (Appendix~\ref{app:floor}).

\subsection{The share of MaxSim in a search}
\label{sec:pipeline}

In sweet-search's search path on the M3 Max, the kernel took a median of \nm{pipe.maxsim.med}\% of the time of a held-out agent search call and \nm{pipe.maxsim.p90}\% at the 90th percentile (Appendix~\ref{app:product}).
This share supports no end-to-end speed-up claim, and it does not show that a slower kernel would be acceptable elsewhere.
Candidate fetch and query encoding took most of the time, with medians of \nm{pipe.fetch.med}\% and \nm{pipe.encoding.med}\% of a call.
The speed differences above therefore matter where MaxSim is a larger share of a search: with many more candidates per call (Section~\ref{sec:sweep}), with many callers (Appendix~\ref{app:conc}), or behind a faster encoder and fetch than ours.

\section{Recommendations and limitations}
\label{sec:discussion}

\subsection{Recommendations}
\label{sec:recs}

Seven recommendations for people who build or choose MaxSim kernels follow from five CPUs, two public models and the workloads of Section~\ref{sec:workload}.
\begin{enumerate}\setlength\itemsep{1pt}
\item \textbf{Check every implementation against a reference of its own contract.} Include fixtures with negative best matches, ragged document lengths and padding. Such fixtures, and reference checks on replayed calls, found the three defects of Section~\ref{sec:defects}.
\item \textbf{Report the contract and the storage type with every score.} On int4 tokens, contracts S and C keep the same top document on only \nm{r.ce.beir.S-vs-C.top1}\% of BEIR calls (Section~\ref{sec:contract-effects}), so speed or quality numbers under different contracts are not comparable.
\item \textbf{Evaluate renormalization of decoded tokens when you store quantized tokens.} On our int4 data, contract C removed most of the loss of answerai-colbert-small but still failed the margin (Section~\ref{sec:margins}). This analysis is post hoc and depends on the model, so a changed rule needs a fresh test.
\item \textbf{Test an approximate MaxSim on your own model before you use it}, and on a model whose candidate scores lie close together, not only on ColBERTv2. NumKong reached \nm{nkshare.answersmall.min}--\nm{nkshare.answersmall.max}\% of the exact score of its own contract on answerai-colbert-small, against a loss of at most \nm{cv2.maxloss}\% on ColBERTv2 (Section~\ref{sec:margins}).
\item \textbf{Work around the known maxsim-cpu defects.} On x86, call maxsim-cpu~\nm{ver.maxsimcpu} with at most 32 query tokens per call. On AArch64, do not mix document lengths in one call of its list interface.
\item \textbf{Prefer one process per caller for many concurrent requests} with our kernel. With 16 callers in one shared process, its throughput fell by \nm{conc.thrdrop.min}--\nm{conc.thrdrop.max}\% (Appendix~\ref{app:conc}).
\item \textbf{Benchmark with your own call shapes, call rate and conditions.} The fastest implementation changed with call size, thread budget, busy gaps, back-to-back load and the CPU (Section~\ref{sec:others}).
\end{enumerate}

\subsection{Limitations}
\label{sec:limits}

\paragraph{Scope.}
This paper covers CPUs and reranking only, and it claims neither the fastest MaxSim in general, nor an end-to-end search speed-up, nor any GPU result.
We did not run GPU kernels, WARP, EMVB, PLAID's candidate generation or full engines, because they solve search over a corpus or need another input.
maxsim-lut uses a compressed residual format and therefore another contract.
We did not measure search pipelines in which MaxSim is a larger share of a call, and we did not test fewer threads per call in one process.
We do not decompose the cost of a call (item~\ref{dev:claimrule} of Appendix~\ref{app:deviations}).
So we do not know why our kernel is faster in most warm cells, or why it loses in the sweep bands, on Intel BEIR calls, after a busy gap or with many callers in one process.

\paragraph{Workloads.}
The Agent and CodeSearchNet calls come from one engine with one production model (dimension 128), and their shapes are unique calls, not a request-frequency distribution.
We had seen aggregate results on the Agent, CodeSearchNet and sweep sets before the freeze, so only the BEIR sets are fresh.
These use two public models and two small datasets, and they repeat each query over two models and five values of $k$.
FiQA was planned but not built, because its licence allows only non-commercial use.

\paragraph{Uncertainty.}
The Agent interval rests on \nm{agent.repos.n} repositories, and with so few clusters a percentile bootstrap can be too narrow, so we also give per-repository ranges.
The BEIR intervals cover the sampling of queries only, not other datasets or models.
The rule for ``faster'' is applied to many comparisons without correction.
The parallel-caller results come from a post-freeze rerun on previously examined sets with three runs of at least 3\,s per configuration, and we checked the scores of parallel calls on two CPUs only.

\paragraph{Machines.}
Three CPU types ran in a public cloud with shared tenancy, four instances per type plus a replica, and we cannot show that the physical hosts differed.
The Mac and the EPYC ran a reduced sweep grid and no BEIR busy-gap groups, and the Mac, a laptop in interactive use, allowed 15\% background load at its idle gate.
No configuration was pinned to a core, so the one-thread results are one-thread, not one-core, results.

\paragraph{Tested interfaces.}
We measured each library through the tested interface (Python, or a Rust loop over its C API); another binding, BLAS build (we did not test MKL) or batching scheme can change its numbers.
The shortlist chose configurations by total development time, while we report geometric means, and its BEIR choice on sweep cells failed at least once: the first frozen PyTorch configuration on Intel BEIR calls was much slower than the second.
maxsim-cpu has no AArch64 Linux wheel (a source build might run on Graviton4), the BLIS NumPy configurations on AMD did not run interleaved, and a compiled decoder would beat the int4-self configurations.
The libraries had no prewarm call, and our kernel had one more round of tuning on development data while the libraries received configuration selection only.

\paragraph{Quality.}
The non-inferiority test covers $k = 100$ on four model--dataset pairs, and its margin was set by the authors, not derived from an application.
The contract-C analysis is post hoc, and we did not test a changed scoring rule.
NumKong's collapse at close scores is shown on synthetic vectors only, not on the BEIR data, and the margin explanation of the int4 loss is consistent with the data but not tested.

\paragraph{Authorship.}
The authors wrote the kernel, the benchmark and the library adapters.
The freeze, the frozen shortlist, the fixed claim rules and the release of all raw results are our answer to this conflict.
Readers can recompute every table from the released results, and an independent rerun by others would be stronger evidence.

\section{Conclusion and availability}
\label{sec:conclusion}

Libraries that compute MaxSim compute different functions, so \benchname checks each implementation against a float64 reference of its own contract before it times it.
These checks found two new defects in public libraries and confirmed a known one.
Choices that are almost harmless on ColBERTv2, where the int4 rule passed a non-inferiority test fixed before the held-out runs, cost answerai-colbert-small up to \nm{r.q.intel.nfcorpus.answersmall.relabs}\% of its nDCG@10 (relative) under the int4 rule and about half of its exact score under NumKong.
With warm calls, our int4 kernel was \nm{r.best.warm.agent.min}--\nm{r.best.warm.agent.max}$\times$ faster than the fastest exact library with float32 inputs decoded from the same int4 data on captured coding-agent calls on five CPUs, and faster on fresh BEIR calls on four (PyTorch was faster on Intel).
Late-interaction kernels should therefore be benchmarked against a reference of each scoring contract and on more than one model, because a latency number alone compares different functions and ColBERTv2 alone hides the losses.

\paragraph{Availability.}
The benchmark, the kernel and the analysis are in the public repository of sweet-search~\cite{sweetsearch_repo}, folder \texttt{eval/maxsim-bench}.
The frozen code is commit \texttt{b0469b52} with the two later freeze commits of Appendix~\ref{app:machines}, and the analysis scripts that produced every number are at commit \texttt{55dab0d9}.
The release on Zenodo (\url{https://doi.org/10.5281/zenodo.24983320}) holds every raw result file (each timed repetition of each call, BEIR scores, memory and parallel-caller records) and the completeness logs; the replay sets whose licences allow it (Appendix~\ref{app:data}) follow as a later version of the same record.
Others can add implementations, models and CPUs (Appendix~\ref{app:replay}).
The benchmark harness, the library adapters and the analysis scripts were written with the help of AI coding assistants (Acknowledgments); the authors reviewed them, and the float64 references and the hand-made byte-level cases of Section~\ref{sec:contracts} check them.

\section*{Declarations}

\paragraph{Author contributions.} Conceptualization, M.S. and M.A.; methodology, M.S.; software, M.S.; validation, M.S.; formal analysis, M.S.; investigation, M.S.; resources, M.S.; data curation, M.S.; writing---original draft preparation, M.S.; writing---review and editing, M.S. and M.A.; visualization, M.S.; supervision, M.A.; project administration, M.S.

\paragraph{Funding.} PanonIT d.o.o. (Novi Sad, Serbia) provided in-kind computing and hardware resources and covered the
AI-agent usage costs incurred during the development and benchmark studies.

\paragraph{Acknowledgments.} The authors thank PanonIT d.o.o. for hardware, computing infrastructure and the costs of
AI-agent usage during sweet-search development and benchmarking. During the preparation of this study, the authors used AI coding assistants (Anthropic Claude Code with Claude Opus models, and OpenAI Codex) to help write the software and the analysis scripts, and Anthropic Claude Opus, OpenAI ChatGPT (GPT-6) and Google Gemini to help draft, review and format the text; all tools were used in their 2026 versions. Every number in the paper is computed from the released raw records by the released scripts. The authors reviewed and edited all output and take full responsibility for the content of this publication.

\paragraph{Conflicts of interest.} M.S. wrote \sweet, the kernel of sweet-search and one of the tested implementations,
as well as the benchmark and the library adapters (Sections~\ref{sec:intro} and~\ref{sec:limits}); both authors therefore
have an interest in its reported performance. To limit this bias, the library configurations come from a shortlist that
was chosen on development data and frozen, the decision rules were fixed before the held-out runs, and all raw results,
the negative ones included, are released. These steps reduce the bias but cannot remove it. PanonIT d.o.o. provided
material and expense support, as disclosed under Funding and Acknowledgments. M.A. holds a management position at PanonIT d.o.o., and M.S. is the son of its founder. The authors declare no other conflicts of interest.

\bibliographystyle{plainurl}
\bibliography{refs,refs-own}

\appendix
\newcounter{dev}
\newcommand{\dev}[1]{\refstepcounter{dev}\thedev\label{#1}}

\section{Deviations from the plan}
\label{app:deviations}

Every deviation from the frozen plan and every fix during the analysis, in one line each.
None changed a frozen file after the held-out runs began, except where stated.
Items~\ref{dev:claimrule} and~\ref{dev:history} are parts of the frozen plan that did not run.

\begin{small}
\begin{longtable}{rp{0.88\linewidth}}
\toprule
\# & deviation \\
\midrule
\endhead
\dev{dev:concmem} & Parallel-caller harness, out-of-memory fixes (two). Development run, 2026-10-15: each caller process held the whole set. Held-out run, 2026-10-16: the parent process cached decoded inputs of every call; fixed in place on every machine before any other machine reached a parallel-caller group, new SHA-256 in the freeze file (commit \texttt{e7b23e6a}); the one affected group (Graviton4, Agent calls) ran again in full. Memory only; timing code unchanged. \\
\dev{dev:blis} & AMD: the BLIS NumPy configurations were missing at the start of the held-out runs (a machine-name test in the setup script) and were added in place; they ran after the other configurations of their groups, not interleaved. \\
\dev{dev:mkl} & Intel: the planned MKL NumPy configuration is missing; NumPy linked OpenBLAS on every Linux machine, and we did not test MKL (its build from Intel's package index did not install). The development ``NumPy (MKL)'' configuration had in fact used OpenBLAS (a mislabelled duplicate). \\
\dev{dev:R} & Repetitions: the frozen value is $R = \max(5, \text{noise rule}) = 5$ on all machines (Appendix~\ref{app:machines}); a plan version before the freeze had $R = 3$, and no held-out run used it. \\
\dev{dev:grid} & Mac and EPYC: reduced sweep grid, \nm{sweep.local.planned} of \nm{sweep.intel.cells} cells (decided before any held-out result was read). The Mac also holds \nm{sweep.m3max.extra} and the EPYC \nm{sweep.epyc.extra} further complete cells, reported; \nm{sweep.m3max.leftout} Mac cells started before the decision have no job list and are left out. \\
\dev{dev:beirgap} & Mac and EPYC: the 8 BEIR busy-gap groups did not run (decided 2026-10-17, before any held-out result was read, to fit the machine time). BEIR busy-gap results come from the three cloud CPUs. \\
\dev{dev:overlap} & CodeSearchNet: \nm{overlap.gcsn.texts} query texts (\nm{overlap.gcsn.calls} calls) that also occur in the development split were removed before the freeze. \\
\dev{dev:aarch64} & maxsim-cpu has no Linux AArch64 wheel: missing on Graviton4. \\
\dev{dev:issue5} & maxsim-cpu issue \#5 (zero padding) is caught by the padding fixture on AArch64; recorded as a known upstream defect, not a pass. \\
\dev{dev:tuning} & Kernel tuning (the AVX-512 block) used development data only, with a 3\% rule above the noise band and a bit-identity gate. The development runs used the kernel before this change. A second candidate (a thread-count rule by call size) failed the same rule and was not adopted. \\
\dev{dev:gcsnindex} & The CodeSearchNet index of the engine was rebuilt from the paper commit (the old index had lost a file); the development MRR@10 gate passed (\nm{mrr.gcsn.dev}\% with the old and the new addon, all \nm{mrr.gcsn.dev.queries} queries). \\
\dev{dev:macgate} & Mac: idle gate raised from 10\% to 15\% CPU use (desktop background load), logged. \\
\dev{dev:relaunch} & The Intel replica failed once (two fixture checks raced after a double restart) and was relaunched; the AMD replica was relaunched for the BLIS fix. \\
\dev{dev:shortlistfix} & Analysis fix: the per-machine summaries written during the runs did not use the frozen shortlist (a file-name mismatch); every table here was regenerated with it. \\
\dev{dev:commits} & Three commits define the freeze: \texttt{b0469b52} (frozen code), \texttt{579a94af} (the freeze file as written again after a fix of the replica names; the held-out bundle came from it), \texttt{e7b23e6a} (item~\ref{dev:concmem}). The EPYC held-out run started at 07:41 CEST, after the first freeze file (\texttt{a7d0ca48}, 07:39) and before \texttt{b0469b52} (07:43); that commit changes only how cloud machines named \texttt{<type>-<n>} or \texttt{<type>-replica} pick their shortlist and shard (\texttt{aws/run.sh}, \texttt{plan\_groups.py}), which the EPYC run does not use. After the numbers were final, one frozen file changed: the machine-name test in the setup script (\texttt{aws/bootstrap.sh}) now compares only the part of the name before the first hyphen, so that replica and rerun names match. The freeze file records the old and new SHA-256 (\texttt{800fa72b\ldots} and \texttt{46e4e509\ldots}); no result is affected. \\
\dev{dev:qualitykey} & Analysis fix: the frozen quality script keys an implementation by the configuration name inside the result file, which drops the thread budget and the BLIS variant. Its quality numbers are unaffected for the kernel (all kernel result files of a set are bit-identical), but its latency points pool several configurations; the quality-per-budget analysis here recomputes them per result file. \\
\dev{dev:conccorr} & Analysis fix: in closed-loop runs of the per-process parallel-caller executor, callers start up to 50\,ms before the recorded start; throughputs are corrected by 48.8--50\,ms (lower bound reported). Latencies need no correction. \\
\dev{dev:hosts} & The cloud instance metadata does not expose the physical host of shared-tenancy instances; the replica is shown to be a different instance in the same zone, not a different host. \\
\dev{dev:pinning} & The one-thread runs were not pinned to a core (the plan asked for pinning). \\
\dev{dev:twoconfigs} & Analysis fix: the frozen summary script read only the first frozen configuration of each library and input type; the shortlist holds two. Every table here uses both and shows the faster one. This changed one headline result (Intel BEIR calls, PyTorch). \\
\dev{dev:spread} & Analysis fix: the frozen summary script computes the execution spread per process from the mean of two rounds, while the point estimate takes the median of ten runs per call. The point estimate could fall outside its own spread. The spread here uses the point estimator itself, leaving out one process at a time. \\
\dev{dev:checkwarmup} & Harness behaviour found in the analysis: the correctness check reads the scores of the untimed warm-up call of each run, not of the timed repetitions (Section~\ref{sec:protocol}). \\
\dev{dev:oversub} & Harness behaviour found in the analysis: in the parallel-caller harness, a configuration with a fixed thread count keeps it in every caller process, which oversubscribed the CPU in \nm{concf.oversub.n} library runs (marked in Table~\ref{tab:concf}); the rerun caps it (Appendix~\ref{app:conc}). \\
\dev{dev:nanskip} & Harness behaviour found in the analysis: the per-configuration maximum error skips NaN scores. NumKong returned NaN on some calls on Intel (Section~\ref{sec:defects}); a separate scan counts them. \\
\dev{dev:epycgroups} & EPYC: every planned group passed; the 4 SciFact busy-gap groups (and earlier the 4 NFCorpus ones) were skipped as decided. Its sweep holds \nm{sweep.epyc.cells} cells: the \nm{sweep.local.planned} planned plus \nm{sweep.epyc.extra} complete cells from before the cut. \\
\dev{dev:rerunbeir} & Post-freeze rerun, planned in writing before it ran (\texttt{paper/analysis/rerun-plan.md}): the 8 BEIR sets with $k \in \{25, 100\}$ on two new instances of each cloud type (one per $k$), with the original held-out bundle and group lines (AMD without the BLIS configurations). Appendix~\ref{app:robust} reports it; no other number changed. \\
\dev{dev:rerunconc} & Post-freeze rerun of the parallel-caller groups on all five CPUs, planned in the same way, with a fixed harness (\texttt{rerun/concurrency2.py}): one common start for all callers, the thread count of a configuration capped at $\max(1, \lfloor\text{cores}/N\rfloor)$ per caller process, closed-loop runs of at least 3\,s and open-loop traces of about 3\,s, 3 repetitions, warm-up in both executors, BLIS configurations left out. Appendix~\ref{app:conc} reports it. The threads executor carries a thread setting from one configuration to the next of the same library, because one process runs them in turn. This affected two configurations (M3 Max PyTorch segment-reduce, EPYC NextPlaid with four threads); we left out the EPYC threads-executor run, and the M3 Max recheck (item~\ref{dev:m3recheck}) replaced the other. The open loop waits for each arrival time in a busy loop (in the threads executor, a Python thread next to the callers; in the procs executor, each caller process), so its latencies apply to this harness. The frozen harness has the same order and the same carry-over; Appendix~\ref{app:conc-frozen} keeps the frozen runs. On Intel and AMD, the first rerun instances stopped before they uploaded their results; one new instance per type ran both workloads, and no result of the stopped instances is used. \\
\dev{dev:floor} & Post-freeze smallest-call probe (\texttt{rerun/floor.py}, development calls only) on all five CPUs, planned in the same way (Appendix~\ref{app:floor}). Graviton4 ran it on both rerun instances; the floor of every configuration agreed within \nm{floor.arm.inst.floordiff}\% and its share of the median call within \nm{floor.arm.inst.sharediff} percentage points, and Table~\ref{tab:floor} shows the second instance. \\
\dev{dev:m3checks} & Post-freeze checks on the M3 Max, planned in the same way: the libraries on the original float32 vectors (\texttt{rerun/f32direct.py}, Section~\ref{sec:margins}) and ColBERTv2 documents at 300 tokens (\texttt{rerun/colbert300.py}, Appendix~\ref{app:doclen}). NumPy and PyTorch scored the original float32 vectors and the int4-decoded vectors of the four $k = \nm{f32d.k}$ sets, in alternating order. Neither changes a test result. \\
\dev{dev:m3desktop} & The M3 Max reruns (items~\ref{dev:rerunconc}--\ref{dev:m3checks}) ran with the desktop session open; its background load was about one third of one core. \\
\dev{dev:postchecks} & Post-freeze checks, descriptive, on the frozen code: int4 at 300 tokens for ColBERTv2 on the M3 Max (\texttt{rerun/int4\_300.py}, Appendix~\ref{app:doclen}); scores of parallel calls against the same calls alone on the M3 Max and the EPYC (\texttt{rerun/conc\_check.py}, Appendix~\ref{app:conc}; \nm{cc.arms.percpu} configurations per CPU, 1 and 16 callers, both executors; errors against the float64 reference were also the same as alone, within the precision bound except for maxsim-cpu on AArch64 and NumKong); the stage shares of a search on the M3 Max (\texttt{rerun/pipeline.mjs}, Appendix~\ref{app:product}); and a synthetic NumKong sweep (\texttt{paper/analysis/numkong\_gap.py}, Section~\ref{sec:margins}). None changes a test result. \\
\dev{dev:m3recheck} & Post-freeze recheck of the M3 Max parallel callers with the same harness (\texttt{rerun/concurrency2.py}), because the throughput of our kernel fell from run to run in item~\ref{dev:rerunconc}: each configuration in its own process, three passes in different orders, a pause and a quiet wait before each, the quiet limit raised to 18\% CPU use for the open desktop session. Before each configuration it paused for 45\,s and waited for 30\,s of low CPU use; CPU use at these checks was \nm{m3c.busy.lo}--\nm{m3c.busy.hi}\% of all cores, and macOS recorded no thermal or performance warning. It covers our kernel, both NumKong configurations, and NumPy and PyTorch, the best exact libraries on the M3 Max in item~\ref{dev:rerunconc}; it leaves out NextPlaid, never the best exact library there, and maxsim-cpu, whose AArch64 build gives wrong scores on these calls. The outlier pass was the first run of the recheck, one minute after the study of Appendix~\ref{app:product} ended; the other passes of our kernel varied by at most \nm{m3c.ours.agent.later.spread.max}\% on Agent calls and \nm{m3c.ours.gcsn.spread.max}\% on CodeSearchNet calls, and the cause of the slow run is not established. It replaces the M3 Max values of item~\ref{dev:rerunconc} (Appendix~\ref{app:conc}). \\
\dev{dev:nkharness} & Post-freeze check on the EPYC, after an external review (\texttt{rerun/nk\_harness.py}, development Agent calls only): NumKong's native float32 configuration and our kernel, each call timed after 1, 2, 5, 20, 50 and 200 untimed warm-up calls. The frozen \texttt{bench.py} rerun on the same calls gave the main-run values again. Adding back the main harness's other per-call steps (environment probe, reference work, freeing inputs) or one OpenBLAS thread did not change NumKong's time. The warm-up count alone explains the gap between the main run and the smallest-call probe (Appendix~\ref{app:floor}). \\
\dev{dev:nkharness2} & Second post-freeze check on the EPYC, after the same review (\texttt{rerun/nk\_harness2.py}, development Agent calls only): every configuration at its frozen primary EPYC configuration under five protocols: the main one; all calls prepared first and timed once each, back to back, in both orders; the same after one untimed pass over all calls; and preparation followed by one timed call. It separates the idle gap during preparation from reused data (Appendix~\ref{app:floor}). \\
\dev{dev:claimrule} & Frozen rule for a stronger claim, not applied. The freeze file holds: ``Use the stronger claim only if all hold: (a) at 14 query tokens, pool 25, 366 doc tokens per candidate, the fixed share f/t of the fastest rival is $>$ 50\% on at least 4 of 5 CPUs; (b) the cost model predicts the measured winner on $\geq$ 80\% of held-out sweep cells; (c) it beats the constant-winner baseline by $\geq$ 10 percentage points on held-out cells. Otherwise the narrow claim.'' The shape in (a) is the median Agent call of the development data. The rule needs stage variants of the kernel and a fitted cost model, which did not exist at the freeze, so the rule could not apply and the paper makes the narrow claim. The smallest-call probe (item~\ref{dev:floor}, Appendix~\ref{app:floor}) is a probe of the smallest call, not the decomposition that the rule needs. \\
\dev{dev:history} & Version-history study, not run. The frozen plan listed an optional study of older kernel versions; it did not run, and the paper attributes no speed difference to a kernel version. \\
\bottomrule
\end{longtable}
\addtocounter{table}{-1}
\end{small}

\section{Data and licences}
\label{app:data}

\begin{itemize}
\item \textbf{Agent sets}: embeddings of code chunks from \nm{agent.repos.n} repositories under MIT or Apache-2.0 (composer, dgraph, drogon, GRDB.swift, jj, Ocelot, okhttp, sequel, tortoise-orm, typedoc, zipkin) and of agent queries. Released under CC-BY-4.0 with an attribution file. Query texts are not released (they may quote code).
\item \textbf{SciFact}: corpus ODC-By 1.0, claims CC-BY-4.0; embeddings, BM25 lists and identifiers released with attribution.
\item \textbf{NFCorpus}: ``free to use for academic purposes''; no redistribution statement. Released as identifiers, BM25 lists and the rebuild script only.
\item \textbf{CodeSearchNet} (the six-language subset of the CodeSearchNet test splits, called GCSN in our code): CodeSearchNet functions carry per-repository licences that the dataset does not list. Released as identifiers and the rebuild script only.
\item \textbf{FiQA-2018}: non-commercial use only. It was planned but not built, because we could not release derived data.
\item \textbf{Models}: answerai-colbert-small-v1 (Apache-2.0) and ColBERTv2 (MIT); exact revisions are in the release manifest.
\end{itemize}

\section{Threats to validity}
\label{app:threats}

The table lists the threats to validity that we identified before any held-out run, and how the protocol addresses each one.
Section~\ref{sec:limits} groups the limitations that remain.

\begin{small}
\begin{longtable}{p{0.45\linewidth}p{0.48\linewidth}}
\toprule
threat & how the protocol addresses it \\
\midrule
\endhead
Libraries compute different scores (normalization, epsilon, clamp, precision) & Four contracts, two float64 references per library, contract effects measured apart (Section~\ref{sec:contracts}, Table~\ref{tab:contract-effects}) \\
Results seen before development ended; checks after held-out & One freeze before held-out runs; BEIR fresh; other sets labelled previously examined (Section~\ref{sec:protocol}) \\
Stale or skipped results; failures reported as done; unpinned dependencies & Job keys over set, configuration, binary, options and instance; completeness check before any table; failure tests; lock files \\
Speed does not show that fixed costs dominate & Narrow claim; frozen claim rule not applicable without a decomposition (item~\ref{dev:claimrule}) \\
Missing libraries; per-document Python calls & NextPlaid added; NumKong and NextPlaid looped natively; maxsim-lut discussed \\
Two rounds cannot resolve small effects; no provenance; configuration chosen on reported calls & $R = 5$ processes $\times$ 2 rounds, noise band per machine, provenance per call, frozen shortlist from development data \\
No quality margin; effects mixed; p50 is not a deadline & $\delta$ fixed before the freeze, effects separated, per-request p95/p99 from every timing \\
A version-by-version study cannot attribute speed & Not run; no attribution claimed (item~\ref{dev:history}) \\
Physical cores on c8a; ``bytes read'' not measured; 8$\times$ storage claim & Cores and threads per machine; ``storage bytes''; \nm{store.ratio}$\times$ \\
Unique calls; overlap between splits; ``cold'' naming; closed loop is not service latency & Stated in Section~\ref{sec:workload}; overlap removed; ``after a 5\,ms busy gap''; open-loop runs at common rates \\
Contract C clamp, epsilon and precision unclear & Defined from NumKong's source (Table~\ref{tab:contracts}) \\
No independent fixtures & Hand-built fixtures with plain-Python expected values \\
Wake-up probe and ``unexplained remainder'' & Decomposition not run; post-freeze timing of the smallest call only (Appendix~\ref{app:floor}) \\
No constant-winner baseline for a cost model & Part of the frozen claim rule; not reached \\
p95 of per-call medians is not a tail; per-configuration rates are not equal traffic & Per-request percentiles; common absolute open-loop rates \\
Non-inferiority on the kernel's actual scores; $\delta$ absolute & K $-$ F primary, absolute $\delta$, relative loss shown \\
Validate on all five machines & Fixtures and development runs on all five machines before the freeze \\
Sets seen before the freeze stay previously examined on new CPUs & Labelled on every table \\
Failure handling untested & Harness failure tests (interrupted output, missing calls, failed configuration, changed identity, resume) \\
Optional items must stay optional & Decomposition and version study not run, stated (items~\ref{dev:claimrule} and~\ref{dev:history}) \\
\bottomrule
\end{longtable}
\addtocounter{table}{-1}
\end{small}

\section{Terms and configuration names}
\label{app:terms}

\begin{small}
\begin{longtable}{p{0.27\linewidth}p{0.66\linewidth}}
\toprule
term & meaning \\
\midrule
\endhead
configuration & one implementation in one setting (library, API variant, input type, thread budget); the frozen scripts call it an ``arm'' \\
exact library & an implementation that computes the maximum exactly for its own contract and its own inputs; the input type (float32, bfloat16, float16) is given separately \\
Agent / CodeSearchNet / BEIR / Size sweep & the held-out sets of Section~\ref{sec:workload}; the release names them \texttt{agent-ho}, \texttt{gcsn-ho}, the 20 BEIR sets and \texttt{sweep-ho} \\
development sets & the development splits of the same sources (\texttt{agent-dev}, \texttt{gcsn-dev}, \texttt{sweep-dev} in the release) \\
previously examined (\pe) & held out from development, but aggregate results were seen before the freeze \\
post hoc (\ph) & an analysis or check added after the freeze; none changes a frozen test result \\
F, F+c, Q+c, K & float32 vectors in float64 without and with clamp; int4 decoded in float64 under contract S; the kernel's recorded scores \\
C-b, C-a & contract C on float64-decoded int4 data; on NumKong's own float32 inputs \\
top-1 = S & share of calls whose top-ranked document equals that of the contract-S reference \\
after a 5\,ms busy gap & the main thread spins 5\,ms before each call, so worker pools that park after a short wait have parked (the frozen scripts call this mode ``pool-parked'') \\
NumPy & one matrix product over all candidates, then a per-document maximum (``transposed'': the same with the product transposed) \\
PyTorch padded bmm / padded flat & candidates padded to the longest document, then a batched or a flat matrix product \\
PyTorch colbert-ai packed & colbert-ai's packed matrix product and its C++ segmented maximum (its vendored C++ file) \\
PyTorch segment-reduce & a flat product, then \texttt{torch.segment\_reduce} \\
PyLate & PyLate's \texttt{colbert\_scores} \nm{ver.pylate} on its CPU path, re-implemented line by line; no PyLate configuration was shortlisted on any CPU \\
maxsim-cpu list / 3D & maxsim-cpu's ragged-list API / padded 3D API \\
NumKong / NumKong (Python) & NumKong's C kernel looped in Rust / called per document from Python \\
int4-self & the library decodes the int4 storage with NumPy array code inside its timed call \\
BLIS & NumPy built on BLIS instead of OpenBLAS (AMD only) \\
$n$ thr. & a fixed thread count of $n$ \\
\bottomrule
\end{longtable}
\addtocounter{table}{-1}
\end{small}

\section{Machines and software}
\label{app:machines}

Table~\ref{tab:machines} lists the five CPUs.
The three cloud types are AWS EC2 on-demand instances in us-east-1.
Each held-out set ran whole on one instance; four instances per type shared the sets.
A fifth instance per type (the replica) repeated the Agent and CodeSearchNet sets.
The EPYC is a dedicated-vCPU virtual machine at Hetzner.
The Linux machines report no frequency governor, so the hypervisor controls frequency, and no configuration was pinned to a core.
The cloud machines used Python~\nm{ver.python.cloud} and Rust~\nm{ver.rust.cloud}, and the Mac and the EPYC used Python~\nm{ver.python.local}; the result files of the Mac and the EPYC do not record the Rust version.
All five CPUs used NumPy~\nm{ver.numpy}, PyTorch~\nm{ver.torch} (the CPU build on Linux) and Node.js~\nm{ver.node}; on Linux, NumPy linked OpenBLAS~\nm{ver.openblas.numpy}, and on the Mac it used Apple Accelerate.
One AMD variant used NumPy on BLIS~\nm{ver.blis}, and the Rust loops of NextPlaid and NumKong linked the system OpenBLAS (\nm{ver.openblas.sys.intelamd} on Intel and AMD, \nm{ver.openblas.sys.epyc} on the EPYC).
Lock files pin every Python and Rust dependency per platform.

\begin{table}[t]
\centering\scriptsize
\caption{\textbf{Five CPUs, three in a public cloud.} Physical cores $\times$ hardware threads per core. ``Jobs'': held-out result files (one configuration, one set group, one round, one process repetition) that passed the completeness check; the replica in parentheses.}
\label{tab:machines}
\setlength{\tabcolsep}{4pt}
\begin{tabular}{llllr}
\toprule
name & CPU & cores $\times$ threads & vector units & jobs \\
\midrule
Intel & Xeon 6 6975P-C (Granite Rapids), \nm{hw.intel.instance} & $\nm{hw.intel.cores}\times\nm{hw.intel.tpc}$ & AVX-512, AMX & \nm{count.intel} (\nm{count.intel-replica}) \\
AMD & EPYC 9R45 (Zen 5), \nm{hw.amd.instance} & $\nm{hw.amd.cores}\times\nm{hw.amd.tpc}$ & AVX-512 & \nm{count.amd} (\nm{count.amd-replica}) \\
Graviton4 & Neoverse V2, \nm{hw.arm.instance} & $\nm{hw.arm.cores}\times\nm{hw.arm.tpc}$ & NEON, SVE2 & \nm{count.arm} (\nm{count.arm-replica}) \\
M3 Max & Apple M3 Max, macOS \nm{ver.macos} & \nm{hw.m3max.cores} P + \nm{hw.m3max.second} E & NEON (+ AMX via Accelerate) & \nm{count.m3max} \\
EPYC & AMD EPYC 7003 (Milan, Zen 3), Hetzner CCX33 & $\nm{hw.epyc.cores}\times\nm{hw.epyc.second}$ & AVX2 & \nm{count.epyc} \\
\bottomrule
\end{tabular}
\end{table}

\paragraph{Timing details.}
Library thread pools keep spinning after a call (OpenBLAS for up to about 100\,ms) and would slow the next configuration, so before each configuration the runner waits until machine CPU use, sampled over one second, is below the idle gate.
``Warm'' names the protocol of Section~\ref{sec:protocol} only; it does not show that every configuration has reached its speed under sustained load, and Appendix~\ref{app:floor} found one configuration that had not.
The busy-gap mode uses 3 timed repetitions per call.
The timed repetitions repeat the computation of the checked warm-up call on the same inputs and are not checked again.
``Per-request p95/p99'' pools all individual timings and is the only tail statistic we report.
The parallel-caller runs follow their own scheme (Appendix~\ref{app:conc}).

\paragraph{Noise check and $R$.}
On development data, an A/A run (the same build as two configurations, 5 process repetitions) gave per machine the coefficient of variation $cv$ of the set-level geometric mean.
The noise band $n = \max(1\%, 2\,cv)$ was: Intel \nm{noise.intel}\%, AMD \nm{noise.amd}\%, Graviton4 \nm{noise.arm}\%, M3 Max \nm{noise.m3max}\%, EPYC \nm{noise.epyc}\%.
The rule $R = \operatorname{clamp}(\lceil (cv/0.01)^2\rceil, 3, 8)$ gave \nm{noise.R.min} or \nm{noise.R.max}, and the frozen value $R = \max(5, \text{noise rule})$ is 5 on all machines (item~\ref{dev:R}).

\paragraph{Freeze.}
Three commits define the freeze: \texttt{b0469b52} (the frozen code), \texttt{579a94af} (the freeze file from which the held-out bundle came) and \texttt{e7b23e6a} (a memory fix in the parallel-caller harness with its new freeze entry, applied to every machine before any reached a parallel-caller group; item~\ref{dev:commits}).
These are the commit identifiers of the public repository after a rewrite of its history on 4 November 2026, which kept every file tree and commit time; at the time of the runs the three commits were \texttt{a4317ba9}, \texttt{ea84951f} and \texttt{daf54122}, and the freeze file names the first of them.
A script checks the SHA-256 of every frozen file before use.
The freeze file hashes the Agent and CodeSearchNet sets directly; the BEIR and sweep sets are fixed by their build scripts, seed and release manifest.
The last kernel change (the AVX-512 block) was kept on development data under a pre-set rule: at least 3\% faster and above the noise band in two rounds on the target machine, no slowdown above the band elsewhere, and bit-identical scores (item~\ref{dev:tuning}).

\paragraph{Reproduction details.}
The freeze file (\texttt{FREEZE.json}) holds the SHA-256 of every frozen file, the shortlists, $R$, $\delta$, the primary tests, the parallel-caller rates and the claim rule, and \texttt{freeze\_check.py} verifies them.
The frozen BEIR build script records each model's revision in its manifest but does not pass it to the download; the post-freeze wrapper \texttt{rerun/beir\_prep\_pinned.py} pins the download to the revisions of the manifest and then runs the frozen script unchanged.
The analysis code written after the freeze is in \texttt{paper/analysis}; one command per file rebuilds every table, figure and number of this paper (\texttt{paper/README.md}), and \texttt{RESULTS-paper.md} lists each number with its source file.
In the data release, cloud instance identifiers are replaced by neutral host labels; each scrubbed file carries its own SHA-256, and the job keys stored inside the files then no longer match a recomputed key.

\section{Replay format and call shapes}
\label{app:replay}

A set is a folder with one JSON index line per call (query length, dimension, and per candidate its token count and byte size) and one binary file per call.
The binary file holds the raw float32 query tokens and, per candidate, the int4 nibbles (low nibble first), a float32 minimum and scale per token, and the float32 norm of each token before quantization.
A token decodes as $\hat d = \text{nibble}\cdot s + m$.
A provenance file gives, per call, the source repository or dataset, the query identifier and a hash of the normalized query text.
The int4 encoding is the production quantizer of sweet-search: per token, $s = (\max - \min)/15$ in float64, rounding half up, and $m$ and $s$ stored as float32.
Our Python copy of it is byte-identical to the JavaScript original on a test of random tokens.
Token rotation (a Walsh--Hadamard transform that the engine supports) is off in production and in every set here.
The capture commands (\texttt{extract-calls.py}, \texttt{run-capture.sh}), the question split and the set manifests are in the release.
Table~\ref{tab:workload-full} gives the full percentiles behind Table~\ref{tab:workload}.

\paragraph{Workload details.}
The Agent repositories carry permissive licences (Appendix~\ref{app:data}).
The development sets use the same repositories, and so the same indexed documents, with other questions; only the queries are new.
A search call counts as unique by its key of repository, tool and arguments.
SciFact has \nm{beir.scifact.queries} test queries and \nm{beir.scifact.docs} documents, of which \nm{beir.scifact.docs.encoded} give tokens; NFCorpus has \nm{beir.nfcorpus.queries} test queries and \nm{beir.nfcorpus.docs} documents, of which \nm{beir.nfcorpus.docs.encoded} give tokens.
Queries keep the models' default length of 32 tokens with query expansion, and BM25 uses English stopwords.
The development sets hold \nm{dev.agent.calls} Agent calls, \nm{dev.gcsn.calls} CodeSearchNet calls and \nm{dev.sweep.calls} sweep calls.

\begin{table}[t]
\centering\scriptsize
\caption{\textbf{Call shapes, full percentiles.} Unique calls of the held-out sets (duplicates removed, so not a request-frequency distribution). Query tokens p10/p50/p90; pool = candidates per call p10/p50/p90/max; document tokens per candidate p10/p50/p90; stored document tokens per call p50/p90/max. \pe: previously examined.}
\label{tab:workload-full}
\begin{tabular}{lrrrrr}
\toprule
set & calls & query tokens & pool & doc tokens / cand. & doc tokens / call \\
\midrule
Agent\pe & 2004 & 11 / 15 / 19 & 9 / 25 / 25 / 1511 & 243 / 318 / 400 & 7044 / 9654 / 454917 \\
CodeSearchNet\pe & 2378 & 9 / 14 / 20 & 20 / 20 / 20 / 20 & 110 / 151 / 209 & 3020 / 4188 / 6883 \\
BEIR (20 sets) & 6230 & 32 / 32 / 32 & 10 / 50 / 200 / 200 & 154 / 166 / 245 & 9227 / 33227 / 50077 \\
Size sweep\pe{} (84 cells) & 2913 & 8 / 32 / 64 & 1 / 16 / 256 / 4096 & 32 / 128 / 512 & 2048 / 16742 / 2097152 \\
 
\bottomrule
\end{tabular}
\end{table}

\paragraph{Adding an implementation.}
A configuration is a Python function that receives one call (query, candidates in the replay format) and returns one score per candidate, plus a contract name.
The harness times it, checks it against the reference of its contract and writes the same records as for every other configuration.
A small example, \texttt{examples/quickstart.py}, builds a synthetic replay set (or reads a given one), runs three configurations and checks each against its contract; on the M3 Max it took about 4\,s for 50 calls, after the dependencies are installed. \texttt{examples/ADDING\_AN\_IMPLEMENTATION.md} shows how to add a configuration in a fork.

\section{Robustness of the warm ratios and instance-to-instance spread}
\label{app:robust}

\paragraph{Clusters.}
The workload interval resamples repositories for Agent calls.
The \nm{agent.repos.n} repositories hold \nm{agent.repos.min} to \nm{agent.repos.max} calls each, and five of them hold \nm{agent.repos.top5}\% of all calls, so the effective number of clusters is about \nm{agent.repos.eff}.
With so few clusters a percentile bootstrap can be too narrow, so Table~\ref{tab:robust} also gives the per-repository range and the leave-one-repository-out range.

\paragraph{Leave-one-process-out range.}
This range is the range of the ratio when one of the five process repetitions is left out, with the same median-of-runs estimator; it shows how much one process changes the result, and it is not a calibrated interval.
It is narrow, because each estimate shares 8 of 10 runs.
The ratio fell outside the range of the five single-process estimates (each the mean of its 2 rounds) in \nm{spread.outside.n} of \nm{spread.rows.n} warm rows, because the median of 10 runs drops slow outlier runs that a mean of 2 keeps.
The rule for ``faster'' (Section~\ref{sec:protocol}) therefore also requires all five single-process estimates below 1.

\paragraph{Total-time ratio.}
Beside the geometric mean we computed the total-time ratio (sum of library times over sum of our kernel's times), which weights large calls more.
For no exact library with float32 inputs does it fall on the other side of 1; for \nm{totalflip.n} BEIR rows with other input types it does: \nm{totalflip.list} (Section~\ref{sec:others}).

\begin{small}
\begin{longtable}{lllrrrr}
\caption{\textbf{The warm ratios hold under other weightings.} Warm ratios of the exact libraries with float32 inputs: geometric mean, total-time ratio (sum of library times over sum of our kernel's times), and for Agent calls the range over the \nm{agent.repos.n} repositories and the range of the leave-one-repository-out estimates. Above 1: our kernel faster. \pe: previously examined.}\label{tab:robust}\\
\toprule
CPU & set & library & geometric mean & total time & per repository & leave one out \\
\midrule
\endfirsthead
\toprule
CPU & set & library & geometric mean & total time & per repository & leave one out \\
\midrule
\endhead
Intel & Agent\pe & NumPy & 1.69 & 1.69 & 1.57--1.75 & 1.68--1.69 \\
 & Agent\pe & PyTorch & 1.39 & 1.39 & 1.21--1.53 & 1.37--1.43 \\
 & Agent\pe & maxsim-cpu & 2.33 & 2.10 & 2.10--2.59 & 2.29--2.35 \\
 & Agent\pe & NextPlaid & 6.87 & 7.32 & 6.40--7.74 & 6.80--6.95 \\
 & CodeSearchNet\pe & NumPy & 1.82 & 1.79 & -- & -- \\
 & CodeSearchNet\pe & PyTorch & 2.01 & 1.96 & -- & -- \\
 & CodeSearchNet\pe & maxsim-cpu & 2.70 & 2.74 & -- & -- \\
 & CodeSearchNet\pe & NextPlaid & 6.51 & 7.08 & -- & -- \\
 & BEIR & NumPy & 1.49 & 1.51 & -- & -- \\
 & BEIR & PyTorch & 0.62 & 0.57 & -- & -- \\
 & BEIR & maxsim-cpu & 1.48 & 1.32 & -- & -- \\
 & BEIR & NextPlaid & 8.31 & 8.99 & -- & -- \\
\addlinespace
AMD & Agent\pe & NumPy & 4.02 & 4.32 & 3.58--4.23 & 3.97--4.04 \\
 & Agent\pe & NumPy (BLIS) & 48.10 & 56.48 & 39.44--51.06 & 47.52--49.26 \\
 & Agent\pe & PyTorch & 3.28 & 3.28 & 3.00--3.61 & 3.21--3.35 \\
 & Agent\pe & maxsim-cpu & 4.13 & 3.89 & 3.93--4.51 & 4.09--4.16 \\
 & Agent\pe & NextPlaid & 12.04 & 13.51 & 10.15--13.32 & 11.76--12.20 \\
 & CodeSearchNet\pe & NumPy & 4.30 & 4.42 & -- & -- \\
 & CodeSearchNet\pe & NumPy (BLIS) & 36.75 & 39.23 & -- & -- \\
 & CodeSearchNet\pe & PyTorch & 4.50 & 4.60 & -- & -- \\
 & CodeSearchNet\pe & maxsim-cpu & 4.53 & 4.60 & -- & -- \\
 & CodeSearchNet\pe & NextPlaid & 9.32 & 10.65 & -- & -- \\
 & BEIR & NumPy & 4.39 & 3.89 & -- & -- \\
 & BEIR & NumPy (BLIS) & 51.39 & 59.99 & -- & -- \\
 & BEIR & PyTorch & 2.22 & 2.01 & -- & -- \\
 & BEIR & maxsim-cpu & 3.14 & 3.00 & -- & -- \\
 & BEIR & NextPlaid & 16.04 & 19.03 & -- & -- \\
\addlinespace
Graviton4 & Agent\pe & NumPy & 1.65 & 1.62 & 1.61--1.74 & 1.64--1.66 \\
 & Agent\pe & PyTorch & 3.02 & 2.68 & 2.63--3.60 & 2.93--3.12 \\
 & Agent\pe & NextPlaid & 2.71 & 2.36 & 2.48--3.14 & 2.64--2.76 \\
 & CodeSearchNet\pe & NumPy & 1.84 & 1.82 & -- & -- \\
 & CodeSearchNet\pe & PyTorch & 4.61 & 4.50 & -- & -- \\
 & CodeSearchNet\pe & NextPlaid & 3.23 & 3.29 & -- & -- \\
 & BEIR & NumPy & 1.60 & 1.57 & -- & -- \\
 & BEIR & PyTorch & 1.61 & 1.27 & -- & -- \\
 & BEIR & NextPlaid & 1.56 & 1.27 & -- & -- \\
\addlinespace
M3 Max & Agent\pe & NumPy & 1.73 & 1.72 & 1.44--2.05 & 1.67--1.78 \\
 & Agent\pe & PyTorch & 3.68 & 3.82 & 2.97--4.55 & 3.57--3.80 \\
 & Agent\pe & maxsim-cpu & 5.57 & 5.91 & 4.62--7.21 & 5.37--5.73 \\
 & Agent\pe & NextPlaid & 3.33 & 2.90 & 2.67--4.33 & 3.27--3.45 \\
 & CodeSearchNet\pe & NumPy & 2.14 & 2.08 & -- & -- \\
 & CodeSearchNet\pe & PyTorch & 5.31 & 5.38 & -- & -- \\
 & CodeSearchNet\pe & maxsim-cpu & 7.27 & 7.08 & -- & -- \\
 & CodeSearchNet\pe & NextPlaid & 5.20 & 5.01 & -- & -- \\
 & BEIR & NumPy & 1.48 & 1.43 & -- & -- \\
 & BEIR & PyTorch & 1.92 & 1.48 & -- & -- \\
 & BEIR & maxsim-cpu & 4.41 & 4.07 & -- & -- \\
 & BEIR & NextPlaid & 2.34 & 1.89 & -- & -- \\
\addlinespace
EPYC & Agent\pe & NumPy & 1.44 & 1.38 & 1.13--1.51 & 1.43--1.45 \\
 & Agent\pe & PyTorch & 1.87 & 1.92 & 1.59--2.01 & 1.84--1.92 \\
 & Agent\pe & maxsim-cpu & 2.44 & 2.29 & 2.38--2.77 & 2.41--2.45 \\
 & Agent\pe & NextPlaid & 4.08 & 4.10 & 2.90--4.33 & 4.03--4.12 \\
 & CodeSearchNet\pe & NumPy & 1.59 & 1.52 & -- & -- \\
 & CodeSearchNet\pe & PyTorch & 2.81 & 2.71 & -- & -- \\
 & CodeSearchNet\pe & maxsim-cpu & 2.70 & 2.69 & -- & -- \\
 & CodeSearchNet\pe & NextPlaid & 3.49 & 3.71 & -- & -- \\
 & BEIR & NumPy & 1.12 & 1.13 & -- & -- \\
 & BEIR & PyTorch & 1.30 & 1.29 & -- & -- \\
 & BEIR & maxsim-cpu & 2.29 & 2.17 & -- & -- \\
 & BEIR & NextPlaid & 4.13 & 4.28 & -- & -- \\
\addlinespace
 
\bottomrule
\end{longtable}
\end{small}

\paragraph{Instance-to-instance spread.}
A replica instance of each cloud type repeated the Agent and CodeSearchNet sets.
Across \nm{replica.n} library ratios, the ratio on the replica differed from the first instance by a median of \nm{replica.median}\% and at most \nm{replica.maxabs}\%.
No ratio changed sides of 1 (Table~\ref{tab:replica}).
The kernel's own geometric-mean latency differed by at most \nm{replica.oursmax}\%.
Each replica was a different instance in the same availability zone; the physical hosts are not known (item~\ref{dev:hosts}).
After the freeze, two new instances of each cloud type repeated the BEIR sets: one ran the sets with $k = 100$, the other the sets with $k = 25$ (item~\ref{dev:rerunbeir}).
Across \nm{rbeir.n} frozen library configurations, the ratio on the new instances differed by a median of \nm{rbeir.median}\% and at most \nm{rbeir.max}\%.
Of these ratios, \nm{rbeir.flips} changed sides of 1.
The kernel's own geometric-mean latency differed by at most \nm{rbeir.oursmax}\%, and its scores were bit-identical to the first run.
The sweep sets have no replica, and the M3 Max and the EPYC are single machines, so differences smaller than the largest replica difference (\nm{replica.maxabs}\%) there, such as M3 Max BEIR NumKong (\nm{warm.m3max.beir.numkong.best}), may not repeat on another machine.

\begin{table}[t]
\centering\scriptsize
\caption{\textbf{A second instance moves ratios by a median of \nm{replica.median}\%.} Absolute relative difference of each frozen library ratio between the first and the replica instance (median and maximum, \%), and the change of our kernel's geometric-mean latency. \pe: previously examined.}
\label{tab:replica}
\begin{tabular}{llrrrr}
\toprule
CPU & set & ratios & median \% & max \% & kernel latency \% \\
\midrule
Intel & Agent\pe & 10 & 1.2 & 2.0 & -1.8 \\
 & CodeSearchNet\pe & 10 & 2.1 & 7.0 & +2.7 \\
AMD & Agent\pe & 11 & 1.1 & 5.8 & -0.7 \\
 & CodeSearchNet\pe & 11 & 0.7 & 13.1 & -0.1 \\
Graviton4 & Agent\pe & 9 & 0.9 & 3.0 & -0.4 \\
 & CodeSearchNet\pe & 9 & 0.9 & 2.0 & -1.0 \\
 
\bottomrule
\end{tabular}
\end{table}

\section{Smallest-call probe and the warm-up effect\ph}
\label{app:floor}

\paragraph{Smallest call.}
For the exact libraries, the smallest possible call took \nm{range.floor.exact.min}--\nm{range.floor.exact.max}\% of the time of a median Agent call.
At tens of microseconds per call, a library's time could in principle be mostly fixed cost: Python dispatch, thread wake-up and layout handling.
After the freeze we probed this by timing every configuration on two calls, on development data only (item~\ref{dev:floor}).
The first is the smallest possible call: one query token and one candidate of one token.
The second is the median development Agent call (\nm{floor.shape.nq} query tokens, \nm{floor.shape.pool} candidates, \nm{floor.shape.tokens} candidate tokens).
Each configuration ran in three fresh processes, with 200 warm-up calls and five rounds of timed calls.
For our kernel the smallest call took \nm{range.floor.ours.min}--\nm{range.floor.ours.max}\% of the median call's time (Table~\ref{tab:floor}).
In each of the \nm{floor.beyond.n} CPU--library pairs where our kernel's median call was shorter, the library's median call minus its smallest call still took at least \nm{floor.beyond.min}$\times$ our kernel's whole median call.
This probe does not split a median call into fixed and variable cost.
A larger call can take another code path, allocate more memory or wake more threads, so its fixed cost can be larger than the smallest call's time, and the probe does not show why our kernel's median call was shorter.

\begin{table}[t]
\centering\scriptsize
\caption{\textbf{The smallest call is a small share.}\ph{} Development data: time of the smallest call / time of the median Agent call, in $\mu$s, and their ratio. Each library at its frozen primary float32 Agent configuration; NumKong with its native loop. Median over three processes.}
\label{tab:floor}
\begin{tabular}{lllllll}
\toprule
CPU & sweet-maxsim & NumPy & PyTorch & maxsim-cpu & NextPlaid & NumKong \\
\midrule
Intel & 1.4 / 52 (3\%) & 2.7 / 81 (3\%) & 9.8 / 102 (10\%) & 2.7 / 133 (2\%) & 6.0 / 451 (1\%) & 13.9 / 28 (50\%) \\
AMD & 1.1 / 22 (5\%) & 2.7 / 112 (2\%) & 7.4 / 107 (7\%) & 1.5 / 95 (2\%) & 3.4 / 342 (1\%) & 6.6 / 33 (20\%) \\
Graviton4 & 1.6 / 48 (3\%) & 3.7 / 76 (5\%) & 21.0 / 187 (11\%) & -- & 13.9 / 147 (9\%) & 11.7 / 33 (35\%) \\
M3 Max & 0.9 / 35 (2\%) & 2.2 / 71 (3\%) & 6.0 / 218 (3\%) & 1.3 / 252 (1\%) & 17.7 / 150 (12\%) & 17.6 / 63 (28\%) \\
EPYC & 1.1 / 92 (1\%) & 3.3 / 109 (3\%) & 8.5 / 234 (4\%) & 4.5 / 215 (2\%) & 22.8 / 224 (10\%) & 21.9 / 78 (28\%) \\
 
\bottomrule
\end{tabular}
\end{table}

\paragraph{NumKong and the warm-up count.}
NumKong's native loop had the largest ratio of smallest call to median call (\nm{range.floor.numkong.min}--\nm{range.floor.numkong.max}\%).
On Intel, Graviton4 and the EPYC, its median call in the probe was shorter than our kernel's.
On the EPYC this disagrees with the main run, where NumKong needed \nm{warm.epyc.agent-ho.numkong.best}$\times$ the time of our kernel on Agent calls (Table~\ref{tab:warm}).
In the main run, the median over held-out Agent calls was \nm{p50.epyc.agent.numkong}\,$\mu$s for NumKong's native float32 loop and \nm{p50.epyc.agent.ours}\,$\mu$s for our kernel.
In the probe, NumKong's single median call took \nm{floor.epyc.numkong.med}\,$\mu$s and our kernel's \nm{floor.epyc.ours.med}\,$\mu$s, so NumKong's time halved between the two runs while our kernel's changed little.
Two post-freeze checks on the EPYC found the cause in the way the two harnesses repeat calls (items~\ref{dev:nkharness} and~\ref{dev:nkharness2}).
The main harness times each call after one warm-up call; the probe repeats one call 200 times first.
On \nm{nkw.calls} development Agent calls, NumKong took a median of \nm{nkw.nk.1}\,$\mu$s after one warm-up call, \nm{nkw.nk.50}\,$\mu$s after 50 and \nm{nkw.nk.200}\,$\mu$s after 200, while our kernel took \nm{nkw.ours.min}--\nm{nkw.ours.max}\,$\mu$s at every warm-up count.
The second check separated two causes.
With all calls prepared first and then timed once each, back to back, NumKong took \nm{prot.numkong_native_f32.A}\,$\mu$s, against \nm{prot.numkong_native_f32.main}\,$\mu$s under the main protocol in the same check.
The main protocol thus made this configuration about \nm{prot.nk.handicap}$\times$ slower: the ratio of these two medians over calls, each the mean of two runs.
So the idle gap during each call's preparation explains most of the difference, and reused data explains the rest: after one untimed pass over all calls, NumKong took \nm{prot.numkong_native_f32.Aw}\,$\mu$s.
NumKong needed \nm{prot.nk.main.ratio}$\times$ our kernel's time under the main protocol, \nm{prot.nk.A.ratio}$\times$ with distinct calls back to back, and \nm{prot.nk.Aw.ratio}$\times$ after one untimed pass.
These ratios change by a different factor, because our kernel's own time also changed (\nm{prot.ours.main} against \nm{prot.ours.A}\,$\mu$s).
This configuration runs NumKong's kernel in the benchmark's own Rust thread pool, so the cost may come from our adapter, not from NumKong.
For the exact libraries, the effect goes the other way.
With distinct calls back to back, they took \nm{prot.exact.slowA.min}--\nm{prot.exact.slowA.max}$\times$ their main-protocol time, and they then needed \nm{prot.exact.A.min}--\nm{prot.exact.A.max}$\times$ our kernel's time, against \nm{prot.exact.main.min}--\nm{prot.exact.main.max}$\times$ under the main protocol.
So on the EPYC, the warm protocol did not enlarge our kernel's lead over the exact libraries.
We did not separate thread wake-up from clock ramp-up, and these checks ran on the EPYC only.

\section{Parallel callers}
\label{app:conc}

\paragraph{Design.}
In a service, several requests can score at the same time.
We ran $N \in \{1, 4, 16\}$ callers in two executors.
The \emph{threads} executor runs $N$ threads in one process, so all callers share the library's pool, as in one service process.
The \emph{procs} executor runs one process per caller with a thread budget of $\max(1, \text{cores}/N)$.
\emph{Closed-loop saturation} lets each caller replay its share of the set back to back; we report throughput.
\emph{Open-loop} runs use one Poisson arrival trace per rate (seed 42; the same timestamps and call order for every configuration).
The rates are absolute and common to all configurations on a machine, and we treat them as fixed stress rates, not as utilization levels (Appendix~\ref{app:conc-frozen}).
Their latency includes queueing.
The threads executor feeds one shared queue; the procs executor assigns each request to one process in advance.

\paragraph{The rerun\ph.}
The frozen parallel-caller harness had four defects (Appendix~\ref{app:conc-frozen}).
After the freeze we fixed them in a copy of the harness and ran it again with the same configurations, sets, rates and seed, under a plan written before the run (item~\ref{dev:rerunconc}).
Each configuration ran three times, for at least 3\,s each, and we report the median.
Over the three runs, the kernel's closed-loop throughput varied by a median of \nm{conc.ours.spread.median}\% (maximum minus minimum, over the median).
On the M3 Max and the EPYC, a separate check compared the scores of parallel calls with those of the same calls alone (\texttt{rerun/conc\_check.py}); in all \nm{cc.rows} runs, with 1 and 16 callers in both executors, no score differed.

\begin{figure}[t]
\centering
\includegraphics[width=\linewidth]{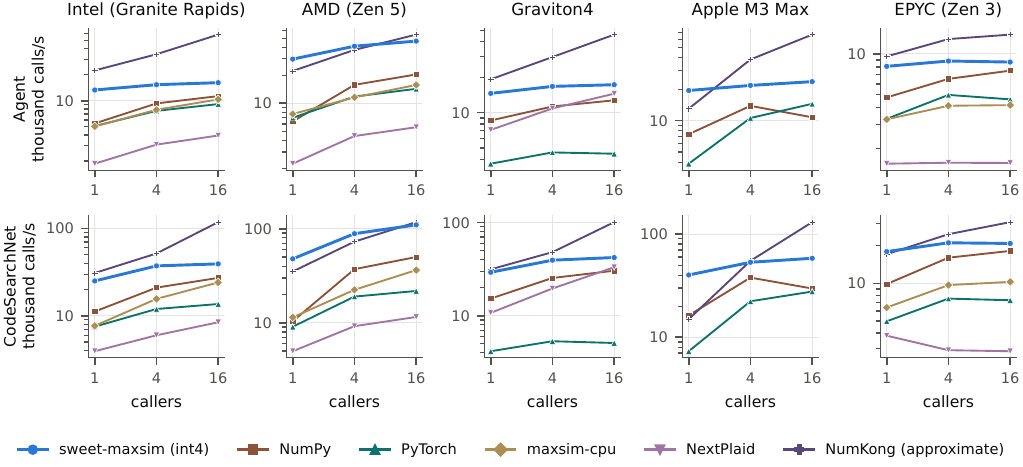}
\caption{\textbf{Our kernel's throughput falls with callers in one process.}\ph{} Closed-loop saturation throughput against the number of callers (best executor per library; previously examined sets; log scales; rerun with the fixed harness, median of three runs).}
\label{fig:conc}
\end{figure}

\paragraph{Results.}
With one caller, our kernel had \nm{range.conc.n1.min}--\nm{range.conc.n1.max}$\times$ the throughput of the best exact library in the threads executor, and \nm{range.conc.n1.procs.min}--\nm{range.conc.n1.procs.max}$\times$ in the procs executor (Table~\ref{tab:conc}, Figure~\ref{fig:conc}).
The two executors agree at one caller: on every CPU except the M3 Max, our kernel's throughput differed between them by at most \nm{conc.n1.agree.max}\%.
NumKong had a higher throughput than our kernel with one caller in \nm{conc.n1.threads.nklost} of \nm{conc.pairs} CPU--workload pairs (Intel and Graviton4, and EPYC Agent calls).
With 16 callers in separate processes, an exact library had the higher throughput in \nm{conc.n16.procs.lost} of \nm{conc.pairs} pairs, and NumKong in \nm{conc.n16.procs.nklost}.
With 16 callers in one shared process, our kernel's throughput was \nm{conc.thrdrop.min}--\nm{conc.thrdrop.max}\% lower than with one caller, on every CPU, and an exact library then had the higher throughput in \nm{conc.n16.threads.lost} of \nm{conc.pairs} pairs, and NumKong in \nm{conc.n16.threads.nklost}.
Our kernel's worker pool has one thread per performance core and serves every call (Section~\ref{sec:impl}), so 16 calls in one process share one pool; where the time goes in that case was not measured.
In the open loop at the highest common rate, the best exact library had the lower p99 in \nm{conc.open.lost} of \nm{conc.pairs} pairs.
On EPYC CodeSearchNet calls the two p99 values differ by \nm{conc.epyc.gcsn.open.diffpct}\% (\nm{conc.epyc.gcsn.open.ours} against \nm{conc.epyc.gcsn.open.exact}\,ms).
On M3 Max CodeSearchNet calls, the best exact library had the lower p99 (\nm{conc.m3max.gcsn.open.exact} against \nm{conc.m3max.gcsn.open.ours}\,ms).

\paragraph{M3 Max recheck.}
The M3 Max values come from a recheck, because our kernel's throughput in the first rerun fell from each of its three runs to the next.
The recheck ran each configuration in its own process, in three passes with different orders (item~\ref{dev:m3recheck}).
Over the three passes, the throughput of a configuration varied by a median of \nm{m3c.rest.spread.median}\%.
One Agent pass of our kernel was an outlier, with \nm{m3c.first.ours} against \nm{m3c.other.ours.lo}--\nm{m3c.other.ours.hi} thousand calls/s at one caller, and NumPy varied by up to \nm{m3c.numpy.spread.max}\%.
Table~\ref{tab:conc} marks these rows, and its values are the medians of the three passes.

\begin{table}[t]
\centering\scriptsize
\setlength{\tabcolsep}{2.2pt}
\caption{\textbf{One shared process costs our kernel throughput.}\ph{} Parallel callers (previously examined sets; rerun with the fixed harness, median of three runs). Closed loop per executor (procs: one process per caller; threads: one shared process): our kernel's throughput in thousand calls/s, and our kernel / best exact library and / best NumKong configuration (above 1: our kernel faster; red: the library faster). Open loop: per-request p99 in ms at the highest common rate (calls/s), our kernel and the best exact library (red: the library lower); $\S$: less than 95\% of the offered rate achieved. $\diamond$: M3 Max values from the recheck (Appendix~\ref{app:conc}).}
\label{tab:conc}
\begin{tabular}{llrrrrrrrrrrrrrrr}
\toprule
& & \multicolumn{6}{c}{1 caller} & \multicolumn{6}{c}{16 callers} & \multicolumn{3}{c}{open loop, top rate} \\
& & \multicolumn{3}{c}{procs} & \multicolumn{3}{c}{threads} & \multicolumn{3}{c}{procs} & \multicolumn{3}{c}{threads} & & & \\
CPU & set & ours & exact & NK & ours & exact & NK & ours & exact & NK & ours & exact & NK & rate & ours & exact \\
\midrule
Intel & Agent\pe & 13.3 & {2.46} & \loss{0.59} & 12.3 & {2.25} & \loss{0.55} & 16.2 & {1.43} & \loss{0.28} & 9.0 & {1.05} & \loss{0.21} & 1719 & 5.92 & {10.16} \\
 & CodeSearchNet\pe & 25.1 & {2.26} & \loss{0.81} & 24.5 & {2.19} & \loss{0.79} & 39.3 & {1.45} & \loss{0.33} & 17.1 & \loss{0.96} & \loss{0.36} & 3146 & 0.96 & {1.07} \\
\addlinespace
AMD & Agent\pe & 29.8 & {3.90} & {1.35} & 27.8 & {3.62} & {1.25} & 46.5 & {2.28} & \loss{0.85} & 13.1 & {1.03} & \loss{0.34} & 2236 & 2.12 & {2.29} \\
 & CodeSearchNet\pe & 47.9 & {4.22} & {1.38} & 47.1 & {4.13} & {1.34} & 109.9 & {2.20} & \loss{0.94} & 20.6 & \loss{0.81} & \loss{0.33} & 4415 & 0.36 & {0.38} \\
\addlinespace
Graviton4 & Agent\pe & 14.6 & {1.74} & \loss{0.79} & 14.5 & {1.69} & \loss{0.76} & 17.3 & {1.19} & \loss{0.37} & 8.4 & \loss{0.72} & \loss{0.26} & 2962 & 9.38 & {10.91} \\
 & CodeSearchNet\pe & 29.3 & {1.94} & \loss{0.93} & 29.1 & {1.90} & \loss{0.93} & 42.2 & {1.27} & \loss{0.42} & 17.5 & \loss{0.78} & \loss{0.32} & 2577 & 0.82 & {0.90} \\
\addlinespace
M3 Max$^\diamond$ & Agent\pe & 17.2 & {2.32} & {1.32} & 19.4 & {2.64} & {1.49} & 23.6 & {1.63} & \loss{0.35} & 12.2 & {1.13} & \loss{0.21} & 11724 & 41.25 & {67.74} \\
 & CodeSearchNet\pe & 33.8 & {2.08} & {2.26} & 40.1 & {2.51} & {2.69} & 58.3 & {2.01} & \loss{0.45} & 26.0 & \loss{0.88} & \loss{0.33} & 9157 & 3.51 & \loss{3.16} \\
\addlinespace
EPYC & Agent\pe & 7.9 & {1.66} & \loss{0.83} & 8.1 & {1.72} & \loss{0.86} & 8.7 & {1.16} & \loss{0.63} & 3.7 & \loss{0.80} & \loss{0.30} & 1093 & 11.13 & {15.04} \\
 & CodeSearchNet\pe & 17.3 & {1.77} & {1.03} & 17.9 & {1.82} & {1.05} & 20.9 & {1.15} & \loss{0.68} & 6.6 & \loss{0.74} & \loss{0.28} & 2790 & 6.48 & \loss{6.43} \\
\addlinespace
 
\bottomrule
\end{tabular}
\end{table}

\subsection{Frozen parallel-caller runs}
\label{app:conc-frozen}

This subsection keeps the parallel-caller results of the frozen harness. They had four defects: callers of the per-process executor started up to 50\,ms before the recorded start; a fixed thread count in a configuration overrode the per-process budget; the harness ignored the BLIS environment; and every configuration ran once, for \nm{concf.dur.min}\,ms to \nm{concf.dur.max}\,s (median \nm{concf.dur.med}\,ms), with a different warm-up in the two executors. The rerun above fixes these defects.

The procs executor keeps a fixed thread count of a configuration, which oversubscribed the CPU in \nm{concf.oversub.n} library runs (marked $\ddagger$).
On the EPYC, the best exact library at 16 callers was such an oversubscribed run (marked in Table~\ref{tab:concf}); on the other CPUs it was not.
We froze the open-loop rates as 25, 50 and 75\% of the closed-loop throughput of the slowest shortlisted library on development data, but that throughput came from the uncorrected per-process wall time (below), so we treat them as fixed stress rates, not as utilization levels.
The procs executor's arrival loops spin on the same cores that score.
Each configuration ran once, so these results have no uncertainty interval.
The harness does not check the scores of these runs, and the AMD BLIS configurations are left out: the parallel-caller harness ignored their environment and ran plain NumPy.

With one caller, our kernel had \nm{range.concf.n1.min}--\nm{range.concf.n1.max}$\times$ the throughput of the best exact library in the same executor (threads; Table~\ref{tab:concf}).
With 16 callers the result depends on the executor.
With one process per caller, an exact library had the higher throughput in \nm{concf.n16.procs.lost} of \nm{concf.pairs} CPU--workload pairs.
In one shared process, an exact library had the higher throughput in \nm{concf.n16.threads.lost} of \nm{concf.pairs} pairs, and the throughput of our kernel fell as we added callers.
Possible causes are the shared worker pool, the Python interpreter lock around each call and the different warm-up of the two executors; none was tested. The product runs in Node.js, which has no such lock.
NumKong had a higher throughput than our kernel at 16 callers in most pairs.
At the highest common open-loop rate, the best exact library had a lower per-request p99 than our kernel on M3 Max CodeSearchNet calls only.
On M3 Max Agent calls neither configuration kept up with that rate ($\S$: our kernel achieved \nm{concf.m3max.agent.open.achieved.ours} calls/s), so both p99 values there measure queue growth, not a steady state.

In closed-loop runs of the procs executor, the callers start about 50\,ms before the recorded start time, so the recorded wall time is too short.
We corrected these throughputs by adding 50\,ms, the time between the start file and the recorded start (item~\ref{dev:conccorr}). No caller can start before the start file exists, so the corrected wall time is an upper bound and every corrected throughput is a lower bound; a ratio of two such bounds has no bound.
For our kernel the correction is large: it makes up at least \nm{concf.corr.share.min}\% of the corrected time, and in \nm{concf.corr.negative} of \nm{concf.corr.runs} runs the recorded wall time was negative.
A check supports the correction: with one caller, where the executor should matter little, corrected procs and threads throughputs of our kernel agree within \nm{concf.n1.agree.nom3.maxpct}\% on the \nm{concf.n1.agree.nom3.pairs} cloud CPU--workload pairs; on the M3 Max they differ by up to \nm{concf.n1.agree.m3.maxratio}$\times$, and the cause is not established.

\begin{table}[t]
\centering\scriptsize
\setlength{\tabcolsep}{2.2pt}
\caption{\textbf{Frozen parallel-caller runs, replaced by the rerun.} Previously examined sets; columns as in Table~\ref{tab:conc}. $\ddagger$: the library oversubscribed the CPU. $\S$: rate above the configuration's closed-loop capacity. Single runs, no interval.}
\label{tab:concf}
\begin{tabular}{llrrrrrrrrrrrrrrr}
\toprule
& & \multicolumn{6}{c}{1 caller} & \multicolumn{6}{c}{16 callers} & \multicolumn{3}{c}{open loop, top rate} \\
& & \multicolumn{3}{c}{procs} & \multicolumn{3}{c}{threads} & \multicolumn{3}{c}{procs} & \multicolumn{3}{c}{threads} & & & \\
CPU & set & ours & exact & NK & ours & exact & NK & ours & exact & NK & ours & exact & NK & rate & ours & exact \\
\midrule
Intel & Agent\pe & 12.0 & {2.53} & \loss{0.58} & 11.8 & {2.22} & \loss{0.54} & 11.0 & {1.57} & \loss{0.25} & 8.9 & {1.07} & \loss{0.24} & 1719 & 5.49 & {12.15} \\
 & CodeSearchNet\pe & 24.9 & {3.03} & \loss{0.79} & 24.8 & {2.23} & \loss{0.79} & 24.7 & {1.50} & \loss{0.23} & 17.2 & \loss{0.97} & \loss{0.38} & 3146 & 0.93 & {5.08} \\
\addlinespace
AMD & Agent\pe & 27.5 & {3.98} & {1.32} & 26.8 & {3.33} & {1.24} & 25.6 & {2.04} & {1.06} & 14.0 & \loss{0.90} & \loss{0.35} & 2236 & 1.93 & {2.60} \\
 & CodeSearchNet\pe & 45.9 & {4.69} & {1.36} & 45.6 & {4.04} & {1.34} & 59.4 & {1.34} & {1.03} & 20.6 & \loss{0.55} & \loss{0.33} & 4415 & 0.36 & {0.44} \\
\addlinespace
Graviton4 & Agent\pe & 14.4 & {2.10} & \loss{0.88} & 14.4 & {1.70} & \loss{0.77} & 12.6 & {1.13} & \loss{0.38} & 8.1 & \loss{0.70} & \loss{0.28} & 2962 & 7.98 & {10.01} \\
 & CodeSearchNet\pe & 28.9 & {2.91} & \loss{0.90} & 29.2 & {1.87} & \loss{0.89} & 31.0 & \loss{0.97} & \loss{0.60} & 16.3 & \loss{0.74} & \loss{0.29} & 2577 & 0.83 & {0.93} \\
\addlinespace
M3 Max & Agent\pe & 13.8 & {2.76} & {1.28} & 7.1 & {1.01} & \loss{0.64} & 8.3 & \loss{0.92} & \loss{0.19} & 6.1 & \loss{0.65} & \loss{0.13} & 11724 & 105.98$^\S$ & {182.49}$^\S$ \\
 & CodeSearchNet\pe & 32.5 & {2.60} & {2.21} & 39.7 & {2.45} & {2.68} & 49.3 & {1.63} & \loss{0.55} & 38.6 & {1.45} & \loss{0.50} & 9157 & 1.88 & \loss{1.37} \\
\addlinespace
EPYC & Agent\pe & 7.3 & {2.45} & \loss{0.89} & 7.8 & {1.61} & \loss{0.83} & 6.7 & {2.11}$^\ddagger$ & \loss{0.79} & 3.3 & \loss{0.76} & \loss{0.27} & 1093 & 13.51 & {34.09} \\
 & CodeSearchNet\pe & 15.4 & {2.21} & {1.09} & 17.2 & {2.02} & {1.01} & 13.6 & {1.29}$^\ddagger$ & \loss{0.72} & 6.7 & \loss{0.75} & \loss{0.28} & 2790 & 6.54 & {7.26} \\
\addlinespace
 
\bottomrule
\end{tabular}
\end{table}

\section{Document length: ColBERTv2 at 180 and 300 tokens\ph}
\label{app:doclen}

Our ColBERTv2 values lie below the published ones~\cite{santhanam2022colbertv2}, and a likely cause is document length, which a post-freeze check supports.
The ColBERTv2 paper reports \nm{lit.colbertv2.scifact} (SciFact) and \nm{lit.colbertv2.nfcorpus} (NFCorpus) for end-to-end retrieval~\cite{santhanam2022colbertv2}.
On SciFact, even float32 ColBERTv2 reranking (F, \nm{nd.scifact.colbertv2.F}) did not reach the BM25 order (\nm{nd.scifact.colbertv2.bm25}).
We encoded documents with each model's default length: \nm{beir.model.colbertv2.doclen} tokens for ColBERTv2 and \nm{beir.model.answersmall.doclen} for answerai-colbert-small.
The two models use the same tokenizer, and the 180-token limit cut \nm{beir.cut.scifact}\% of SciFact and \nm{beir.cut.nfcorpus}\% of NFCorpus documents.
A check after the freeze encoded the same documents again with the same model revision, at 180 and at 300 tokens (item~\ref{dev:m3checks}).
At 180 tokens, F was \nm{c300.scifact.180} on SciFact and \nm{c300.nfcorpus.180} on NFCorpus, the same as in the main run.
At 300 tokens, F rose to \nm{c300.scifact.300} and \nm{c300.nfcorpus.300}, close to the published values and above the BM25 order on both sets.

The int4 result for ColBERTv2 also holds at 300 tokens.
In the same check, we stored the 300-token documents in int4 and scored them with the kernel (K) on the M3 Max (item~\ref{dev:postchecks}).
K $-$ F was $\nm{i300.scifact.300.KF}$ [$\nm{i300.scifact.300.KF.lo}$, $\nm{i300.scifact.300.KF.hi}$] on SciFact and \nm{i300.nfcorpus.300.KF} [$\nm{i300.nfcorpus.300.KF.lo}$, $\nm{i300.nfcorpus.300.KF.hi}$] on NFCorpus, inside the margin of 0.01 on both sets.
At 180 tokens, the same check gave $\nm{i300.scifact.180.KF}$ and $\nm{i300.nfcorpus.180.KF}$, the same as the main run.
This check reuses the BEIR queries of the main test, so it is descriptive, not a new confirmatory test.

\section{Product paths and the share of MaxSim in a search}
\label{app:product}

\paragraph{Product paths.}
The product path (Node.js, N-API, the same kernel) took \nm{range.warm.node-production.min}--\nm{range.warm.node-production.max}$\times$ the time of the bare kernel under the warm protocol (Table~\ref{tab:warm}).
The previous production path of the engine (one JavaScript object per candidate into an older kernel) took \nm{range.warm.node-legacy.min}--\nm{range.warm.node-legacy.max}$\times$ the time of the bare kernel.
When the native addon is missing, the engine falls back to WebAssembly and then to plain JavaScript.
On Agent calls these tiers took \nm{range.tiers.agent-ho.node-wasm.min}--\nm{range.tiers.agent-ho.node-wasm.max}$\times$ and \nm{range.tiers.agent-ho.node-js.min}--\nm{range.tiers.agent-ho.node-js.max}$\times$ the time of the native product path.

\paragraph{Prewarm.}
The product path calls a prewarm function when the rerank stage starts, so the pool wakes while other work runs.
In the busy-gap mode the harness runs 0.1\,ms of busy work between the prewarm and the call, and that time is outside the timer.
With it, a call took \nm{range.parked.prewarm.agent.min}--\nm{range.parked.prewarm.agent.max}$\times$ the time of the bare kernel on Agent calls.
The result depends on that overlap, and the libraries had no prewarm, so this comparison is not symmetric.
With prewarm, our kernel was about as fast as NumPy on Intel Agent calls (\nm{parked.intel.agent-ho.node-prewarm} against \nm{parked.intel.agent-ho.numpy.f32}) and faster on M3 Max Agent calls.
It was still slower than NumPy on Graviton4 Agent calls (\nm{parked.arm.agent-ho.node-prewarm} against \nm{parked.arm.agent-ho.numpy.f32}), on Intel CodeSearchNet calls (\nm{parked.intel.gcsn-ho.node-prewarm} against \nm{parked.intel.gcsn-ho.numpy.f32}) and on Graviton4 CodeSearchNet calls (\nm{parked.arm.gcsn-ho.node-prewarm} against \nm{parked.arm.gcsn-ho.numpy.f32}).
On the EPYC, prewarm did not shorten the call (\nm{parked.epyc.agent-ho.node-prewarm} and \nm{parked.epyc.gcsn-ho.node-prewarm} of the bare kernel's time), so our kernel stayed slower than NumPy there (\nm{parked.epyc.agent-ho.numpy.f32} and \nm{parked.epyc.gcsn-ho.numpy.f32}).

\paragraph{Stage shares of a search\ph.}
We timed the stages of the production search path of sweet-search on the M3 Max (item~\ref{dev:postchecks}).
We replayed the \nm{pipe.calls.all} held-out agent search calls with the production configuration, with one difference given below, and a CPU query encoder (ONNX Runtime); \nm{pipe.calls} of these calls ran MaxSim, and Table~\ref{tab:pipeline} reports them.
Each call ran once to warm up and then \nm{pipe.passes} times with timers; we cleared the query embedding cache before each timed pass, so the encoder ran as for a new query.
The pass with the median total time gives the split of the call.
This measurement ran on the frozen code and changed no engine code: the timers come from a preloaded module.
\emph{Query encoding} is the dense query embedding and the late-interaction query tokens, from the engine's own counters.
\emph{Candidate fetch} is the first-stage retrieval, minus the encoder and late-interaction time inside it.
\emph{int4 load} is the late-interaction scoring minus the kernel: the lookup in the in-memory int4 store, grouping and packing.
\emph{MaxSim} is the native kernel call.
\emph{The rest} is routing, post-processing and output shaping; the fetch of one tool, ss-semantic, has no separate timer, so it counts as the rest.
Candidate fetch and query encoding took most of the time, with medians of \nm{pipe.fetch.med}\% and \nm{pipe.encoding.med}\% of a call.
The kernel took a median of \nm{pipe.maxsim.ms}\,ms, \nm{pipe.maxsim.med}\% of a call, and \nm{pipe.maxsim.p90}\% at the p90; the int4 load took about the same share, \nm{pipe.int4.med}\%.
The median share of one stage is not the change in the median call time if that stage were removed; for that, the share of the summed time (Table~\ref{tab:pipeline}) gives the change in summed time with all other stages fixed.
The indexes differ from production in one step. The benchmark repositories hold indexes in an older file format, which the frozen engine does not read, so we converted copies of them to the current format with the same graph, codes and int8 rows, without re-embedding. The converter does not build the file of full-precision vectors, so the final full-vector rescore of the first-stage candidates was off. That step is part of candidate fetch in production, so this replay measures a path close to production, not the unchanged production configuration.

\begin{table}[t]
\centering\scriptsize
\caption{\textbf{MaxSim is a small stage of a search.}\ph{} Share of each stage in the time of one search call (\nm{pipe.calls} held-out agent calls that ran MaxSim, M3 Max, CPU query encoder). Median and p90 of the per-call share, the share of the summed time of all calls, and the median time of the stage. A call took a median of \nm{pipe.total.med}\,ms (p90 \nm{pipe.total.p90}\,ms).}
\label{tab:pipeline}
\begin{tabular}{lrrrr}
\toprule
stage & median share (\%) & p90 share (\%) & share of sum (\%) & median (ms) \\
\midrule
query encoding & \nm{pipe.encoding.med} & \nm{pipe.encoding.p90} & \nm{pipe.encoding.sum} & \nm{pipe.encoding.ms} \\
candidate fetch & \nm{pipe.fetch.med} & \nm{pipe.fetch.p90} & \nm{pipe.fetch.sum} & \nm{pipe.fetch.ms} \\
int4 load & \nm{pipe.int4.med} & \nm{pipe.int4.p90} & \nm{pipe.int4.sum} & \nm{pipe.int4.ms} \\
MaxSim & \nm{pipe.maxsim.med} & \nm{pipe.maxsim.p90} & \nm{pipe.maxsim.sum} & \nm{pipe.maxsim.ms} \\
the rest & \nm{pipe.rest.med} & \nm{pipe.rest.p90} & \nm{pipe.rest.sum} & \nm{pipe.rest.ms} \\
\bottomrule
\end{tabular}
\end{table}

\paragraph{Index format.}
The indexes differ from production in one step.
The bench repositories hold indexes in an older file format, which the frozen engine does not read, so we converted copies of them to the current format with the same graph, codes and int8 rows, without re-embedding.
The converter does not build the file of full-precision vectors, so the final full-vector rescore of the first-stage candidates was off.
That step is part of candidate fetch in production, so fetch takes a larger share there and MaxSim a smaller one.

\section{Per-machine tables}
\label{app:tables}

This appendix holds the tables behind Table~\ref{tab:regimes} and Section~\ref{sec:quality}.

\paragraph{The kernel's scores across CPUs.}
The kernel's BEIR scores were bit-identical across the three x86 CPUs and between the two ARM CPUs.
Between x86 and ARM, \nm{xplat.armequal.lo}--\nm{xplat.armequal.hi}\% of scores were bit-identical and the largest difference was \nm{xplat.maxabs.sci}, while the full candidate ranking was the same on at least \nm{xplat.sameranking.min}\% of calls and nDCG@10 agreed to four decimals.
Within one CPU, the scores of all thread budgets, rounds and processes were bit-identical (\nm{xplat.files} result files, \nm{xplat.scores} million scores).

\paragraph{First synthetic NumKong check\ph.}
A first check (\texttt{numkong\_check.py}) at two spreads preceded the sweep of Figure~\ref{fig:quality}b and gave the same picture.
With candidate scores about \nm{nkcheck.random.gap}\% apart, NumKong's order kept a rank correlation of \nm{nkcheck.random.rho.min}--\nm{nkcheck.random.rho.max} with the exact order.
About \nm{nkcheck.clustered.gap}\% apart, it fell to \nm{nkcheck.clustered.rho.min}--\nm{nkcheck.clustered.rho.max}, and the top document agreed in \nm{nkcheck.clustered.top1.min}--\nm{nkcheck.clustered.top1.max}\% of queries.

\paragraph{Tables.}
Full per-machine tables for every set, sweep cell, mode and frozen configuration, and the fastest configuration that ran (post hoc), are in the released analysis folder (\texttt{paper/analysis/tables/speed.md}, \texttt{memory.md}, \texttt{conc.md}, \texttt{budget.md}).

\begin{table}[t]
\centering\scriptsize
\caption{\textbf{Only normalization moves the top document.} Contract effects, float64 reference against float64 reference (held-out sets; calls with at least two candidates). No implementation error enters these numbers. \pe: previously examined.}
\label{tab:contract-effects}
\begin{tabular}{llrrrr}
\toprule
set & effect & calls & max $|\Delta|$ & top-1 agreement & top-10 overlap \\
\midrule
Agent\pe & epsilon placement (S vs S-pre, no clamp) & 1982 & 4.4e-16 & 100.00\% & 100.00\% \\
Agent\pe & clamp (S with vs without max(0, .)) & 1982 & 5.4e-02 & 99.90\% & 99.95\% \\
Agent\pe & S vs C (NumKong contract) & 1982 & 5.5e-02 & 97.58\% & 99.21\% \\
Agent\pe & PyLate zero padding (S-pre-pad0 vs S-pre) & 1982 & 4.1e-02 & 99.90\% & 99.95\% \\
Agent\pe & f32 pre-scaling of library inputs & 1982 & 4.1e-08 & 100.00\% & 100.00\% \\
Agent\pe & bf16 cast of library inputs & 1982 & 9.0e-04 & 99.85\% & 99.92\% \\
Agent\pe & f16 cast of library inputs & 1982 & 9.5e-05 & 99.95\% & 99.99\% \\
\addlinespace
CodeSearchNet\pe & epsilon placement (S vs S-pre, no clamp) & 2378 & 4.4e-16 & 100.00\% & 100.00\% \\
CodeSearchNet\pe & clamp (S with vs without max(0, .)) & 2378 & 3.4e-02 & 99.96\% & 99.95\% \\
CodeSearchNet\pe & S vs C (NumKong contract) & 2378 & 3.4e-02 & 98.82\% & 98.99\% \\
CodeSearchNet\pe & PyLate zero padding (S-pre-pad0 vs S-pre) & 2378 & 3.4e-02 & 99.96\% & 99.95\% \\
CodeSearchNet\pe & f32 pre-scaling of library inputs & 2378 & 3.8e-08 & 100.00\% & 100.00\% \\
CodeSearchNet\pe & bf16 cast of library inputs & 2378 & 9.4e-04 & 99.92\% & 99.92\% \\
CodeSearchNet\pe & f16 cast of library inputs & 2378 & 1.2e-04 & 99.96\% & 99.99\% \\
\addlinespace
BEIR (20 sets) & epsilon placement (S vs S-pre, no clamp) & 6230 & 4.4e-16 & 100.00\% & 100.00\% \\
BEIR (20 sets) & clamp (S with vs without max(0, .)) & 6230 & 7.6e-02 & 100.00\% & 100.00\% \\
BEIR (20 sets) & S vs C (NumKong contract) & 6230 & 7.5e-02 & 78.51\% & 84.58\% \\
BEIR (20 sets) & PyLate zero padding (S-pre-pad0 vs S-pre) & 6230 & 7.6e-02 & 100.00\% & 100.00\% \\
BEIR (20 sets) & f32 pre-scaling of library inputs & 6230 & 9.2e-08 & 100.00\% & 100.00\% \\
BEIR (20 sets) & bf16 cast of library inputs & 6230 & 1.6e-03 & 98.59\% & 98.78\% \\
BEIR (20 sets) & f16 cast of library inputs & 6230 & 2.2e-04 & 99.65\% & 99.82\% \\
\addlinespace
 
\bottomrule
\end{tabular}
\end{table}

\begin{small}
\setlength{\tabcolsep}{4pt}
\begin{longtable}{lllllrr}
\caption{\textbf{Every exact configuration matches its own reference.} Correctness per configuration (warm; Agent previously examined, BEIR fresh): contract (+c: clamp), largest error against reference (a) of the configuration's own contract, input-rounding effect, top-1 agreement with the contract-S reference. The maximum skips NaN scores; Section~\ref{sec:defects} gives the NaN shares (NumKong on Intel only).}\label{tab:correctness}\\
\toprule
CPU & set & configuration & contract & max error & input rounding & top-1 = S \\
\midrule
\endfirsthead
\toprule
CPU & set & configuration & contract & max error & input rounding & top-1 = S \\
\midrule
\endhead
Intel & Agent\pe & sweet-search, product path (Node.js) & S+c & 1.7e-07 & 0.0e+00 & 100.0\% \\
 & Agent\pe & previous product path & S+c & 1.7e-07 & 0.0e+00 & 100.0\% \\
 & Agent\pe & NumPy, f32 & Spre & 1.0e-07 & 4.1e-08 & 99.9\% \\
 & Agent\pe & PyTorch, f32 & Spre & 1.0e-07 & 4.1e-08 & 99.9\% \\
 & Agent\pe & PyTorch, bf16 & Spre & 9.3e-04 & 9.0e-04 & 99.6\% \\
 & Agent\pe & maxsim-cpu, f32 & Spre & 1.6e-07 & 4.1e-08 & 99.9\% \\
 & Agent\pe & NextPlaid, f32 & Spre & 1.6e-07 & 4.1e-08 & 99.9\% \\
 & Agent\pe & NumKong , bf16 & C & 3.7e-02 & 3.0e-04 & 97.4\% \\
 & Agent\pe & NumKong , f16 & C & 7.8e-02 & 3.2e-05 & 86.0\% \\
 & Agent\pe & NumKong , f32 & C & 7.8e-02 & 1.4e-08 & 86.0\% \\
 & BEIR & sweet-search, product path (Node.js) & S+c & 3.4e-07 & 0.0e+00 & 100.0\% \\
 & BEIR & NumPy, f32 & Spre & 1.1e-07 & 9.2e-08 & 100.0\% \\
 & BEIR & PyTorch, f32 & Spre & 1.1e-07 & 9.2e-08 & 100.0\% \\
 & BEIR & PyTorch, bf16 & Spre & 2.6e-03 & 1.6e-03 & 97.5\% \\
 & BEIR & maxsim-cpu, f32 & Spre & 3.2e-07 & 9.2e-08 & 100.0\% \\
 & BEIR & NextPlaid, f32 & Spre & 3.2e-07 & 9.2e-08 & 100.0\% \\
 & BEIR & NumKong , bf16 & C & 4.0e-02 & 4.7e-04 & 78.2\% \\
 & BEIR & NumKong , f16 & C & 2.1e-01 & 6.4e-05 & 57.8\% \\
 & BEIR & NumKong , f32 & C & 2.1e-01 & 2.3e-08 & 57.7\% \\
\addlinespace
AMD & Agent\pe & sweet-search, product path (Node.js) & S+c & 1.7e-07 & 0.0e+00 & 100.0\% \\
 & Agent\pe & previous product path & S+c & 1.7e-07 & 0.0e+00 & 100.0\% \\
 & Agent\pe & NumPy, f32 & Spre & 1.0e-07 & 4.1e-08 & 99.9\% \\
 & Agent\pe & NumPy (BLIS), f32 & Spre & 9.5e-08 & 4.1e-08 & 99.9\% \\
 & Agent\pe & PyTorch, f32 & Spre & 1.0e-07 & 4.1e-08 & 99.9\% \\
 & Agent\pe & PyTorch, bf16 & Spre & 9.3e-04 & 9.0e-04 & 99.6\% \\
 & Agent\pe & maxsim-cpu, f32 & Spre & 1.6e-07 & 4.1e-08 & 99.9\% \\
 & Agent\pe & NextPlaid, f32 & Spre & 1.6e-07 & 4.1e-08 & 99.9\% \\
 & Agent\pe & NumKong , bf16 & C & 8.0e-02 & 3.0e-04 & 86.0\% \\
 & Agent\pe & NumKong , f16 & C & 7.8e-02 & 3.2e-05 & 86.2\% \\
 & Agent\pe & NumKong , f32 & C & 7.8e-02 & 1.4e-08 & 86.0\% \\
 & BEIR & sweet-search, product path (Node.js) & S+c & 3.4e-07 & 0.0e+00 & 100.0\% \\
 & BEIR & NumPy, f32 & Spre & 1.1e-07 & 9.2e-08 & 100.0\% \\
 & BEIR & NumPy (BLIS), f32 & Spre & 9.5e-08 & 9.2e-08 & 100.0\% \\
 & BEIR & PyTorch, f32 & Spre & 1.1e-07 & 9.2e-08 & 100.0\% \\
 & BEIR & PyTorch, bf16 & Spre & 2.6e-03 & 1.6e-03 & 97.5\% \\
 & BEIR & maxsim-cpu, f32 & Spre & 3.2e-07 & 9.2e-08 & 100.0\% \\
 & BEIR & NextPlaid, f32 & Spre & 3.2e-07 & 9.2e-08 & 100.0\% \\
 & BEIR & NumKong , bf16 & C & 2.1e-01 & 4.7e-04 & 58.3\% \\
 & BEIR & NumKong , f16 & C & 2.1e-01 & 6.4e-05 & 57.8\% \\
 & BEIR & NumKong , f32 & C & 2.1e-01 & 2.3e-08 & 57.7\% \\
\addlinespace
Graviton4 & Agent\pe & sweet-search, product path (Node.js) & S+c & 1.7e-07 & 0.0e+00 & 100.0\% \\
 & Agent\pe & previous product path & S+c & 1.7e-07 & 0.0e+00 & 100.0\% \\
 & Agent\pe & NumPy, f32 & Spre & 1.0e-07 & 4.1e-08 & 99.9\% \\
 & Agent\pe & PyTorch, f32 & Spre & 1.0e-07 & 4.1e-08 & 99.9\% \\
 & Agent\pe & PyTorch, bf16 & Spre & 9.3e-04 & 9.0e-04 & 99.6\% \\
 & Agent\pe & NextPlaid, f32 & Spre & 1.6e-07 & 4.1e-08 & 99.9\% \\
 & Agent\pe & NumKong , bf16 & C & 8.0e-02 & 3.0e-04 & 86.0\% \\
 & Agent\pe & NumKong , f16 & C & 7.8e-02 & 3.2e-05 & 86.2\% \\
 & Agent\pe & NumKong , f32 & C & 7.8e-02 & 1.4e-08 & 86.0\% \\
 & BEIR & sweet-search, product path (Node.js) & S+c & 3.3e-07 & 0.0e+00 & 100.0\% \\
 & BEIR & NumPy, f32 & Spre & 1.1e-07 & 9.2e-08 & 100.0\% \\
 & BEIR & PyTorch, f32 & Spre & 1.1e-07 & 9.2e-08 & 100.0\% \\
 & BEIR & PyTorch, bf16 & Spre & 2.6e-03 & 1.6e-03 & 97.5\% \\
 & BEIR & NextPlaid, f32 & Spre & 3.2e-07 & 9.2e-08 & 100.0\% \\
 & BEIR & NumKong , bf16 & C & 2.1e-01 & 4.7e-04 & 58.3\% \\
 & BEIR & NumKong , f16 & C & 2.1e-01 & 6.4e-05 & 57.8\% \\
 & BEIR & NumKong , f32 & C & 2.1e-01 & 2.3e-08 & 57.7\% \\
\addlinespace
M3 Max & Agent\pe & sweet-search, product path (Node.js) & S+c & 1.7e-07 & 0.0e+00 & 100.0\% \\
 & Agent\pe & previous product path & S+c & 1.7e-07 & 0.0e+00 & 100.0\% \\
 & Agent\pe & NumPy, f32 & Spre & 1.0e-07 & 4.1e-08 & 99.9\% \\
 & Agent\pe & PyTorch, f32 & Spre & 1.0e-07 & 4.1e-08 & 99.9\% \\
 & Agent\pe & PyTorch, bf16 & Spre & 9.3e-04 & 9.0e-04 & 99.6\% \\
 & Agent\pe & maxsim-cpu, f32 & Spre & 4.1e-02 & 4.1e-08 & 100.0\% \\
 & Agent\pe & NextPlaid, f32 & Spre & 1.6e-07 & 4.1e-08 & 99.9\% \\
 & Agent\pe & NumKong , bf16 & C & 8.0e-02 & 3.0e-04 & 86.0\% \\
 & Agent\pe & NumKong , f16 & C & 7.8e-02 & 3.2e-05 & 86.2\% \\
 & Agent\pe & NumKong , f32 & C & 7.8e-02 & 1.4e-08 & 86.0\% \\
 & BEIR & sweet-search, product path (Node.js) & S+c & 3.3e-07 & 0.0e+00 & 100.0\% \\
 & BEIR & NumPy, f32 & Spre & 1.1e-07 & 9.2e-08 & 100.0\% \\
 & BEIR & PyTorch, f32 & Spre & 1.1e-07 & 9.2e-08 & 100.0\% \\
 & BEIR & PyTorch, bf16 & Spre & 2.6e-03 & 1.6e-03 & 97.5\% \\
 & BEIR & maxsim-cpu, f32 & Spre & 3.2e-07 & 9.2e-08 & 100.0\% \\
 & BEIR & NextPlaid, f32 & Spre & 3.2e-07 & 9.2e-08 & 100.0\% \\
 & BEIR & NumKong , bf16 & C & 2.1e-01 & 4.7e-04 & 58.3\% \\
 & BEIR & NumKong , f16 & C & 2.1e-01 & 6.4e-05 & 57.8\% \\
 & BEIR & NumKong , f32 & C & 2.1e-01 & 2.3e-08 & 57.7\% \\
\addlinespace
EPYC & Agent\pe & sweet-search, product path (Node.js) & S+c & 1.7e-07 & 0.0e+00 & 100.0\% \\
 & Agent\pe & previous product path & S+c & 1.7e-07 & 0.0e+00 & 100.0\% \\
 & Agent\pe & NumPy, f32 & Spre & 6.9e-08 & 4.1e-08 & 99.9\% \\
 & Agent\pe & PyTorch, f32 & Spre & 1.0e-07 & 4.1e-08 & 99.9\% \\
 & Agent\pe & PyTorch, bf16 & Spre & 9.3e-04 & 9.0e-04 & 99.6\% \\
 & Agent\pe & maxsim-cpu, f32 & Spre & 1.6e-07 & 4.1e-08 & 99.9\% \\
 & Agent\pe & NextPlaid, f32 & Spre & 1.5e-07 & 4.1e-08 & 99.9\% \\
 & Agent\pe & NumKong , bf16 & C & 8.0e-02 & 3.0e-04 & 86.1\% \\
 & Agent\pe & NumKong , f16 & C & 7.8e-02 & 3.2e-05 & 86.4\% \\
 & Agent\pe & NumKong , f32 & C & 7.8e-02 & 1.4e-08 & 86.4\% \\
 & BEIR & sweet-search, product path (Node.js) & S+c & 3.4e-07 & 0.0e+00 & 100.0\% \\
 & BEIR & NumPy, f32 & Spre & 6.8e-08 & 9.2e-08 & 100.0\% \\
 & BEIR & PyTorch, f32 & Spre & 1.1e-07 & 9.2e-08 & 100.0\% \\
 & BEIR & PyTorch, bf16 & Spre & 2.6e-03 & 1.6e-03 & 97.5\% \\
 & BEIR & maxsim-cpu, f32 & Spre & 3.2e-07 & 9.2e-08 & 100.0\% \\
 & BEIR & NextPlaid, f32 & Spre & 3.3e-07 & 9.2e-08 & 100.0\% \\
 & BEIR & NumKong , bf16 & C & 2.1e-01 & 4.7e-04 & 57.8\% \\
 & BEIR & NumKong , f16 & C & 2.1e-01 & 6.4e-05 & 57.4\% \\
 & BEIR & NumKong , f32 & C & 2.1e-01 & 2.3e-08 & 57.6\% \\
\addlinespace
 
\bottomrule
\end{longtable}
\end{small}

\begin{table}[t]
\centering\scriptsize
\setlength{\tabcolsep}{3pt}
\caption{\textbf{After a 5\,ms busy gap, NumPy often wins.} Busy gap of 5\,ms before each call; 3 timed repetitions. Library time / time of our kernel, both after the gap (above 1: our kernel faster), with the 95\% workload interval below. ``Prewarm'': the product path with its prewarm call (libraries had no prewarm); ``prod.\ path'': without it. BEIR: the 8 sets with $k \in \{25, 100\}$ (cloud CPUs only). $\dagger$: approximate. $\ast$: invalid scores on part of the calls. \pe: previously examined.}
\label{tab:parked}
\begin{tabular}{llrrrrrrrrr}
\toprule
CPU & set & calls & NumPy & PyTorch & PyTorch bf16 & maxsim-cpu & NextPlaid & NumKong$^\dagger$ & prewarm & prod.\ path \\
\midrule
Intel & Agent\pe & 2004 & \rr{\loss{0.61}}{0.58}{0.64} & \rr{1.69}{1.61}{1.77} & \rr{1.65}{1.55}{1.75} & \rr{2.22}{2.17}{2.29} & \rr{2.50}{2.39}{2.58} & \rr{\loss{0.26}$^\ast$}{0.24}{0.27} & \rr{\loss{0.62}}{0.61}{0.63} & \rr{1.03}{1.02}{1.04} \\
 & CodeSearchNet\pe & 2378 & \rr{\loss{0.50}}{0.50}{0.50} & \rr{2.10}{2.08}{2.12} & \rr{2.15}{2.13}{2.18} & \rr{2.47}{2.46}{2.49} & \rr{1.88}{1.87}{1.90} & \rr{\loss{0.21}$^\ast$}{0.21}{0.21} & \rr{\loss{0.63}}{0.62}{0.63} & \rr{1.01}{1.00}{1.02} \\
 & BEIR & 2492 & \rr{\loss{0.79}}{0.79}{0.79} & \rr{1.01}{1.00}{1.01} & \rr{1.12}{1.12}{1.12} & \rr{1.70}{1.70}{1.71} & \rr{4.35}{4.34}{4.36} & \rr{\loss{0.78}$^\ast$}{0.77}{0.79} & \rr{\loss{0.70}}{0.70}{0.70} & \rr{1.03}{1.03}{1.03} \\
\addlinespace
AMD & Agent\pe & 2004 & \rr{1.40}{1.34}{1.46} & \rr{1.50}{1.47}{1.55} & \rr{1.48}{1.42}{1.55} & \rr{2.38}{2.33}{2.44} & \rr{4.20}{3.94}{4.41} & \rr{1.36}{1.25}{1.47} & \rr{\loss{0.88}}{0.86}{0.90} & \rr{1.11}{1.09}{1.12} \\
 & CodeSearchNet\pe & 2378 & \rr{1.34}{1.33}{1.35} & \rr{1.83}{1.82}{1.84} & \rr{1.82}{1.82}{1.83} & \rr{2.63}{2.62}{2.64} & \rr{3.23}{3.19}{3.28} & \rr{\loss{0.96}}{0.95}{0.97} & \rr{\loss{0.91}}{0.91}{0.91} & \rr{1.11}{1.11}{1.11} \\
 & BEIR & 2492 & \rr{2.06}{2.05}{2.07} & \rr{1.27}{1.27}{1.28} & \rr{1.18}{1.18}{1.19} & \rr{2.07}{2.06}{2.08} & \rr{7.76}{7.73}{7.80} & \rr{1.12}{1.11}{1.12} & \rr{\loss{0.90}}{0.89}{0.90} & \rr{1.17}{1.16}{1.17} \\
\addlinespace
Graviton4 & Agent\pe & 2004 & \rr{\loss{0.94}}{0.91}{0.97} & \rr{2.26}{2.18}{2.33} & \rr{2.61}{2.46}{2.75} & -- & \rr{1.68}{1.65}{1.71} & \rr{0.97}{0.93}{1.01} & \rr{1.02}{1.01}{1.02} & \rr{1.16}{1.15}{1.17} \\
 & CodeSearchNet\pe & 2378 & \rr{\loss{0.82}}{0.82}{0.83} & \rr{2.65}{2.64}{2.66} & \rr{2.90}{2.89}{2.91} & -- & \rr{1.76}{1.76}{1.77} & \rr{1.15}{1.14}{1.15} & \rr{1.00}{1.00}{1.00} & \rr{1.19}{1.19}{1.19} \\
 & BEIR & 2492 & \rr{1.28}{1.28}{1.28} & \rr{1.62}{1.61}{1.62} & \rr{1.29}{1.28}{1.29} & -- & \rr{1.33}{1.33}{1.34} & \rr{\loss{0.66}}{0.66}{0.66} & \rr{1.04}{1.04}{1.04} & \rr{1.12}{1.12}{1.13} \\
\addlinespace
M3 Max & Agent\pe & 2004 & \rr{\loss{0.92}}{0.88}{0.97} & \rr{1.95}{1.89}{2.01} & \rr{4.37}{4.21}{4.58} & \rr{2.97}{2.82}{3.09} & \rr{2.02}{1.98}{2.08} & \rr{1.13}{1.06}{1.19} & \rr{\loss{0.69}}{0.69}{0.70} & \rr{1.03}{1.03}{1.04} \\
 & CodeSearchNet\pe & 2378 & \rr{\loss{0.74}}{0.73}{0.74} & \rr{1.92}{1.91}{1.93} & \rr{4.83}{4.81}{4.85} & \rr{2.70}{2.68}{2.71} & \rr{2.54}{2.52}{2.55} & \rr{\loss{0.88}}{0.87}{0.89} & \rr{\loss{0.69}}{0.69}{0.70} & \rr{1.04}{1.04}{1.04} \\
\addlinespace
EPYC & Agent\pe & 2004 & \rr{\loss{0.71}}{0.70}{0.72} & \rr{1.04}{0.99}{1.09} & \rr{6.16}{5.90}{6.48} & \rr{2.66}{2.58}{2.74} & \rr{2.36}{2.26}{2.44} & \rr{1.14}{1.10}{1.17} & \rr{1.05}{1.04}{1.06} & \rr{1.13}{1.10}{1.15} \\
 & CodeSearchNet\pe & 2378 & \rr{\loss{0.69}}{0.69}{0.70} & \rr{1.35}{1.34}{1.36} & \rr{8.60}{8.53}{8.68} & \rr{2.95}{2.94}{2.96} & \rr{1.81}{1.79}{1.83} & \rr{1.01}{1.00}{1.01} & \rr{1.06}{1.06}{1.06} & \rr{1.12}{1.12}{1.12} \\
\addlinespace
 
\bottomrule
\end{tabular}
\end{table}

\begin{table}[t]
\centering\scriptsize
\setlength{\tabcolsep}{3pt}
\caption{\textbf{With one thread, libraries win BEIR calls.} Frozen one-thread configurations, not pinned to a core. Library time / time of our kernel with one thread. On the M3 Max, the Accelerate-based libraries use the AMX coprocessor whatever the thread limit, so these rows are not one core against one core. $\dagger$: approximate. $\ast$: invalid scores on part of the calls. \pe: previously examined.}
\label{tab:single}
\begin{tabular}{llrrrrrrr}
\toprule
CPU & set & calls & NumPy & PyTorch & PyTorch bf16 & maxsim-cpu & NextPlaid & NumKong$^\dagger$ \\
\midrule
Intel & Agent\pe & 2004 & \rr{1.14}{1.12}{1.15} & \rr{1.40}{1.32}{1.48} & -- & \rr{1.55}{1.54}{1.57} & \rr{1.16}{1.11}{1.21} & \rr{\loss{0.10}$^\ast$}{0.10}{0.11} \\
 & CodeSearchNet\pe & 2378 & \rr{1.26}{1.25}{1.27} & \rr{2.67}{2.64}{2.70} & -- & \rr{1.71}{1.71}{1.72} & \rr{1.63}{1.63}{1.64} & \rr{\loss{0.15}$^\ast$}{0.15}{0.15} \\
 & BEIR & 6230 & \rr{\loss{0.83}}{0.83}{0.83} & \rr{\loss{0.85}}{0.85}{0.85} & -- & \rr{1.56}{1.55}{1.56} & \rr{1.37}{1.37}{1.37} & \rr{\loss{0.12}$^\ast$}{0.12}{0.12} \\
\addlinespace
AMD & Agent\pe & 2004 & \rr{1.08}{1.06}{1.10} & \rr{2.02}{1.91}{2.13} & -- & \rr{2.60}{2.57}{2.63} & \rr{1.45}{1.37}{1.51} & \rr{\loss{0.48}}{0.47}{0.48} \\
 & CodeSearchNet\pe & 2378 & \rr{1.06}{1.05}{1.07} & \rr{3.08}{3.06}{3.11} & -- & \rr{2.46}{2.45}{2.47} & \rr{1.56}{1.55}{1.56} & \rr{\loss{0.45}}{0.45}{0.45} \\
 & BEIR & 6230 & \rr{\loss{0.77}}{0.77}{0.77} & \rr{1.42}{1.42}{1.43} & -- & \rr{2.87}{2.86}{2.87} & \rr{1.69}{1.68}{1.69} & \rr{\loss{0.55}}{0.55}{0.55} \\
\addlinespace
Graviton4 & Agent\pe & 2004 & \rr{1.16}{1.16}{1.16} & \rr{1.54}{1.29}{1.81} & -- & -- & \rr{1.12}{1.10}{1.13} & \rr{\loss{0.29}}{0.29}{0.30} \\
 & CodeSearchNet\pe & 2378 & \rr{1.17}{1.17}{1.17} & \rr{2.86}{2.82}{2.91} & -- & -- & \rr{1.18}{1.17}{1.18} & \rr{\loss{0.31}}{0.31}{0.31} \\
 & BEIR & 6230 & \rr{1.29}{1.29}{1.29} & \rr{\loss{0.83}}{0.83}{0.84} & -- & -- & \rr{\loss{0.98}}{0.98}{0.98} & \rr{\loss{0.32}}{0.32}{0.32} \\
\addlinespace
M3 Max & Agent\pe & 2004 & \rr{\loss{0.24}}{0.23}{0.25} & \rr{\loss{0.51}}{0.47}{0.55} & -- & \rr{\loss{0.77}}{0.75}{0.80} & \rr{1.25}{1.24}{1.27} & \rr{\loss{0.30}}{0.29}{0.30} \\
 & CodeSearchNet\pe & 2378 & \rr{\loss{0.28}}{0.28}{0.28} & \rr{\loss{0.91}}{0.90}{0.92} & -- & \rr{\loss{0.95}}{0.94}{0.96} & \rr{1.34}{1.34}{1.35} & \rr{\loss{0.31}}{0.31}{0.32} \\
 & BEIR & 6230 & \rr{\loss{0.16}}{0.16}{0.16} & \rr{\loss{0.31}}{0.31}{0.31} & -- & \rr{\loss{0.50}}{0.50}{0.50} & \rr{1.06}{1.06}{1.06} & \rr{\loss{0.26}}{0.26}{0.26} \\
\addlinespace
EPYC & Agent\pe & 2004 & \rr{1.11}{1.10}{1.12} & \rr{1.51}{1.43}{1.59} & -- & \rr{2.31}{2.29}{2.33} & \rr{1.22}{1.16}{1.27} & \rr{\loss{0.60}}{0.60}{0.61} \\
 & CodeSearchNet\pe & 2378 & \rr{1.23}{1.22}{1.23} & \rr{2.65}{2.62}{2.67} & -- & \rr{2.51}{2.50}{2.52} & \rr{1.73}{1.71}{1.74} & \rr{\loss{0.64}}{0.63}{0.64} \\
 & BEIR & 6230 & \rr{\loss{0.88}}{0.88}{0.88} & \rr{1.15}{1.14}{1.15} & -- & \rr{2.63}{2.63}{2.64} & \rr{1.07}{1.07}{1.08} & \rr{\loss{0.66}}{0.66}{0.66} \\
\addlinespace
 
\bottomrule
\end{tabular}
\end{table}

\begin{table}[t]
\centering\scriptsize
\caption{\textbf{Decoding int4 in NumPy costs more than scoring.} Libraries given the same int4 storage, decoding with NumPy array code inside their timed call (``int4-self''). Library time / time of our kernel, warm; over all CPUs and sets \nm{range.int4self.min}--\nm{range.int4self.max}. A compiled decoder would be faster, so these rows bound the cost of a simple decoder. A system that stores int4 must decode before a float32 library can score, or keep a float32 copy. \pe: previously examined.}
\label{tab:int4self}
\begin{tabular}{llrr}
\toprule
CPU & set & NumPy int4-self & maxsim-cpu int4-self \\
\midrule
Intel & Agent\pe & \rr{20.82}{20.24}{21.28} & \rr{25.15}{24.53}{25.54} \\
 & CodeSearchNet\pe & \rr{19.36}{19.22}{19.51} & \rr{23.30}{23.13}{23.48} \\
 & BEIR & \rr{12.69}{12.64}{12.73} & \rr{13.17}{13.14}{13.20} \\
AMD & Agent\pe & \rr{34.69}{33.45}{35.66} & \rr{37.60}{36.34}{38.63} \\
 & CodeSearchNet\pe & \rr{30.60}{30.44}{30.77} & \rr{32.64}{32.46}{32.82} \\
 & BEIR & \rr{22.65}{22.50}{22.79} & \rr{22.11}{21.97}{22.24} \\
Graviton4 & Agent\pe & \rr{22.10}{21.73}{22.33} & -- \\
 & CodeSearchNet\pe & \rr{21.47}{21.33}{21.62} & -- \\
 & BEIR & \rr{14.20}{14.16}{14.25} & -- \\
M3 Max & Agent\pe & \rr{18.12}{16.17}{20.18} & \rr{26.87}{24.13}{29.53} \\
 & CodeSearchNet\pe & \rr{19.97}{19.81}{20.13} & \rr{39.23}{38.89}{39.58} \\
 & BEIR & \rr{12.44}{12.42}{12.46} & \rr{18.90}{18.86}{18.94} \\
EPYC & Agent\pe & \rr{10.88}{10.48}{11.11} & \rr{14.40}{13.75}{15.05} \\
 & CodeSearchNet\pe & \rr{11.60}{11.48}{11.72} & \rr{17.98}{17.76}{18.19} \\
 & BEIR & \rr{6.71}{6.66}{6.75} & \rr{8.02}{7.97}{8.08} \\
 
\bottomrule
\end{tabular}
\end{table}

\paragraph{Memory.}
A separate, untimed pass per configuration and set measured resident memory in a fresh process.
On Linux it reads \texttt{VmRSS}, \texttt{VmHWM} and \texttt{smaps\_rollup}; on macOS a 0.2\,ms sampler reads the resident size.
The allocator returned freed large blocks at once, so a later phase cannot reuse them unseen.
Table~\ref{tab:memory} reports resident bytes per stored document token and the peak temporary memory of the largest call.
The first number adds the computed size of the int4 store (for configurations that read it) to the measured resident size of the configuration's own prepared copy.
The memory pass uses other allocator settings than the timing runs, and the Mac's sampler can miss short peaks, so Mac peaks are lower bounds.
Our kernel holds \nm{mem.intel.ours.bpt} bytes per token at dimension 128 and \nm{mem.intel.ours.bpt96} at dimension 96, the size of the int4 store itself; this follows from the format.
The float32 libraries hold their decoded copy: \nm{mem.intel.numpy_packed.bpt} bytes per token for NumPy and \nm{mem.intel.torch_pad_bmm.bpt} for padded PyTorch on Intel.
NumKong's packed format holds more than its input precision: \nm{mem.amd.numkong_native_f32.bpt} bytes per token for float32 and \nm{mem.amd.numkong_native_bf16.bpt} for bfloat16 on AMD.
This fits its method: the int8 screen needs an int8 copy of every token (\nm{store.int8.bytes} bytes at dimension 128) beside the full-precision copy, and the remainder depends on the CPU (Table~\ref{tab:memory}); we did not break its memory down further.
The int4-self libraries hold the store and peak at about \nm{mem.intel.numpy_packed_int4.tmp}\,MiB of temporary memory on the largest Agent call.

\begin{table}[t]
\centering\scriptsize
\caption{\textbf{Our kernel holds only the int4 store.} Memory on Agent calls (previously examined): resident bytes per stored document token / peak temporary memory of the largest call in MiB. Computed sizes at dimension 128: int4 \nm{store.int4.bytes}, bfloat16 \nm{store.bf16.bytes}, float32 \nm{store.f32.bytes} bytes per token.}
\label{tab:memory}
\begin{tabular}{lrrrrr}
\toprule
configuration & Intel & AMD & Graviton4 & M3 Max & EPYC \\
\midrule
sweet-maxsim & 76 / 0.4 & 76 / 0.4 & 76 / 0.4 & 77 / 0.3 & 76 / 0.3 \\
sweet-search product path & 76 / 0.5 & 76 / 0.5 & 76 / 0.5 & 76 / 0.3 & 76 / 0.3 \\
NumPy f32 & 520 / 15.8 & 520 / 15.3 & 520 / 13.4 & 593 / 12.3 & 520 / 13.6 \\
PyTorch f32 (padded) & 799 / 21.2 & 799 / 26.6 & 799 / 28.7 & 1021 / 20.7 & 799 / 21.9 \\
PyTorch bf16 (padded) & 401 / 13.5 & 401 / 12.0 & 446 / 10.2 & 608 / 10.4 & 401 / 9.7 \\
maxsim-cpu f32 & 520 / 3.4 & 520 / 3.5 & -- & 545 / 33.8 & 520 / 2.2 \\
NextPlaid f32 & 521 / 3.2 & 521 / 3.1 & 521 / 4.9 & 545 / 7.8 & 521 / 1.7 \\
NumKong bf16 & 536 / 0.2 & 467 / 0.1 & 419 / 0.1 & 446 / 0.1 & 435 / 0.1 \\
NumKong f32 & 786 / 0.2 & 724 / 0.1 & 676 / 0.1 & 706 / 0.1 & 692 / 0.1 \\
NumPy int4-self & 154 / 281.1 & 154 / 280.5 & 154 / 278.7 & 210 / 277.8 & 154 / 279.9 \\
 
\bottomrule
\end{tabular}
\end{table}

\begin{table}[t]
\centering\scriptsize
\setlength{\tabcolsep}{2.5pt}
\caption{\textbf{A faster scorer rarely buys a larger $k$.} Largest $k$ whose per-request p95 fits the budget, with nDCG@10 at that $k$ (fresh BEIR sets). ``Best exact'': the frozen exact library of any input type (except int4-self) that reaches the largest $k$. ``f32 storage'': F quality at the time of the fastest exact float32 library. The largest $k$ that fits is not always the $k$ with the best quality. Each point uses the configuration's first run; all scores were bit-identical across runs except NumKong's Python configurations on Intel.}
\label{tab:budget}
\setlength{\tabcolsep}{3pt}
\begin{tabular}{lllllllll}
\toprule
CPU & set & p95 budget (ms) & ours & best exact & library & NumKong & f32 storage \\
\midrule
Intel & SciFact, ColBERTv2 & 0.25 & 50 (0.650) & 100 (0.645) & PyTorch flat bf16 & 200 (0.650) & 100 (0.644) \\
 &  & 0.5 & 100 (0.645) & 200 (0.650) & PyTorch flat bf16 & 200 (0.650) & 200 (0.650) \\
 & NFCorpus, answerai-small & 0.25 & 50 (0.280) & 100 (0.272) & PyTorch bmm bf16 & 200 (0.326) & 100 (0.345) \\
 &  & 0.5 & 100 (0.271) & 200 (0.265) & PyTorch bmm bf16 & 200 (0.326) & 200 (0.351) \\
\addlinespace
AMD & SciFact, ColBERTv2 & 0.25 & 200 (0.650) & 100 (0.645) & PyTorch flat bf16 & 200 (0.642) & 100 (0.644) \\
 &  & 0.5 & 200 (0.650) & 200 (0.650) & PyTorch flat bf16 & 200 (0.642) & 200 (0.650) \\
 & NFCorpus, answerai-small & 0.25 & 200 (0.264) & 100 (0.272) & PyTorch bmm bf16 & 200 (0.169) & 50 (0.339) \\
 &  & 0.5 & 200 (0.264) & 200 (0.265) & PyTorch bmm bf16 & 200 (0.169) & 200 (0.351) \\
\addlinespace
Graviton4 & SciFact, ColBERTv2 & 0.25 & 100 (0.645) & 100 (0.645) & PyTorch flat bf16 & 200 (0.642) & 50 (0.649) \\
 &  & 0.5 & 200 (0.650) & 200 (0.650) & PyTorch flat bf16 & 200 (0.642) & 100 (0.644) \\
 & NFCorpus, answerai-small & 0.25 & 50 (0.280) & 50 (0.281) & PyTorch flat bf16 & 200 (0.169) & 50 (0.339) \\
 &  & 0.5 & 100 (0.271) & 200 (0.265) & PyTorch flat bf16 & 200 (0.169) & 100 (0.345) \\
\addlinespace
M3 Max & SciFact, ColBERTv2 & 0.25 & 50 (0.650) & 50 (0.650) & PyTorch flat & 100 (0.636) & 50 (0.649) \\
 &  & 0.5 & 200 (0.650) & 200 (0.650) & PyTorch flat & 200 (0.642) & 200 (0.650) \\
 & NFCorpus, answerai-small & 0.25 & 50 (0.280) & 50 (0.280) & PyTorch flat & 100 (0.180) & 50 (0.339) \\
 &  & 0.5 & 200 (0.264) & 200 (0.264) & PyTorch flat & 200 (0.169) & 200 (0.351) \\
\addlinespace
EPYC & SciFact, ColBERTv2 & 0.25 & 25 (0.655) & 25 (0.655) & PyTorch bmm, 4 thr. & 10 (0.648) & 25 (0.655) \\
 &  & 0.5 & 50 (0.650) & 50 (0.650) & PyTorch bmm, 4 thr. & 50 (0.639) & 50 (0.649) \\
 & NFCorpus, answerai-small & 0.25 & 25 (0.290) & 25 (0.290) & PyTorch bmm, 4 thr. & 10 (0.279) & 25 (0.336) \\
 &  & 0.5 & 50 (0.280) & 50 (0.280) & PyTorch bmm, 4 thr. & 50 (0.202) & 50 (0.339) \\
\addlinespace
 
\bottomrule
\end{tabular}
\end{table}

\begin{table}[t]
\centering\scriptsize
\setlength{\tabcolsep}{3pt}
\caption{\textbf{Another library was faster in \nm{losses.total} cases.} Cases where a frozen library was faster than our kernel (ratio below 1), by CPU and mode. Count (in parentheses: interval, all leave-one-process-out and all single-process estimates below 1), libraries, and the worst ratio with its set or sweep cell (q: query tokens, d: documents, len: document tokens). Descriptive; not corrected for multiple comparisons. The parallel-caller, budget and quality cases of Section~\ref{sec:others} are not counted here.}
\label{tab:losses}
\begin{tabular}{lllr>{\raggedright\arraybackslash}p{0.2\linewidth}>{\raggedright\arraybackslash}p{0.26\linewidth}}
\toprule
CPU & mode & library & cases & libraries & worst ratio (where) \\
\midrule
Intel & warm & exact & 2 (2) & PyTorch & 0.62 (BEIR) \\
 & warm & NumKong & 9 (9) & NumKong  & 0.33 (BEIR) \\
 & warm, BEIR set & exact & 32 (32) & PyTorch & 0.50 (NFCorpus, ColBERTv2, $k=100$) \\
 & warm, BEIR set & NumKong & 60 (60) & NumKong  & 0.18 (NFCorpus, answerai-small, $k=200$) \\
 & warm, sweep cell & exact & 85 (77) & NumPy, PyTorch, maxsim-cpu & 0.17 (q64-d64-len512) \\
 & warm, sweep cell & NumKong & 213 (201) & NumKong  & 0.10 (q64-d256-len512) \\
 & 5\,ms busy gap & exact & 3 (3) & NumPy & 0.50 (CodeSearchNet) \\
 & 5\,ms busy gap & NumKong & 5 (5) & NumKong  & 0.21 (CodeSearchNet) \\
 & one thread & exact & 2 (2) & NumPy, PyTorch & 0.83 (BEIR) \\
 & one thread & NumKong & 3 (3) & NumKong  & 0.10 (Agent) \\
\addlinespace
AMD & warm, BEIR set & NumKong & 33 (30) & NumKong  & 0.60 (SciFact, ColBERTv2, $k=200$) \\
 & warm, sweep cell & exact & 69 (52) & NextPlaid, PyTorch, maxsim-cpu & 0.23 (q64-d256-len128) \\
 & warm, sweep cell & NumKong & 144 (140) & NumKong  & 0.29 (q32-d256-lennat) \\
 & 5\,ms busy gap & NumKong & 1 (1) & NumKong  & 0.96 (CodeSearchNet) \\
 & one thread & exact & 1 (1) & NumPy & 0.77 (BEIR) \\
 & one thread & NumKong & 3 (3) & NumKong  & 0.45 (CodeSearchNet) \\
\addlinespace
Graviton4 & warm & NumKong & 9 (9) & NumKong  & 0.55 (BEIR) \\
 & warm, BEIR set & exact & 11 (11) & PyTorch & 0.61 (NFCorpus, answerai-small, $k=200$) \\
 & warm, BEIR set & NumKong & 48 (48) & NumKong  & 0.33 (NFCorpus, answerai-small, $k=200$) \\
 & warm, sweep cell & exact & 59 (53) & NextPlaid, NumPy, PyTorch & 0.44 (q64-d4096-len512) \\
 & warm, sweep cell & NumKong & 175 (168) & NumKong  & 0.27 (q8-d256-lennat) \\
 & 5\,ms busy gap & exact & 2 (2) & NumPy & 0.82 (CodeSearchNet) \\
 & 5\,ms busy gap & NumKong & 6 (3) & NumKong  & 0.66 (BEIR) \\
 & one thread & exact & 2 (2) & NextPlaid, PyTorch & 0.83 (BEIR) \\
 & one thread & NumKong & 3 (3) & NumKong  & 0.29 (Agent) \\
\addlinespace
M3 Max & warm & NumKong & 2 (0) & NumKong  & 0.99 (BEIR) \\
 & warm, BEIR set & exact & 2 (2) & PyTorch & 0.87 (SciFact, ColBERTv2, $k=200$) \\
 & warm, BEIR set & NumKong & 36 (35) & NumKong  & 0.45 (SciFact, answerai-small, $k=200$) \\
 & warm, sweep cell & exact & 21 (18) & NextPlaid, NumPy, PyTorch, maxsim-cpu & 0.51 (q32-d1-len128) \\
 & warm, sweep cell & NumKong & 39 (39) & NumKong  & 0.16 (q32-d4096-len512) \\
 & 5\,ms busy gap & exact & 2 (2) & NumPy & 0.74 (CodeSearchNet) \\
 & 5\,ms busy gap & NumKong & 1 (1) & NumKong  & 0.88 (CodeSearchNet) \\
 & one thread & exact & 9 (9) & NumPy, PyTorch, maxsim-cpu & 0.16 (BEIR) \\
 & one thread & NumKong & 3 (3) & NumKong  & 0.26 (BEIR) \\
\addlinespace
EPYC & warm, BEIR set & exact & 1 (1) & NumPy & 0.97 (SciFact, answerai-small, $k=10$) \\
 & warm, sweep cell & exact & 5 (4) & NumPy, PyTorch & 0.87 (q64-d1-len512) \\
 & warm, sweep cell & NumKong & 24 (15) & NumKong  & 0.62 (q32-d4096-len512) \\
 & 5\,ms busy gap & exact & 2 (2) & NumPy & 0.69 (CodeSearchNet) \\
 & one thread & exact & 1 (1) & NumPy & 0.88 (BEIR) \\
 & one thread & NumKong & 3 (3) & NumKong  & 0.60 (Agent) \\
\addlinespace
 
\bottomrule
\end{tabular}
\end{table}

\end{document}